\documentclass[pdflatex,sn-nature]{sn-jnl}

\usepackage{graphicx}%
\usepackage{multirow}%
\usepackage{amsmath,amssymb,amsfonts}%
\usepackage{dsfont}
\usepackage{amsthm}%
\usepackage{mathrsfs}%
\usepackage{anyfontsize}
\usepackage{xcolor}%
\usepackage{textcomp}%
\usepackage{manyfoot}%
\usepackage{booktabs}%
\usepackage{algorithm}%
\usepackage{algorithmicx}%
\usepackage{algpseudocode}%
\usepackage{listings}%

\usepackage{bibunits}
\defaultbibliographystyle{sn-nature}
\defaultbibliography{sn-bibliography}

\usepackage{lineno}
\usepackage{siunitx}
\usepackage[T1]{fontenc}
\usepackage{nicefrac}
\usepackage{braket}
\usepackage{tabulary}
\usepackage{tabularx}
\usepackage{ltablex}

\unnumbered

\usepackage{float}

\begin{document}
\begin{bibunit}

\title[Article Title]{\centering Fully autonomous tuning of a modular\\ spin qubit tile}

\author[1]{\fnm{Cornelius} \sur{Carlsson}} \email{cornelius.carlsson@spc.ox.ac.uk}
\author[2]{\fnm{Federico} \sur{Poggiali}}
\author[2]{\fnm{Asser} \sur{Elsayed}}
\author[2]{\fnm{Barnaby} \spfx{van} \sur{Straaten}}
\author[2]{\fnm{Damien} \sur{Crielaard}}
\author[2]{\fnm{Lucas E.A.} \sur{Stehouwer}}
\author[2]{\fnm{Menno} \sur{Veldhorst}}
\author[2]{\fnm{Giordano} \sur{Scappucci}}
\author[1]{\fnm{Natalia} \sur{Ares}} \email{natalia.ares@eng.ox.ac.uk}
\affil[1]{\orgdiv{Department of Engineering Science}, \orgname{University of Oxford}, \orgaddress{\city{Oxford}, \postcode{OX1 3PJ}, \country{United Kingdom}}}
\affil[2]{\orgdiv{QuTech and Kavli Institute of Nanoscience}, \orgname{Delft University of Technology}, \orgaddress{\street{P.O. Box 5046}, \city{Delft}, \postcode{2600 GA}, \country{The Netherlands}}}

\abstract{Scaling spin-based quantum processors requires statistical insight into qubit performance. Quantifying this performance, which depends intricately on the host material and fabrication processes, necessitates the measurement of large ensembles of quantum devices. Repeated manual measurements, however, are time-consuming and not amenable to fast feedback cycles. Here, we alleviate this bottleneck by introducing a fully autonomous tuning pipeline for existing crossbar chips designed to benchmark semiconductor spin qubits. Using classical computer vision methods, deep learning, and Bayesian optimisation, our pipeline autonomously tunes up a singlet-triplet qubit and a pair of Loss-DiVincenzo qubits. In demonstrating this, we establish the machine learning tools toward high-throughput spin qubit characterisation, providing a route to the accelerated development of quantum computing platforms.}


\maketitle

\newpage

\section{Introduction}\label{sec:introduction}

Quantum computation using spin-based quantum devices has progressed from single-qubit control to programmable six-qubit circuits \cite{fernandez2026running}, eighteen-qubit arrays \cite{dijkema2026simultaneous}, and repeated rounds of error correction \cite{takeda2022quantum, van2022phase, undseth2026weight, hrl2026digitally}. The fundamental building blocks of these devices are quantum dots with few-charge occupations, typically confined in planar semiconductor heterostructures by means of electrostatic gating. Tuning them involves a careful calibration of gate voltages and pulsing parameters for qubit initialisation, manipulation and readout -- an arduous task when done manually due to device variability \cite{craig2024bridging, stuyck2021uniform, neyens2024probing} and a heavy dependence on operator expertise \cite{alexeev2025artificial}. This has spurred research on autonomous tuning methods for quantum dot-based spin qubits \cite{baart2016computer, moon2020machine, dawid2025modern, acampora2025quantum}, a domain that has incorporated many recent advances in deep neural networks \cite{schuff2023identifying, muto2026automatic}, transformer-based architectures \cite{hader2025automated, marchand2025end}, reinforcement learning \cite{nguyen2021deep} and Bayesian optimisation \cite{lennon2019efficiently}. Isolated portions of the complete tuning workflow, including single or double quantum dot tuning \cite{zwolak2020autotuning, darulova2020autonomous, van2020quantum, zwolak2021ray, severin2024cross, van2025all, roux2026rapid}, charge state navigation \cite{kalantre2019machine, durrer2020automated, ziegler2023tuning}, gate virtualisation \cite{oakes2020automatic, ziegler2023automated, che2024fast, hickie2024automated, rao2025modular, tsuzuki2026cnn}, and spin manipulation \cite{katiraee2026unified}, have been demonstrated. Although this modular approach reduces some burden on experimenters, a truly scalable solution requires the integration of multiple \cite{zubchenko2025autonomous, candido2025investigation, carlsson2026automated}, and ideally all \cite{schuff2026fully}, tuning steps into a single automation pipeline. 

In parallel, material-facing efforts have explored strain \cite{mauro2025strain, costa2024reducing, costa2026buried}, disorder \cite{sarkar2025effect} and atomic composition \cite{losert2023practical} as avenues for engineering a microscopic environment that favours long spin coherence times and qubit addressability. However, repeated measurements on individual devices, each a few hundred nanometres in size, provide limited insight into these properties, because they fail to capture disorder that can extend over several microns \cite{corley2023nanoscale, pena2026cross}. The recent device architecture known as QARPET \cite{tosato2026crossbar} overcomes this limitation: a crossbar chip of individually addressable two-qubit tiles, each with a 1~\unit{\micro\meter} footprint, repeated in two dimensions over an area of more than 500~\unit{(\micro\meter)\squared}. QARPET grants statistical access to qubit properties at relevant length-scales, though it does not inherently alleviate the time cost of spin-qubit tuning.

\begin{figure}[t]
    \centering
    \includegraphics[width=\linewidth]{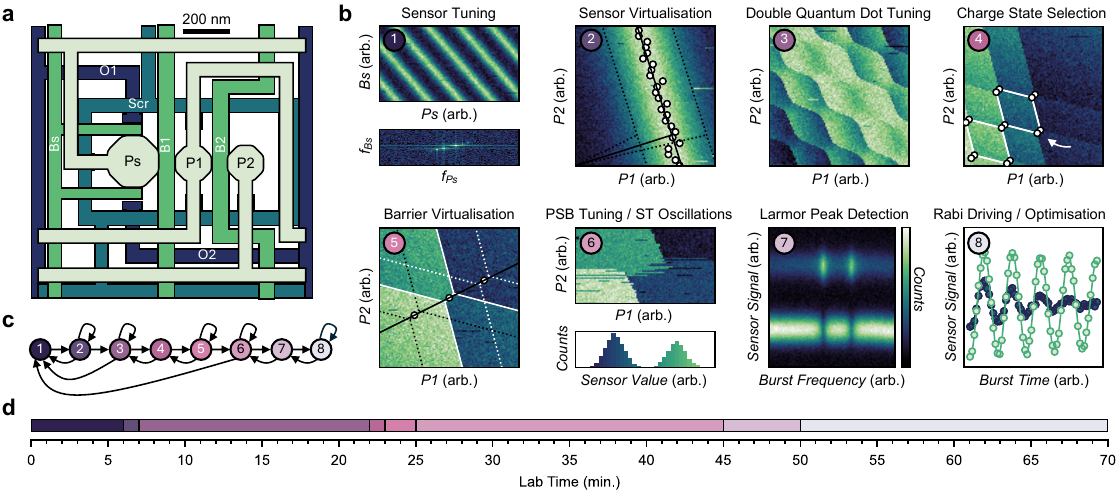}
    \caption{\textbf{Overview of ANITA.} \textbf{a} Schematic of the device used in this work, with each gate labelled, and coloured by gate layer. Each gate's functionality is described in the main text. An $LC$ tank circuit connected to O1 enables charge readout via rf-reflectometry. \textbf{b} Representative simulated measurements for each tuning stage. \textit{1:} A single-hole transistor exhibits periodic Coulomb blockade peaks as a function of $Ps$ and $Bs$; the flank of one such peak is used for charge sensing. The sensor is scored based on features in the fast Fourier transform of the measurement (bottom). \textit{2:} The sensor is virtualised by tracking the Coulomb peak position (white markers fitted with the solid black line) in a two-dimensional scan over $P1$ and $P2$. As $P1$, $P2$, $B1$ and $B2$ are sequentially stepped, the Coulomb peak shifts between scans (dashed lines). \textit{3:} A DQD is formed via score-based feedback from charge stability diagrams over $P1$ and $P2$. Good sensor contrast and a moderate interdot tunnel coupling allow single-charge dot occupations to be resolved. \textit{4:} Charge triple points are detected (white markers connected by white lines) and a target interdot charge transition is identified (white arrow). \textit{5:} Barrier gates are virtualised by sequentially stepping $B1$ and $B2$ and tracking the interdot charge transition (white markers) in the $P1$-$P2$ plane. \textit{6:} Spin readout is achieved using Pauli-spin blockade (PSB). A pulse sequence involving $P1$ and $P2$ is calibrated using a charge stability diagram (top), and produces a bimodal signature in the readout signal distribution (bottom). \textit{7:} Adiabatic spin initialisation, followed by a microwave tone applied to P1, reveals Larmor resonances for each spin. \textit{8:} Coherent driving produces Rabi oscillations via electric-dipole spin resonance (EDSR). Optimisation of pulse and drive parameters enhances oscillation visibility and coherence. \textbf{c} State diagram for ANITA, with coloured markers matching those in (b) and arrows indicating allowed transitions between tuning stages. \textbf{d} Experimental runtime of ANITA for the run presented in this work, corresponding to a direct progression through stages \textit{1--8}. Segments are colour-matched to the stage markers in (b) and (c).}
    \label{fig:fig1}
\end{figure}

In this work, we introduce ANITA -- a fully automated framework for tuning singlet-triplet and Loss--DiVincenzo qubits -- and demonstrate its workflow on a QARPET tile. The hole-based QARPET device used here is fabricated on a Ge/SiGe heterostructure, notable for its low disorder \cite{stehouwer2023germanium, stehouwer2025exploiting}, compatibility with advanced semiconductor manufacturing \cite{zwerver2022qubits, neyens2024probing}, and all-electrical control enabled via a strong spin-orbit interaction \cite{golovach2006electric, scappucci2021germanium}. ANITA models each QARPET tile, schematised in Fig.~\ref{fig:fig1}a, as an extended finite-state machine (EFSM); the outcome of various tuning tasks induces state transitions, upon which new tasks are scheduled and tuning resumes with dynamically updated parameters. An EFSM formalises the notion of conditional search trees and branching \cite{schuff2026fully, hrl2026digitally}, introducing transition logic and parameter updates that persist across the entire tuning workflow. Unlike a directed acyclic graph (DAG) \cite{kelly2018physical, klimov2020snake}, an EFSM permits transitions and loops between arbitrary tuning states, providing the flexibility to handle various failure modes. As depicted in Fig.~\ref{fig:fig1}c, a stage failure automatically triggers a fallback to an earlier stage, which needn't be the immediately preceding one, unlike in Ref.~\cite{schuff2026fully}. The transparent structure of the EFSM allows users to modify this tuning path, start automation from any particular state, and easily revise fallback transitions and associated parameter updates.

From a `cold start', supplying only generic parameters and search bounds informed by similar devices (Table ~\ref{tab:framework_params}), we demonstrate the autonomous tune-up of both singlet–triplet and Loss–DiVincenzo spin qubits in one tile of QARPET within 1 hour.

\newpage

\section{Results}\label{sec:results}
A schematic of the QARPET tile used in this work is shown in Fig.~\ref{fig:fig1}a. Plunger gates predominantly control the electrochemical potential of the sensing dot (under Ps) and the double quantum dot (DQD, under P1 and P2). Barrier gates modulate the tunnel coupling between the sensing dot and ohmic reservoirs (Bs), the capacitive coupling between the sensing dot and the DQD (B1), and the interdot tunnel coupling (B2). A screening gate (Scr) shapes the global potential landscape and restricts stray conduction paths. Two ohmic electrodes (O1 and O2) create charge reservoirs for the sensing dot.

The nominal tuning flow is illustrated in Fig.~\ref{fig:fig1}b, and begins with all gate voltages set to zero. For tuning stages 1 through 6, the parameter space spans one or more of the dc voltages applied to gates Ps, P1, P2, Bs, B1 and B2. From stage 6 onward, voltage pulse amplitudes and durations, applied to P1 and P2, enter as additional optimisation parameters. For stages 7 and 8, the frequency of microwave bursts on P1 is also calibrated. Unless otherwise stated, a static 30~mT magnetic field is applied along the sample's in-plane direction, parallel to the double quantum dot axis. ANITA progresses autonomously through each of the eight tuning stages by leveraging an assortment of classical image processing techniques, Bayesian optimisation routines, and neural network models trained on a state-of-the-art quantum dot simulator \cite{van2024qarray, van2024codebase}. In the following, we describe how the core stages of ANITA's EFSM framework operate, showcasing experimental data from an example autonomous tune-up.

\subsection{Charge sensor tuning}\label{subsec:sensor}
\begin{figure}[H]
    \centering
    \includegraphics[width=\linewidth]{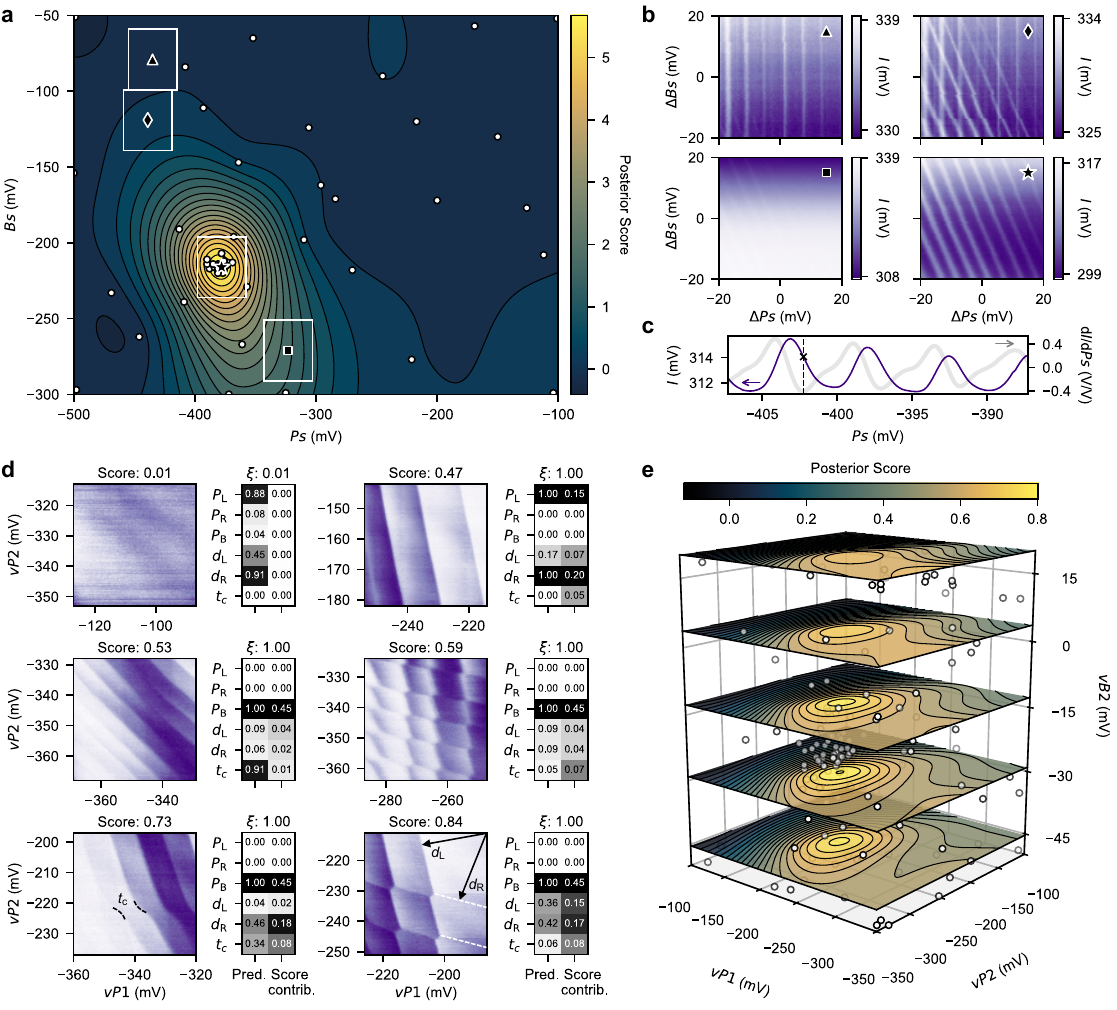}
    \caption{\textbf{Bayesian optimisation routines for sensor tuning and double quantum dot tuning stages.} \textbf{a} Posterior mean over $Ps$ and $Bs$ of the final Gaussian process model built during charge sensor tuning. Evaluated $40 \times 40$~mV sub-regions are centred on white and black markers. High-scoring evaluations contain Coulomb blockade peaks that are periodic with respect to both $Ps$ and $Bs$. \textbf{b} Example voltage scans sampled from (a), centred on $Ps$ and $Bs$ voltages with corresponding marker shapes. The score correctly penalises spurious peak features, as seen in the top two panels. \textbf{c} The optimal flank of a sensing peak is fine-tuned (star) by acquiring a trace along $Ps$ (purple) and selecting the point of maximum gradient (light grey). \textbf{d} Examples of various regimes encountered during double quantum dot tuning, alongside metrics that contribute to the tuning score. In each matrix, the first column contains raw neural network predictions, described in the main text, and the second column gives their re-weighted contribution to the score. For out-of-distribution regimes, a multiplicative factor $\xi$ renormalises all score contributions toward zero (see Methods). \textbf{e} Posterior mean over $vP1$, $vP2$ and $vB2$ of the final Gaussian process model built during double quantum dot tuning. For visualisation purposes, the posterior is plotted at the optimal value of $vB1$. Evaluated configurations are centred on white markers, with scores based on the contributions presented in (d). The `$v$' on axes labels indicates that the charge sensor has been automatically virtualised with respect to that gate voltage. Isolines in (a) and (e) trace constant scores. Sensor signals $I$ correspond to the in-plane quadrature component of the reflected rf tone.}
    \label{fig:fig2}
\end{figure}

Tuning the charge sensor involves adjusting voltages $Ps$ and $Bs$ to form a single-hole transistor (SHT). A tunnelling current through the SHT varies with $Ps$ and $Bs$ due to a periodic (mis)alignment of the sensor dot’s electrochemical potential with respect to the potentials of its neighbouring source and drain reservoirs. To maximise sensitivity, one probes the flank of a peak in this tunnelling current, called a Coulomb blockade peak. Previous works have located Coulomb blockade peaks by tuning barrier and plunger gate voltages alternately \cite{baart2016computer, zubchenko2025autonomous, hickie2024automated, van2025automated}. However, this approach does not guarantee convergence to a global optimum, and typically relies on heuristic decisions and intermediate feature detection to guide the search. In contrast, ANITA employs Bayesian optimisation with a single score function across the sensor's full parameter space. Concretely, the score uses a Fourier analysis of $Ps$ vs.\ $Bs$ scans, each $40 \times 40$~mV, to quantify the periodicity and visibility of the Coulomb blockade peaks (see Methods). Maximising these two quantities allows the sensor to be efficiently recalibrated by selecting among multiple sharp Coulomb blockade peaks, the optimal one of which may change as the electrostatic landscape evolves during subsequent tuning stages. The score function landscape is shown in Fig.~\ref{fig:fig2}a. Bayesian optimisation is a natural choice for charge sensor and double quantum dot tuning (described in the next section) due to its resilience to local optima and ability to balance exploration and exploitation in a parameter space of moderate dimensionality.

Upon tuning to the optimal $40 \times 40$\! mV region over $Ps$ and $Bs$ (Fig.~\ref{fig:fig2}b star), ANITA computes a windowed variance over $2.5 \times 2.5$~mV subregions to identify the Coulomb blockade peak with greatest combined height and width. A simple differentiation of the scan would only capture instantaneous height differences, neglecting the larger dynamic range associated with broader peaks. ANITA subsequently fine-tunes the sensor flank position by acquiring a $Ps$ trace through the highest-variance window, as shown in Fig.~\ref{fig:fig2}c. Finally, the charge sensor is automatically virtualised using the procedure described in Ref.~\cite{hickie2024automated}. Sensor fine-tuning is continually rerun as part of later tuning stages, and the windowed variance is recomputed should the Coulomb peak height fall below a defined threshold, which itself is dynamically updated (see Methods).

\subsection{Double quantum dot tuning}\label{subsec:double_dots}
In a voltage scan over $P1$ and $P2$, changes in quantum dot occupation appear as transition line features due to abrupt changes in the charge sensor's response. Spin qubits are typically operated near even--odd parity interdot charge transitions, where Pauli spin-blockade is present. Conventionally, such transitions are located by first tuning the double quantum dot to a many-charge state, depleting the system, then counting charges to reach the desired occupation. ANITA bypasses these charge-counting subroutines \cite{durrer2020automated, ziegler2023tuning, yon2025experimental}, while concurrently optimising barrier gate voltages to achieve an adequate tunnel-coupling -- an aspect outside the scope of the aforementioned works, and addressed only in isolation elsewhere \cite{van2018automated, teske2019machine, van2020quantum, liu2022automated, schuff2026fully}.

For this tuning stage, the parameter space spans $P1$, $P2$, $B1$ and $B2$, and at each evaluation step, ANITA acquires a charge stability diagram (CSD) by measuring a $40 \times 40$~mV region of the $P1$-$P2$ plane, centred on the current gate voltages. These CSDs can capture a variety of regimes, as illustrated in Fig.~\ref{fig:fig2}d. The lack of a singular feature that becomes enhanced across regimes complicates the construction of a global score function. Earlier works did not suffer this problem due to a relaxation of success criteria, and could therefore rely on Fourier features \cite{van2025all}, peak finding sub-routines \cite{moon2020machine, severin2024cross} or a neural network classifier \cite{zwolak2020autotuning}. ANITA uses a neural network to extract multiple relevant CSD features, which collectively quantify proximity to the target voltage configuration. Specifically, ANITA uses a CNN–transformer hybrid with three prediction heads: the first classifies the probability $P_{k\, \in\, \{\mathrm{L}, \mathrm{R}, \mathrm{B}\}}$ of being in a particular dot regime among `Left Dot’ (L), `Right Dot’ (R), or `Both Dots’ (B), the second predicts the perpendicular distance $d_{i\, \in\, \{\mathrm{L}, \mathrm{R}\}}$ to the first appearing charge transition on left (L) and right (R) quantum dots, and the third estimates the tunnel coupling $t_c$ between dots. Unlike the distance prediction, the regime prediction depends only on which transition lines are present in the CSD, not on where they lie. A weighted sum of these quantities generates the score function (see Methods). Left and right refer to quantum dots localised beneath P1 and P2, respectively.

\begin{figure}[b]
    \centering
    \includegraphics[width=\linewidth]{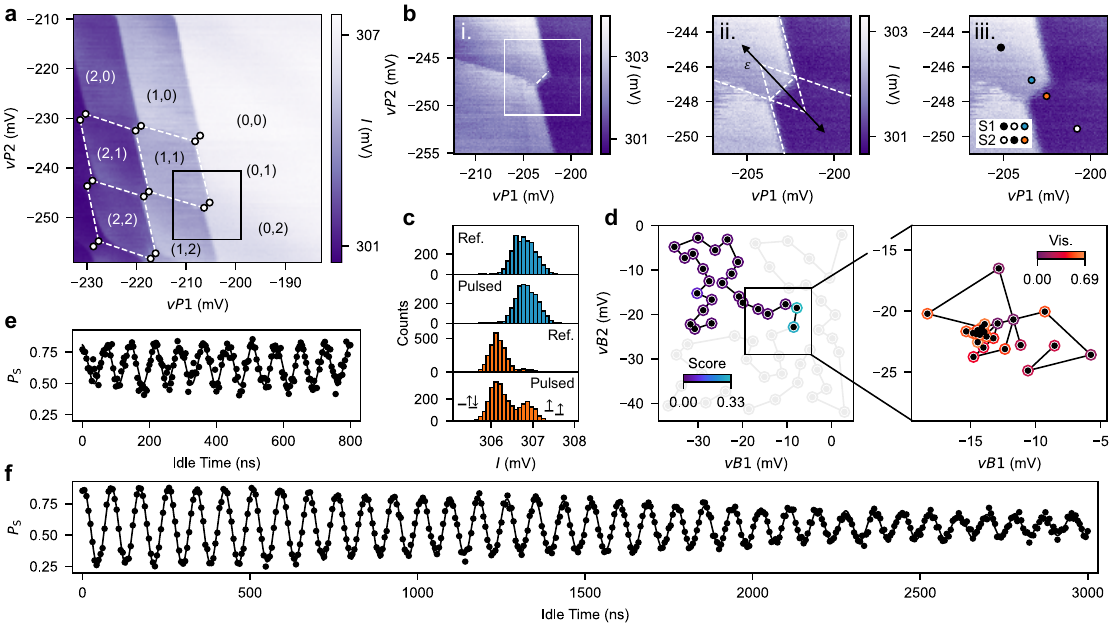}
    \caption{\textbf{Tuning a singlet-triplet qubit using Pauli-spin blockade signatures.} \textbf{a} The connectivity of triple points is automatically extracted at the voltage configuration reached by the double quantum dot tuning stage. Based on the extracted geometry, a measurement window is fitted about the (1,1)--(0,2) interdot charge transition. \textbf{b} i. A re-centering step places the scan midpoint on the predicted interdot charge transition (dashed white line) and adjusts its span to be a fixed multiple of the interdot length (see Supplementary Note \ref{tab:framework_params}). ii. All interdot and reservoir charge transition lines are automatically fitted, allowing a detuning axis ($\varepsilon$) to be defined, and readout voltage points, enclosed by the depicted triangular regions, to be sampled. iii. A pair of symmetric pulse sequences (S1 and S2) are performed, each comprising an initialisation, operation, and readout voltage point. \textbf{c} Readout signal distributions for the pulse sequences in (b) in the presence of Pauli spin-blockade (PSB), each comprising 2750 shots. Bimodality in the distribution for one of the two pulsing directions (orange) is caused by a spin-triplet state inhibiting charge tunnelling between operating and readout voltage points. Reference distributions are acquired by measuring at each readout voltage point without pulsing. \textbf{d} Explored barrier gate voltage configurations while searching for PSB (left), and optimising singlet-triplet oscillation visibility (right). The procedure described in (b) is repeated for all configurations. Grey markers illustrate a plausible continuation of the search path had PSB not been found. The score quantifies the extent of bimodality in the readout signal distributions, as defined in Ref.~\cite{carlsson2026automated}. In the optimisation, the visibility corresponds to the fitted amplitude of singlet-triplet oscillations, and constitutes the objective for a Nelder-Mead algorithm. \textbf{e} Singlet-triplet oscillations at the first optimisation iteration, corresponding to the last evaluated barrier voltage configuration in (d) (left), which yielded the readout signal distributions shown in (c). \textbf{f} Optimised singlet-triplet oscillations after 23 iterations, corresponding to the final barrier configuration in (d) (right).}
    \label{fig:fig3}
\end{figure}

Combining categorical regime information with continuous variables makes the score smoother and more informative than if class information was used alone \cite{kalantre2019machine, zwolak2020autotuning, zwolak2021ray}. Concretely, our regime prediction contributes 0.45 to the score for `Both Dots', but only 0.15 for `Left Dot' or `Right Dot' (see Fig.~\ref{fig:fig2}d). The distance terms encourage charge depletion in every regime: the first transition line of each dot earns up to 0.20 as it approaches the centre of the CSD, and $t_c$ contributes the remaining 0.15. In a single-dot regime, one line family is absent, so its 0.20 is awarded by default and the score starts at $0.15 + 0.20 = 0.35$; as charge is depleted on the remaining dot, it rises smoothly to at most $0.15 + 0.20 + 0.20 = 0.55$. The chosen weights therefore make the score interpolate between single- and double-dot regimes. In the `Both Dots’ regime, the same distance terms raise the score towards $0.45 + 0.20 + 0.20 = 0.85$, at which point single-hole occupancy is near-guaranteed. The final 0.15 derived from $t_c$ makes the score interpolate between highly localised and delocalised charge regimes as well, as in Fig.~\ref{fig:fig2}d (middle). Taken together, the absence of large jumps over the objective landscape also relieves the need for non-stationary Gaussian process kernels, which are notorious for their complexity and prone to over-fitting in many practical optimisation scenarios \cite{noack2024unifying}.

Upon reaching the last-hole regime, ANITA identifies the (1,1)--(0,2) interdot charge transition for qubit operation. Here, ($n_\mathrm{L}$, $n_\mathrm{R}$) denotes the hole occupations of left and right quantum dots. This is done automatically using an adaptation of the TRACS \cite{marchand2025end} neural network architecture, the output of which is overlaid in Fig.~\ref{fig:fig3}a. By predicting the voltage coordinates of triple points, and their connectivity, charging voltages also become known. ANITA uses this information to constrain the voltage swing in subsequent $vP1$ vs. $vP2$ scans (black square). Once at the desired interdot transition, barrier gates B1 and B2 are automatically virtualised using the procedure described in Ref.~\cite{carlsson2026automated}. All data associated with gate virtualisation is provided in the Supplementary Note \ref{app:extended_data}.

\subsection{Qubit tuning}\label{subsec:qubits}
Pauli-spin blockade (PSB) is a commonly used mechanism for spin-qubit readout that relies on spin-to-charge conversion: if a double quantum dot is in a (1,1) charge state, then tunnelling into a (0,2) spin triplet is forbidden. The emergence of PSB can be difficult to predict, owing to its non-trivial dependence on the spin-orbit interaction and interdot tunnel coupling \cite{sen2023classification}. However, the parameter space for finding PSB is relatively small, predominantly spanning voltages $B1$ and $B2$ \cite{katiraee2026unified}. Recently, a search over Latin hypercube sampled barrier voltage configurations was shown to be sufficient for finding Pauli spin-blockade \cite{carlsson2026automated}, and we employ this method here.

At each barrier voltage configuration, ANITA performs the three-stage pulse sequence shown in Fig.~\ref{fig:fig3}biii, and analyses the resulting charge sensor signal. First, spins are relaxed to the singlet ground state in (0,2), then, an initialisation pulse attempts to create an admixture of singlet and triplet states in (1,1), and finally, a diabatic pulse returns the system to a readout point in (0,2) \cite{petta2005coherent}. In the presence of PSB, the signal distribution becomes bimodal due to spin-dependent tunnelling, as in Fig.~\ref{fig:fig3}c (orange), whereas it remains unimodal otherwise. The mirrored pulse sequence (blue) is performed to confirm that the observed blockade is not caused by charge latching. The prevalence of PSB is quantified from these distributions using maximum-likelihood estimation, and candidate configurations are further validated by acquiring a time-trace of singlet–triplet qubit oscillations using the same voltage pulse points. These oscillations are predominantly driven by $g$-factor differences between the two quantum dots \cite{jirovec2022dynamics}. To conclude this tuning stage, ANITA fine-tunes $B1$ and $B2$ using a Nelder-Mead optimiser to enhance oscillation visibility, leading to the oscillations shown in Fig.~\ref{fig:fig3}f. 

\begin{figure}[t]
    \centering
    \includegraphics[width=\linewidth]{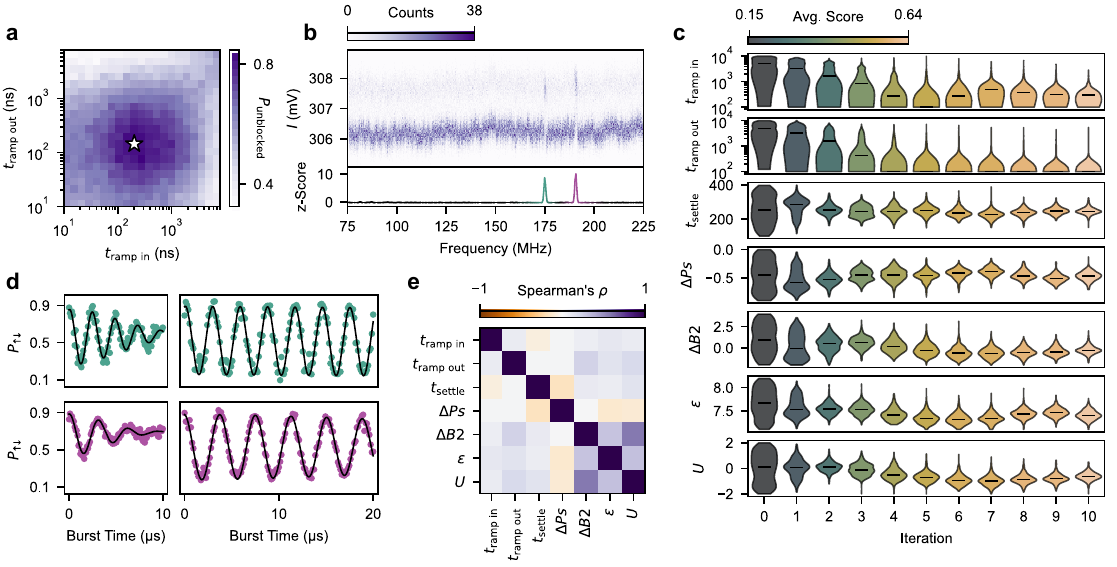}
    \caption{\textbf{Calibrations for a pair of Loss--DiVincenzo qubits.} \textbf{a} Initialisation ($t_\mathrm{ramp\, in}$) and readout ($t_\mathrm{ramp\, out}$) ramp times are automatically calibrated to achieve diabatic passage through the $ST_-$ anticrossing, and adiabatic passage through the $ST_0$ anticrossing (white star). This results in $\ket{\uparrow\downarrow}$ preparation and a predominantly unblocked readout signal over 1000 shots. \textbf{b} Following initialisation, a chirped microwave (1~MHz bandwidth, 50~mV amplitude, 30~\unit{\micro\second} duration) drives one of two transitions, $\ket{\uparrow\downarrow} \leftrightarrow \ket{\uparrow\uparrow}$ or $\ket{\uparrow\downarrow} \leftrightarrow \ket{\downarrow\downarrow}$, when resonant with a spin's Larmor frequency. The readout pulse maps both spin-parallel states to blocked spin triplets, resulting in a redistribution of the charge-sensor signal. A statistical test against the off-resonant background produces large z-scores for detecting these frequencies (turquoise and magenta). \textbf{c} Swarm optimisation simultaneously tunes multiple parameters governing qubit initialisation, operation and readout. An example swarm evolution for 512 particles over 10 iterations is shown: particles initially distributed uniformly across the parameter space converge toward a parameter set associated with a higher average swarm score (see Methods). The best particle reaches a score of 0.917. The median parameter set-points are shown using horizontal black lines. All time axes are in nanoseconds, and voltage axes in millivolts. $\varepsilon$ and $U$ denote components of the displacement from the initialisation point in $(1,1)$ to the readout point in $(0,2)$, measured perpendicular and parallel to the interdot charge transition, respectively. $t_\mathrm{settle}$ is the time after the readout pulse, before the signal is integrated. \textbf{d} Rabi oscillations measured for two Loss--DiVincenzo qubits directly after identifying Larmor resonances (left) and following optimisation (right). Marker colours correspond to lower and upper driving frequencies, as in (b). \textbf{e} Spearman's correlation of optimisation variables, calculated using the top-scoring 5\% of particles across all optimisation iterations in (c). Stronger correlations indicate stronger monotonic relationships between variables among high-scoring configurations, with the sign indicating whether the variables tend to vary in the same or opposite directions.}
    \label{fig:fig4}
\end{figure}

Moving from a baseband controlled singlet-triplet qubit to a pair of microwave-driven Loss--DiVincenzo qubits requires locating the Larmor frequency of each spin. ANITA uses a modified version of the three-stage pulse sequence to complete this task, keeping all dc voltages fixed from the previous stage. After relaxation in (0,2), spins are initialised in the $\ket{\uparrow\downarrow}$ state via slow adiabatic passage to (1,1) \cite{kelly2026identification}. The voltage ramp time to prepare this state is calibrated using the measurement shown in Fig.~\ref{fig:fig4}a. A chirped microwave burst is then applied for 30 \unit{\micro\second} (1 MHz bandwidth) via P1, before pulsing back to the readout point in (0,2). If there is spectral overlap between the chirp and either of the spin's Larmor frequencies, there exists a finite probability of transitioning the system into either $\ket{\downarrow\downarrow}$ or $\ket{\uparrow\uparrow}$ states, both of which map to a spin triplet during the readout pulse. This appears as an abrupt change in the distribution of the sensor signal, owing to PSB, as shown in Fig.~\ref{fig:fig4}b. ANITA detects this change using a statistical test, which is more robust to non-stationary noise and baseline drift than conventional thresholding and peak detection (see Methods). To conclude this tuning stage, ANITA applies a coherent microwave drive at each detected Larmor frequency, generating Rabi oscillations as a function of the drive time, shown in Fig.~\ref{fig:fig4}d (left).

A well-calibrated $X$ gate on each qubit is a desirable starting point for subsequent studies. Together with virtual $Z$ gates, realized through phase offsets, it forms a universal set of single-qubit operations. For $X$ gate calibration, ANITA offers a lightweight alternative to the CMA-ES algorithm used in Ref.~\cite{katiraee2026unified}, instead employing particle swarm optimisation (PSO). This module is launched manually after the otherwise fully autonomous spin qubit tune-up, leaving the number of optimisation parameters and computational effort at the user's discretion. In Fig.~\ref{fig:fig4}c, we show an example PSO run in a seven-dimensional parameter space. In principle, any combination of ramp times, microwave burst frequency, burst time, voltage pulse-points, sensor position, readout duration, and settling times (both before driving and readout) can be treated as optimisation variables. 

Each particle is initialised with a unique set of values across variables, defining its position, together with an associated velocity vector. The optimisation objective is built from two complementary experiments, executed by each particle. The first experiment consists of $|\!\!\uparrow \downarrow\rangle$ initialisation followed by readout, while the second experiment inserts an $X$-rotation before the readout pulse. Ideally, these experiments produce maximally separated readout signal distributions; the first maps to an unblocked singlet state and the second to a blocked triplet. The score is defined by the difference in these distributions (see Methods). Particles iteratively update their positions based on their own score and the best found across the swarm, progressively converging onto a high-performing parameter set, as shown in Fig.~\ref{fig:fig4}c. Here, the best-scoring particle improved by $\approx 43\%$ between iterations 0 and 10, with the median score across particles improving by nearly 500\%. Using the PSO module of ANITA, it is possible to achieve a marked improvement in the visibility and coherence of Rabi oscillations on a time scale of $\sim$20 minutes, leading to the oscillations shown in Fig.~\ref{fig:fig4}d (right). The use of this module has been central in systematically studying decoherence sweet spots as a function of magnetic field orientation \cite{poggiali2026common}. 

\section{Discussion}\label{discussion}
In this work, we presented an automated end-to-end solution for tuning spin qubits via charge sensing in a modular crossbar architecture. Using a tile of QARPET \cite{tosato2026crossbar} as experimental validation, our framework, ANITA, completed an unassisted tune-up of both a singlet-triplet qubit and a pair of Loss--DiVincenzo qubits within 1 hour. The key advantage of this automation is that it eliminates the need for human supervision, allowing tune-ups to be executed back-to-back and around the clock, facilitating faster characterisation.

ANITA integrates multiple tuning stages within a single closed-loop pipeline, off-loading coordination that a patchwork of prior tuning methods \cite{hickie2024automated, van2025automated, van2025all, marchand2025end, rao2025modular, carlsson2026automated} would otherwise require a human operator to perform. ANITA is formalised as an extended finite-state machine, conditioning progression between tuning stages on the success of previous ones. All machine learning models are trained exclusively on simulated data, agnostic to both material- and measurement-specific noise. In devices with gate counts or geometries that present a different number of optimisation variables than shown here, our methods are immediately extensible, provided the measurements supplied for scoring retain the same dimensionality. Furthermore, the use of computationally efficient models means that ANITA could be readily implemented on field-programmable gate arrays, enabling low-latency control in the future. 

An important next step will be to validate ANITA across many individually addressable tiles and across different crossbar devices. Fallback paths, while not invoked for the presented data, are built-in capabilities that provide a strong foundation for addressing tile-to-tile and chip-to-chip variability. Data accumulated over successive tiles could be used to construct informed priors and tighten parameter bounds to further accelerate tuning. We envisage a reciprocal process in which continued deployment of ANITA advances our understanding of spin-based quantum devices and materials, which in turn refines automated workflows. Ultimately, we anticipate that reducing the time and effort required for device benchmarking will expedite the development of larger-scale and more performant quantum systems.

\section{Methods}\label{methods}
\subsection{Experimental setup}

The device used in this work was fabricated following the recipe described in Ref.~\cite{stehouwer2025exploiting}, on a Ge/SiGe heterostructure grown according to Ref.~\cite{stehouwer2023germanium}. Ohmic contacts were formed by diffusing 30~nm of Pt in a rapid thermal process at 400\unit{\celsius}, followed by three Ti/Pd metallisations to define each gate layer. In order of their deposition, these are: screening gate (3/17~nm), barrier gates (3/27~nm), plunger gates (3/37~nm). Gates were isolated using $\mathrm{Al_2O_3}$ grown by atomic layer deposition at 300\unit{\celsius}, with 7~nm deposited after ohmic diffusion and 5~nm between successive gate layers. All patterning was done by electron-beam lithography, and all deposition by electron-beam evaporation at 3~\unit{\nano\meter\per\minute} for Ti and 6~\unit{\nano\meter\per\minute} for Pd and Pt.
  
All measurements were performed in a Bluefors LD400 dilution refrigerator at a mixing-chamber temperature of $\approx$150~mK. Magnetic fields were applied using a three-axis vector magnet from American Magnetics Inc. Gate voltages were supplied by an SPI rack with D5a modules for d.c. biasing, and by a Qblox Cluster with QCM modules for baseband control and a QRM module for readout. The sample was mounted on a custom printed circuit board, which combines d.c. and baseband signals on the gates via bias tees, and includes an off-chip 3~\unit{\micro\henry} NbTiN superconducting inductive element to form part of the readout tank circuit. The readout tone, applied at the tank circuit's resonance of $\approx$77.5~MHz, was attenuated 30~dB at the cryogenic stages and routed to the sample via a Mini-Circuits ZEDC-15-2B directional coupler. The reflected signal was amplified 30~dB by a Cosmic Microwave Technologies CMT-BA1 low-noise cryogenic amplifier at the 4~K stage, and a further 40~dB at room temperature by a custom pre-amplifier. All baseband lines were attenuated 12~dB, distributed across the cryogenic stages.

For the particular QARPET tile studied here, microwave lines were only bonded to plunger gates Ps, P1, P2 and B2, and so the $Bs$ voltage axis was swept using the D5a, rather than the QCM, during the sensor tuning stage. Continuous microwave bursts were generated by the QCM, which has a 400~MHz analog bandwidth.

\subsection{Neural-network models}
ANITA uses three neural-network models to interpret charge stability diagrams: the DotRegimeClassifier, the TriplePointDetector, and the InterdotRegressor. Each model uses convolutional feature extraction together with attention-based modules and specific encoder–decoder architectures tailored to the data semantics of each tuning stage. This task-specific design gives each model task-specific inductive biases, rather than imposing a shared prediction structure across CSDs where feature resolutions differ.

The DotRegimeClassifier, used during double quantum dot tuning, has a hierarchical deformable transformer architecture \cite{zhu2020deformable}. Higher-resolution feature maps provide global regime information, while deeper representations refine regressed quantities, including the transition-line distances ($d_i$) and tunnel coupling ($t_c$). Because this tuning stage experiences the noisiest CSD inputs, an auxiliary prediction head is used for contrastive learning \cite{khosla2020supervised}. During training, this head encourages the network to learn representations that are less sensitive to spurious features. The TriplePointDetector, used to detect triple points and their connections as in Fig.~\ref{fig:fig3}a, has a similar base architecture but richer positional embeddings and deeper representations in its prediction heads to improve localisation performance. In particular, an adjacency head incorporates the model's own triple-point coordinate predictions along with their geometric relationships. Finally, the InterdotRegressor, used to fit charge transition lines about an interdot feature as in Fig.~\ref{fig:fig3}bii, outputs eight angles. These angles fully parametrise the transition line geometry, allowing the interdot axis and candidate metastable regions to be derived analytically. This network implements a U-Net-like Transformer variant \cite{yeom2025u}. Using feature fusion, spatial information is propagated across network levels, aligning features, and enabling precise regression.

All models are trained using exclusively simulated data, generated using QArray \cite{van2024qarray, van2024codebase}. Further details on network architectures, data preparation, training, and benchmarks can be found in Supplementary Notes \ref{app:model_arch} through \ref{app:benchmarks}.

\subsection{Optimisation objectives and detection algorithms}
\subsubsection{Sensor tuning}
The charge sensor score is built from four values: $h$, the peak Fourier amplitude associated with the Coulomb peak periodicity; $h^\prime$, the peak Fourier amplitude associated with spurious Coulomb peaks, which we restrict to be parallel to $Ps$; $\sigma^2_h$, the variance along the direction associated with $h$; and $\sigma^2_\perp$, the variance along the direction orthogonal to $h$. The algorithmic flow for calculating each quantity is provided in Fig.~\ref{fig:fig12}a. The score function reads,
\begin{equation} \label{eq:sensor_score}
    \mathrm{sensor\ score} = (h - h') \cdot 4\left|\sigma^2_h - \sigma^2_\perp\right|.
\end{equation}

The first term quantifies which periodicity is dominant -- along a direction that couples to both $Ps$ and $Bs$, or only to $Ps$. Owing to the shared ohmic design of QARPET, if a sensing dot forms in any other tile that shares the same Ps gate line, its own Coulomb peaks are read out in addition to those of the targeted tile. This spurious periodicity inflates $h'$ to penalise the score. The second term measures the separability of Coulomb peaks. When Coulomb peak features resolve poorly, or have a two-fold periodicity, both variances are similar and the score degrades accordingly. The factor `4' bounds this term between 0 and 1.

\subsubsection{Double quantum dot tuning}
The quantum dot score is constructed from the outputs of the DotRegimeClassifier: $P_{k\, \in\, \{\mathrm{L}, \mathrm{R}, \mathrm{B}\}}$, the softmax probabilities for each dot regime; $d_{i\, \in\, \{\mathrm{L}, \mathrm{R}\}}$, the perpendicular distance from the upper-right corner of the charge stability diagram to the first charge transition of each quantum dot, and the tunnel-coupling $t_c$. After appropriate rescaling (see Supplementary Note \ref{app:dqd_score}), the predictions are multiplied by a fixed vector of weights $\mathbf{w}$ to yield the score    
\begin{align} \label{eq:dqd_score}
    \mathrm{dot\ score} &= \xi \cdot[P_\mathrm{L}, P_\mathrm{R}, P_\mathrm{B}, f(d_\mathrm{L}), f(d_\mathrm{R}), g(t_c)] \cdot \mathbf{w}^\mathrm{T}, \\[2mm]
    \mathbf{w} &= [0.15, 0.15, 0.45, 0.2, 0.2, 0.15]^\mathrm{T}.
\end{align}
The elements of $\mathbf{w}$ are commensurate with the importance of each score contribution in reaching the target regime and ensure smoothness across the objective landscape, as explained in the main text. $\xi$ is a renormalisation factor used to suppress the score for out-of-distribution charge stability diagrams (CSDs), explained further in Supplementary Note \ref{app:dqd_score}. $f(d_i) \in [0,1]$ generates a reward proportional to $d_i$, while $g(t_c) \in [0,1]$ reaches a maximum at a $t_c^\mathrm{target}=0.15$ and decays exponentially.

We note that the model's predicted $t_c$ should not be interpreted as an absolute physical quantity. Our training data does, however, faithfully capture the dependence of the interdot transition width and curvature on $t_c$, allowing its predictions to serve as a valuable optimisation signal in experiments. A further theoretical analysis is provided in Supplementary Note \ref{app:tc_maths}. The envelope of $g(t_c)$ was chosen by visually inspecting hundreds of simulated CSDs spanning a range of parameter settings. This is sufficient for the double quantum dot tuning stage, because the barrier gate voltage $vB2$, the main determinant of tunnel-coupling, is subsequently fine-tuned during the PSB tuning stage.

\subsubsection{Pauli spin-blockade tuning}
Readers are referred to Ref.~\cite{carlsson2026automated} for full details on Pauli spin-blockade (PSB) criteria and their calculations. In summary, the set of four readout signal distributions shown in Fig.~\ref{fig:fig3}c, acquired at each barrier voltage configuration, is used to assign an outcome among: `No PSB', `Top PSB', `Bottom PSB' and `Latching'. Subsequently, the weight of the blocked signal component is extracted, and its difference between pulsing directions equates to the PSB score. For the (1,1)--(0,2) interdot charge transition studied here, PSB is deemed present only when a `Bottom PSB' outcome is assigned and the score exceeds 0.2. Since the evolution frequency between singlet and triplet states is initially unknown, the dwell period between initialisation and readout pulses is varied uniformly between 20 --- 420~ns in 40~ns increments. Unlike in Ref.~\cite{carlsson2026automated}, the ramp time for all initialisation pulses (second marker in the sequences shown in Fig.~\ref{fig:fig3}biii) is also varied to encourage singlet-triplet mixing. We use 5 values on a logarithmic grid between 1~ns and 10~\unit{\micro\second}. Each combination of ramp and dwell times is repeated over 50 cycles per sequence, giving a total of $5\times11\times50 = 2750$ shots for each readout signal distribution.

Time traces of singlet-triplet oscillations, used to verify PSB, are fitted to the following function:
\begin{equation}
    A \cdot\exp{\left\{-(t/\tau)^\alpha \right\}} \cdot \sin{\left(2\pi ft + \phi \right)} + mt + C,
\end{equation}
with $A$, $C$, $m$, $\tau$, $\alpha$, $f$ and $\phi$ as free parameters. The coefficient of determination must satisfy $R^2 > 0.5$ for ANITA to continue with optimisation, during which traces of duration $2/f$ (2 periods) are acquired to reduce measurement time. The visibility being optimised, as plotted in Fig.~\ref{fig:fig3}d (right), is defined as $2A$.

\subsubsection{Ramp time calibration}
Following a ramp calibration measurement, as in Fig.~\ref{fig:fig4}a, a two-component Gaussian mixture model (GMM) is fitted to the distribution of charge-sensor signals for each combination of ramp-in and ramp-out times. The fraction of shots assigned to the higher-mean component, $f_\mathrm{high}$, is used to construct a state-fraction map. The map is smoothed using a Gaussian filter with standard deviation $\sigma$ equal to \nicefrac{1}{30} the scan size to reduce local noise fluctuations. As it is not known \textit{a priori} whether higher- or lower-valued sensor signals correspond to an unblocked state, the calibration is designed to be agnostic to this assignment. We define a state contrast as 
\begin{equation}
    C = \left|f_\mathrm{high}-(1 - f_\mathrm{high})\right| = \left|2f_\mathrm{high}-1\right|,
\end{equation}
and select the ramp-time combination that maximises $C$. This criterion identifies ramp times for preparing the $\ket{\uparrow\downarrow}$ state (either a peak or trough in the state-fraction map) without requiring the correspondence between sensor signal and spin state to be known.

A 20~\unit{\micro\second} idling period is placed after the ramp-in to allow residual singlet–triplet oscillations to decohere. Without this delay, multiple high-contrast regions can obscure the optimal calibration point. This behaviour is reproduced in simulations shown in Supplementary Note \ref{app:ramp_sims}.

\subsubsection{Larmor peak detection}
The peak detection algorithm works by fitting all readout shots within a sliding frequency window, centred at $f_k$, to a two-component Gaussian mixture model (GMM). The window size, set to 3, is made sufficiently large to cover the chirp bandwidth. The GMM provides soft assignments of each shot to the two components, expressed through probabilities $p_k(x_{k,i})$, with $k$ the window index and $i$ the shot index. Using a weak prior, these probabilities are used to construct a Beta posterior, parametrised by $\theta_k$, via conjugate updating. The per-window posteriors indicate whether window $k$ is predominantly characterised by high- or low-valued shot signals.

Larmor resonances are detected using hypothesis testing: the null-hypothesis is that $\theta_k$ is drawn from an underlying distribution consistent with the majority of remaining frequency windows, whereas the alternative hypothesis is that the window contains an anomalous shot signal distribution. The evidence against the null hypothesis is quantified by a Bayes factor $\mathcal{B}_k$, which is standardised according to,
\begin{equation} \label{eq:bayes_z}
    z_k = \frac{\log \mathcal{B}_k - \overline{\log \mathcal{B}}}{\sigma_{\log \mathcal{B}}},
\end{equation}
Here, $\overline{\log \mathcal{B}}$ and $\sigma_{\log \mathcal{B}}$ are the mean and standard deviation of $\log \mathcal{B}_k$ across frequency windows. A frequency window is flagged when $z_k>3$, and contiguous flagged windows are merged by binary dilation with a gap tolerance of $\lfloor (f_{k+1} - f_k) / 2 \rfloor$. The centroid of each merged region defines a detected Larmor frequency. If more than two resonances are detected, only the two with the largest z-scores are retained.

Complete mathematical definitions are given in Supplementary Note \ref{app:larmor_peak}, along with support for the noise robustness of this peak-finding method.

\subsubsection{\textit{X} gate optimisation}
For the $X$ gate optimisation of Loss--DiVincenzo qubits, we denote the shot signals from each of the two experiments, each consisting of $N$ shots, as
\begin{equation}
    \mathbf{z_0} = \{z_{0,1}, ..., z_{0, N}\}, \qquad \mathbf{z_1} = \{z_{1,1}, ..., z_{1, N}\}.
\end{equation}
A post-hoc threshold $t$ is calculated as the mean over all shots,
\begin{equation}
    t = \frac{1}{2N} \sum_{j=1}^{N} \left( z_{0,j} + z_{1,j} \right)
\end{equation}
and the number of shots from each experiment that exceed the threshold is
\begin{equation}
    S_i = \sum_j^N\mathbb{I}\left( z_{i,j} > t \right), \qquad i\in\{0,1\}, 
\end{equation}
where $\mathbb{I}(\cdot)$ is the indicator function. The score function is then, 
\begin{equation} \label{eq:vis_score}
    \mathrm{score} = \frac{\left|{S_0 - S_1}\right|}{N}.
\end{equation}
Evaluating $t$ for each particle is computationally inexpensive, yet embeds a measure of readout separability into the optimisation objective without explicit modelling of the signal distributions. Because $t$ is recomputed at every evaluation, the score is also invariant to offset and gain changes in the sensor signal, adding drift stability between optimiser iterations, which was a limitation of

\subsection{Gate virtualisation}
Gate virtualisation is used to compensate cross-talk induced shifts in a quantum dot's electrochemical potential when voltages on neighbouring gates are varied. Automated gate virtualisation is carried out at two stages, first, to stabilise the charge sensor during double quantum-dot tuning (and the stages that follow), and second, to stabilise the (0,2)--(1,1) interdot charge transition during Pauli-spin blockade tuning. 

To stabilise the sensor, $P1$, $P2$, $B1$ and $B2$ are stepped sequentially, and a two-dimensional $P1$ vs. $P2$ scan is acquired at each step. All measurement parameters are provided in Table~\ref{tab:framework_params}. The peak position of the sensor in each scan is extracted via linear regression, and the peak's perpendicular distance to the scan's bottom left corner is tracked. The accumulated displacement per unit voltage on gate $i\in\{\mathrm{P1}, \mathrm{P2}, \mathrm{B1}, \mathrm{B2}\}$ is denoted by a cross-coupling ratio $\alpha_i$. The same quantity for when $Ps$ is stepped is denoted $\alpha_{s}$. For a voltage increment $\delta V_i$ on gate $i$, the resultant compensating voltage to be applied to Ps is $-\frac{\alpha_i}{\alpha_s} \delta V_i$. Five gate voltage steps are used in the fitting of each $\alpha_{\{i,s\}}$, applied symmetrically. At the middle voltage configuration, the sensor is automatically pre-calibrated to sit on the Coulomb peak to maximise the contrast between voltage scans.

To stabilise the (0,2)--(1,1) interdot charge transition, $B1$ and $B2$ are stepped sequentially and a $P1$ vs. $P2$ scan is acquired at each step. The interdot transition's midpoint is tracked using the InterdotRegressor. The midpoint's gradient along each plunger axis $j$ with respect to the voltage on barrier gate $k$ is denoted $m_{jk}$, extracted by a linear fit. For a barrier voltage increment $\delta V_k$, the compensating voltage to be applied on plunger gate $P_j$ is $- m_{jk} \delta V_k$. Three barrier-voltage steps are used to fit each gradient, with the interdot transition automatically centred at the middle voltage configuration.

\subsection{Dynamic sensor re-calibration}
Although sensor virtualisation is used, staying on the flank of a specific sensing peak is not guaranteed for large increments to voltages $vP1$, $vP2$, $vB1$ and $vB2$. Therefore, a $Ps$ trace is acquired at every iteration of double quantum dot and PSB tuning stages, centred on the current $Ps$ voltage setting. The response is smoothed using a Savitzky–Golay filter, and Coulomb peaks are identified using a prominence threshold set to \nicefrac{1}{3} the trace's signal range. $Ps$ is fine-tuned to a point of maximum absolute gradient on either the left or right flank, selected at random, of the most prominent Coulomb peak. During optimisation of singlet-triplet oscillations, the centre of the $Ps$ trace is fixed at the value at which the PSB tuning stage succeeded. 

A record of the best-so-far peak prominence is kept during tuning. If the most-recent prominence exceeds the recorded value, it becomes updated. If the prominence falls below 50\% of the recorded value, the sensor is returned to the $Ps$ and $Bs$ setpoints at which the sensor tuning stage finished. From here, a coarse re-calibration is performed: a two-dimensional $Ps$ vs. $Bs$ scan is acquired followed by Gaussian-smoothing, background-plane subtraction, and row-wise normalisation. The windowed variance is re-computed and the highest variance window is used to determine new $Ps$ and $Bs$ setpoints for a repeat of the fine-tuning calibration. Crucially, the midpoint of the coarse re-calibration window remains unchanged to prevent drift. In both the initial Sensor Tuning stage and the coarse re-calibration, only the central 60\% of the voltage scan window is considered to avoid edge effects.

\subsection{Navigating to target charge states}
To enable accurate charge state labelling, the voltage swing used by the charge state navigation stage is made sufficiently large to enclose multiple interdot charge transitions as well as the depletion region. For each attempt to locate the (0,2)--(1,1) charge transition, a $vP1$ vs. $vP2$ scan is evaluated by the TriplePointDetector, followed by conditional logic. If no triple points are detected, the scan centre is translated toward the bottom left by decreasing both plunger voltages by the scan's half-swing. If triple points are detected, the triple point pair nearest the top-right corner of the scan is identified as the candidate (0,1)--(1,0) charge transition. If this candidate is not sufficiently centred (see Table \ref{tab:framework_params}), the plunger gate voltages are adjusted to re-centre the scan. Once centred, the algorithm checks for the presence of $(0,2)$--$(1,1)$ and $(2,0)$--$(1,1)$ transitions. If both are present, the plunger gate voltages are centred onto the (0,2)--(1,1) transition and parameters for subsequent tuning stages are updated. If either transition is absent, the scan is retried. This procedure is repeated for up to 5 attempts, after which the stage is deemed to have failed and control passes to the fallback mechanism described in Table~\ref{tab:fallback_map}.

\backmatter

\section{Data Availability}

All data and analysis scripts supporting the contents of this manuscript will be available to download from a Zenodo repository upon publication.

\section{Code Availability} \label{sec:}

Code and software developed for this study will be available via GitHub upon publication.

\section{Acknowledgements}

The authors would like to thank Sander De Snoo for software support. 

\noindent This work was supported by the Netherlands Organization for Scientific Research (NWO/OCW) via the Frontiers of Nanoscience program Open Competition Domain Science -- M program. The authors acknowledge support from the European Union through the IGNITE project (Grant Agreement No. 101069515) and the QLSI project (Grant Agreement No. 951852). This research was sponsored in part by the United States Army Research Office (Awards No. W911NF-23-1-0110 \& W911NF-24-2-0043), and by The Netherlands Ministry of Defence (Award No. QuBits R23/009). The views, conclusions, and recommendations contained in this document are those of the authors and are not necessarily endorsed nor should they be interpreted as representing the official policies, either expressed or implied, of the Army Research Office (ARO) or the U.S. Government, or The Netherlands Ministry of Defence. N.A. acknowledges support from the European Research Council (Grant Agreement No. 948932) and the Royal Society (URF-R1-191150). C.C. acknowledges support from the UKRI Doctoral Training Partnership related to EP/W524311/1 (project ref. 2887634).

\section{Author Contributions}

C.C. designed and implemented the automation pipeline with input from F.P. and A.E. F.P. fabricated the device on a heterostructure provided by L.S. and carried out initial device screening jointly with A.E. C.C. trained the machine learning models, and performed the experiments and analysis. B.v.S. and D.C., supervised by M.V., developed the swarm optimisation module. N.A. and G.S. co-supervised the project. C.C. wrote the manuscript with input from all authors.

\section{Competing Interests}
G.S. and M.V. are founding advisors of Groove Quantum BV and declare equity interests. N.A. is a founder of QuantrolOx, which develops machine learning-based software for quantum control. All other authors declare no competing interests.

\putbib 
\renewcommand{\refname}{Supplementary References}
\end{bibunit}

\clearpage

\begin{appendices}
\pagenumbering{arabic}\setcounter{page}{1}
\begin{bibunit}

\begingroup
\centering
{\LARGE Supplementary Information: Fully autonomous tuning of a modular spin qubit tile\par}
\vspace{1.5em}

{\large
Cornelius Carlsson\textsuperscript{1,*},
Federico Poggiali\textsuperscript{2},
Asser Elsayed\textsuperscript{2},
Barnaby van Straaten\textsuperscript{2},
Damien Crielaard\textsuperscript{2},
Lucas Stehouwer\textsuperscript{2},
Menno Veldhorst\textsuperscript{2},
Giordano Scappucci\textsuperscript{2},
Natalia Ares\textsuperscript{1,*}\par}
\vspace{1em}

{\small
\textsuperscript{1}Department of Engineering Science, University of Oxford, Oxford OX1 3PJ, United Kingdom\par
\textsuperscript{2}QuTech and Kavli Institute of Nanoscience, Delft University of Technology, P.O. Box 5046, 2600 GA Delft, The Netherlands\par
\vspace{0.5em}
\textsuperscript{*}Corresponding authors: cornelius.carlsson@spc.ox.ac.uk, natalia.ares@eng.ox.ac.uk\par}
\vspace{2em}
\endgroup

\makeatletter
\setcounter{secnumdepth}{3}
\setcounter{section}{0}
\counterwithout{figure}{section}
\counterwithout{table}{section}
\counterwithout{equation}{section}
\setcounter{figure}{0}\setcounter{table}{0}\setcounter{equation}{0}
\renewcommand\thesection{S\arabic{section}}
\renewcommand\thefigure{S\arabic{figure}}
\renewcommand\thetable{S\arabic{table}}
\renewcommand\theequation{S\arabic{equation}}
\renewcommand\theHsection{supp.\arabic{section}}   
\renewcommand\theHfigure{supp.\arabic{figure}}
\renewcommand\theHtable{supp.\arabic{table}}
\renewcommand\theHequation{supp.\arabic{equation}}

\def\@seccntformat#1{\@nameuse{supp@num@#1}}
\def\supp@num@section{\thesection:\enspace}

\let\supp@orig@addcontentsline\addcontentsline
\renewcommand\addcontentsline[3]{\supp@orig@addcontentsline{sto}{#2}{#3}}

\newdimen\supp@ind
\newcommand\supp@line[3]{\@dottedtocline{1}{#1}{1.5em}{#2}{#3}}
\newcommand\supptableofcontents{%
  \section*{Contents}%
  \begingroup
  \setcounter{tocdepth}{3}%
  \def\l@section##1##2{\global\supp@ind=0pt \addvspace{1ex}%
    {\bfseries\def\numberline####1{####1:\enspace}\supp@line{0pt}{##1}{##2}}}%
  \def\l@subsection##1##2{\global\supp@ind=1.5em
    {\def\numberline####1{}\supp@line{1.5em}{##1}{##2}}}%
  \def\l@subsubsection##1##2{\global\supp@ind=3em
    {\def\numberline####1{}\supp@line{3em}{##1}{##2}}}%
  \def\l@figure##1##2{{\small\def\numberline####1{Figure ####1:\enspace}%
    \supp@line{\dimexpr\supp@ind+1.5em\relax}{##1}{##2}}}%
  \def\l@table##1##2{{\small\def\numberline####1{Table ####1:\enspace}%
    \supp@line{\dimexpr\supp@ind+1.5em\relax}{##1}{##2}}}%
  \@starttoc{sto}%
  \endgroup}
\makeatother

\supptableofcontents
\clearpage

\section{Extended Data} \label{app:extended_data}

\begin{figure}[ht]
    \centering
    \includegraphics[width=\linewidth]{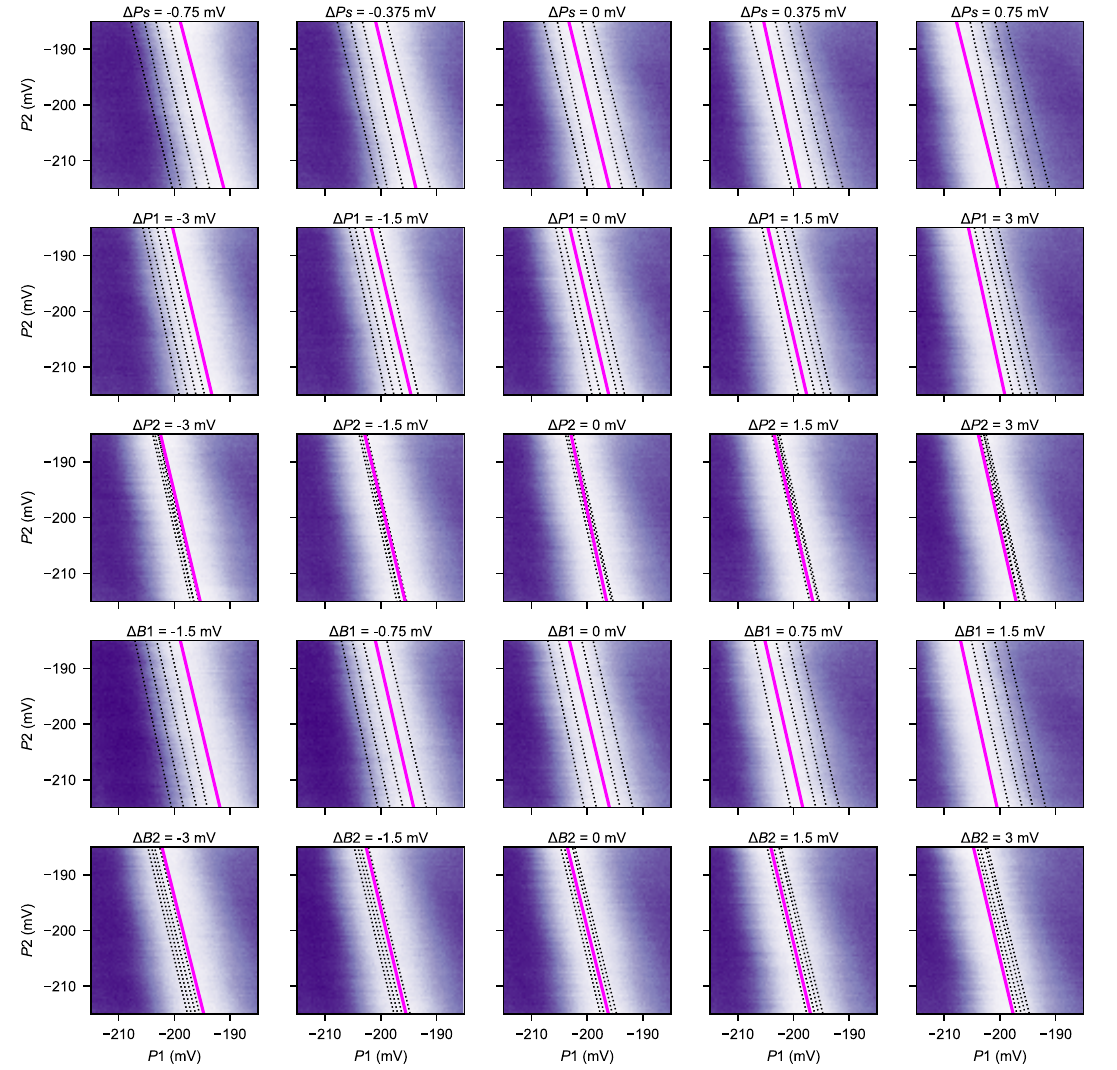}
    \caption[Sensor virtualisation]{\textbf{Sensor virtualisation measurements.} Each row of panels contains measurements of $P1$ vs. $P2$ at five different increments on a particular gate voltage. From top to bottom, the gate voltage that changes is: $Ps$, $P1$, $P2$, $B1$, and $B2$. The gate and its voltage change is indicated above each panel. For changes to $P1$ and $P2$, offsets in $x$- and $y$- axis ticks have been omitted for clarity. The magenta line in each panel shows the fitted position of the sensor's Coulomb peak. Dashed lines are included as a visual guide for the sensor position in the remainder of panels in the same row.}
    \label{fig:fig5}
\end{figure}

\begin{figure}[ht]
    \centering
    \includegraphics[width=\linewidth]{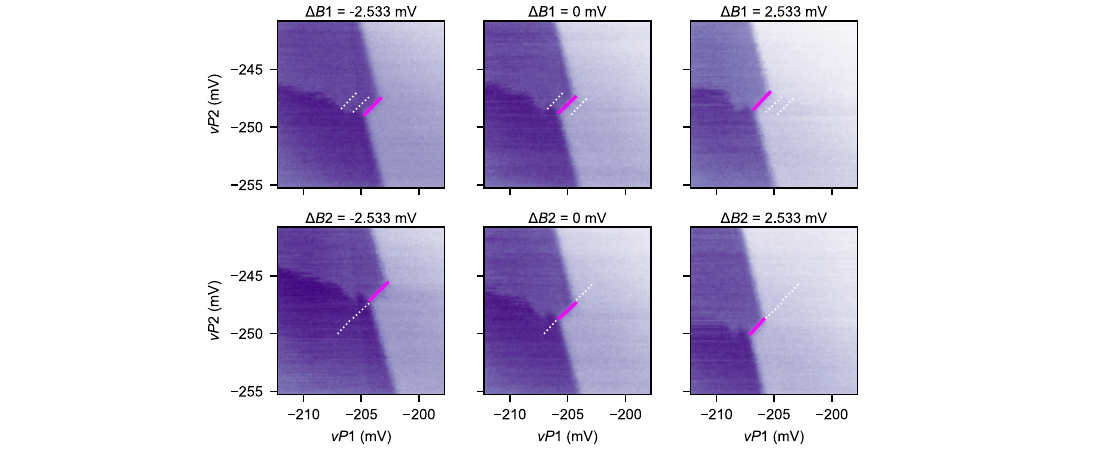}
    \caption[Barrier virtualisation]{\textbf{Barrier virtualisation measurements.} Each row of panels contains measurements of $P1$ vs. $P2$ at three different voltage increments on a particular barrier gate. The first row varies the voltage on B1 and the second row varies the voltage on B2. The gate and its voltage change is indicated above each panel. The magenta line in each panel shows the position of the interdot charge transition (IDT), as extracted by the InterdotRegressor. Dashed lines are included as a visual guide for the IDT position in the remainder of panels in the same row.}
    \label{fig:fig6}
\end{figure}

\begin{figure}[hb]
    \centering
    \includegraphics[width=\linewidth]{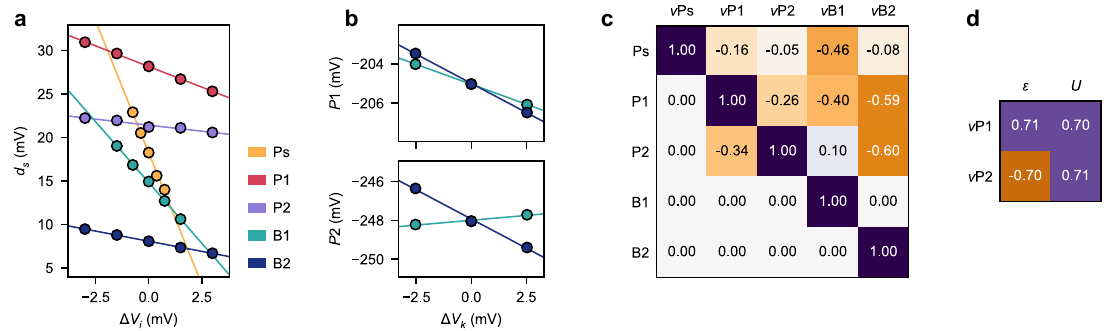}
    \caption[Autonomous virtualisation summary]{\textbf{Autonomous virtualisation summary.} \textbf{a} Perpendicular distance ($d_s$) from the fitted sensor peak in Fig.~\ref{fig:fig5} to the bottom left corner of the scan. Five markers are shown for each gate, corresponding to the five calibration measurements. Lines of best fit are shown for each marker collection, offset vertically for clarity. We denote the slopes of these lines as $\alpha_i$. \textbf{b} Midpoint of the interdot charge transition (IDT) as a function of the barrier gate voltage increment, decomposed along $P1$ (top) and $P2$ (bottom) voltage axes. Linear fits are shown. The colour coding matches the legend shown in (a). \textbf{c} Gate virtualisation matrix extracted automatically by ANITA. Elements in the Ps row are calculated by taking ratios $\alpha_i / \alpha_\mathrm{Ps}$. Barrier elements in P1 and P2 rows are calculated directly from the slopes in (b). Plunger-plunger elements are calculated from the average slopes of reservoir transition lines, predicted by the InterdotRegressor using the data in Fig.~\ref{fig:fig6}. \textbf{d} Detuning voltage ($\varepsilon$) and charging voltage ($U$) axes constructed from $vP1$ and $vP2$, along which the pulse amplitude is varied in Fig.~\ref{fig:fig4}c of the main text.}
    \label{fig:fig7}
\end{figure}

\clearpage

\begin{figure}[p]
    \centering
    \includegraphics[width=\linewidth]{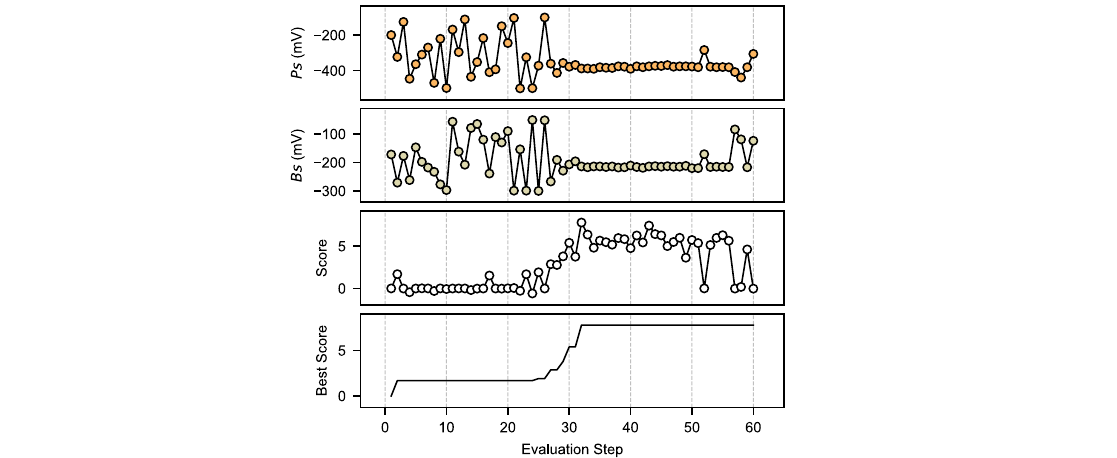}
    \caption[Sensor tuning gate voltage configurations]{\textbf{Gate voltage configurations during sensor tuning.} Voltages $Ps$ and $Bs$ are optimised to maximise the score function presented in \eqref{eq:sensor_score} of the Methods. The first 20 evaluation steps are carried out at randomly sampled voltage configurations, with the remaining 40 being guided by an acquisition function (see Table ~\ref{tab:optimiser_params}). The optimal configuration is found by evaluation step 32, after which gate voltage configurations are predominantly guided by the posterior variance of the underlying Gaussian process.}
    \label{fig:fig8}
\end{figure}

\clearpage

\begin{figure}[p]
    \centering
    \includegraphics[width=\linewidth]{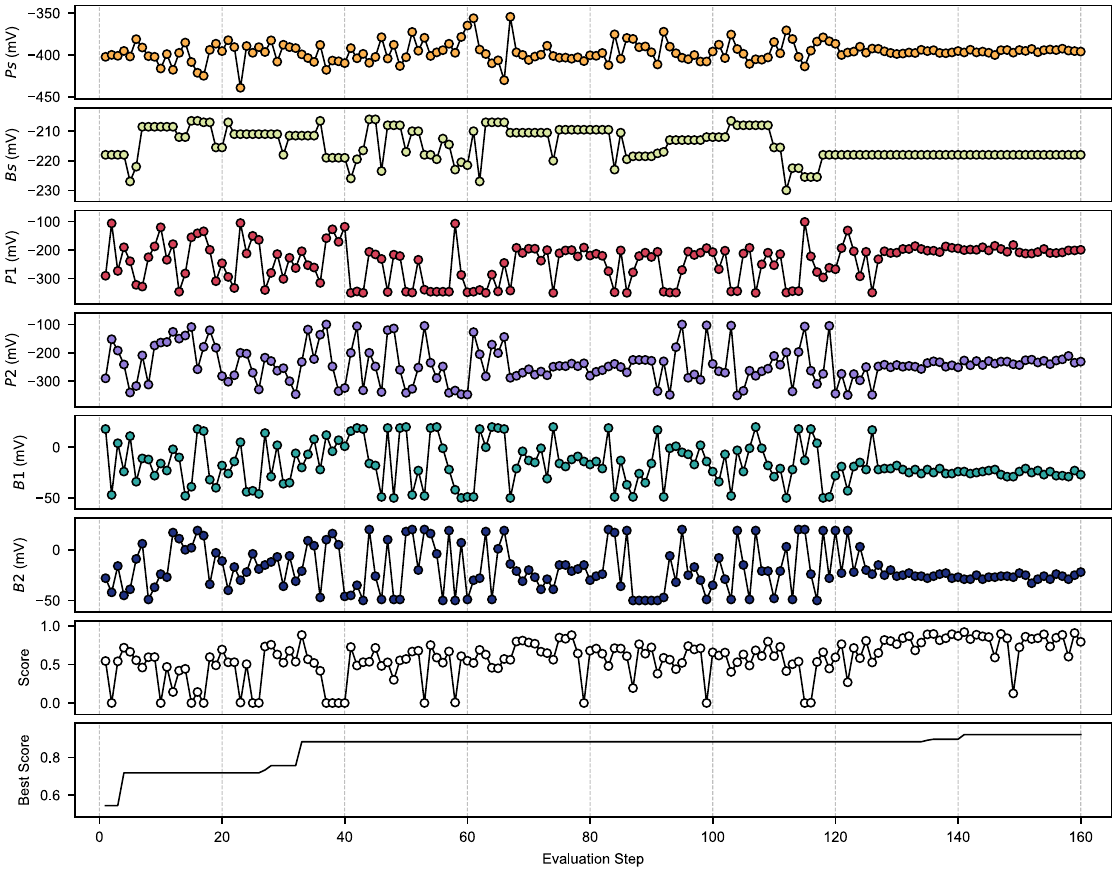}
    \caption[Double quantum dot tuning gate voltage configurations]{\textbf{Gate voltage configurations during double quantum dot tuning.} Voltages $P1$, $P2$, $B1$ and $B2$ are optimised to maximise the score function presented in \eqref{eq:dqd_score} of the Methods. The first 40 evaluation steps are carried out at randomly sampled voltage configurations, with the remaining 120 being guided by an acquisition function (see Table ~\ref{tab:optimiser_params}). The optimal configuration is found by evaluation step 141. A changing $Ps$ (orange) is a consequence of the optimised gates being virtualised with respect to the sensing dot, in addition to the sensor being fine-tuned at each evaluation step. Automatic calls of the sensor's coarse recalibration procedure, described in the Methods, is visible through a change in $Bs$ (yellow).}
    \label{fig:fig9}
\end{figure}

\clearpage

\begin{figure}[p]
    \centering
    \includegraphics[width=\linewidth]{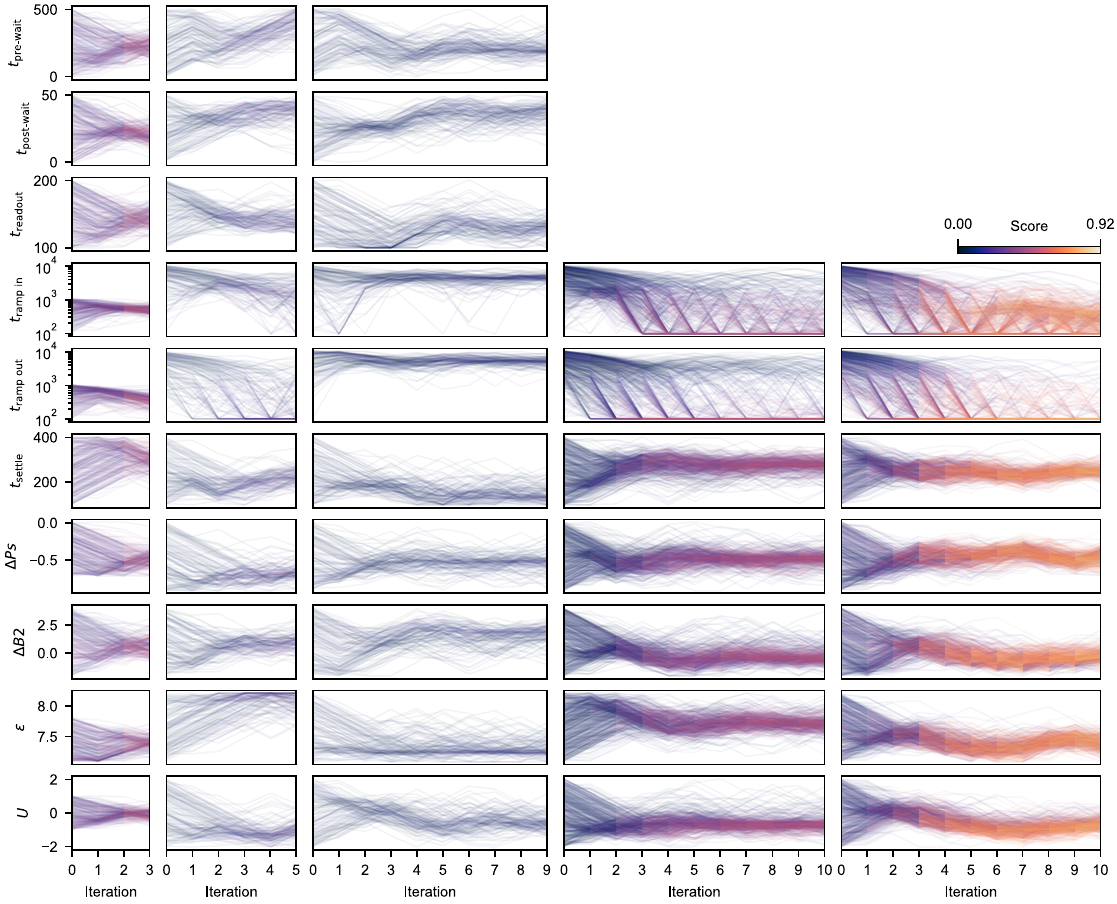}
    \caption[Sequential particle swarm optimisation rounds.]{\textbf{Sequential particle swarm optimisation rounds.} Individual particle trajectories are shown across five optimisation rounds for one qubit, plotted chronologically from left to right. Segment colours correspond to the score, given in \eqref{eq:vis_score} of the Methods, and the colour bar is shared across all panels. Round one had 258 particles, rounds two and three had 126, and rounds four and five had 512. In the last two rounds, $t_\mathrm{pre-wait}$, $t_\mathrm{post-wait}$ and $t_\mathrm{readout}$ were fixed to 192.47~ns, 40.04~ns and 131.31~\unit{\micro\second}, respectively. Between rounds four and five, the magnetic field was changed from $(B_x, B_y, B_z) = (5.18,\ 20.00,\ 0.00)$~mT to $(B_x, B_y, B_z) = (-19.80,\ 19.31,\ -0.82)$~mT, resulting in a shifted Larmor frequency from 92.26~MHz to 92.04~MHz, and an updated $X$ gate time from 3218~ns to 1396~ns. No other parameters, including dc voltages, were otherwise adjusted. We attribute the poorer convergence of rounds two and three to its lower particle count, causing short ramp times to become under-sampled given the wider search bounds as compared to round one. The score of the best performing particle in each round is 0.642, 0.530, 0.478, 0.658 and 0.917. Data of the fifth round is presented in Fig.~\ref{fig:fig4}c of the main text, starting with a median score of 0.117 at iteration 0, with a best of 0.642, and ending with a median score of 0.697. All voltage units are in millivolts and all time units are in nanoseconds, except for $t_\mathrm{readout}$, which is in microseconds.}
    \label{fig:fig10}
\end{figure}

\clearpage

\begin{figure}[p]
    \centering
    \includegraphics[width=\linewidth]{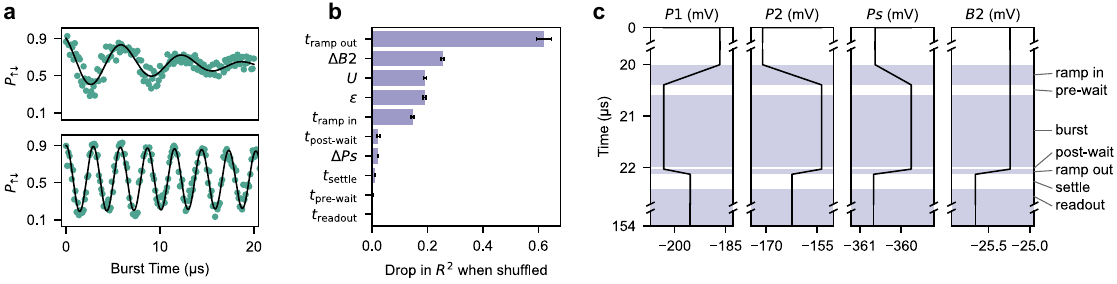}
    \caption[Optimised qubit and pulse sequence]{\textbf{Optimised qubit and pulse sequence.} \textbf{a} Rabi oscillations measured immediately before (top) and after (bottom) the optimisation rounds of Fig.~\ref{fig:fig10}, with an estimated starting score of 0.450. The bottom panel is repeats the measurement shown in Fig.~\ref{fig:fig4}c (right) of the main text. \textbf{b} Permutation importance of each optimised parameter. A random forest is trained using five-fold cross-validation to predict the scores of all 1,534 particles (14,312 evaluations) from the optimisation rounds in Fig.~\ref{fig:fig10}, reaching $R^2 = 0.78$ with all parameters intact. Bars show the drop in test $R^2$ when each parameter is shuffled between particles, with larger drops indicating parameters to which the score is more sensitive. Error bars give the standard deviation across folds. \textbf{c} Pulse sequence used in the bottom panel of (a), defined by the best-scoring particle of the fifth optimisation round. $Ps$ moves during the ramp-in due to virtualisation. The $\Delta Ps$ parameter that is optimised is additive to this compensative shift, applied only during the ramp-out. The same pulse sequence is used in Fig.~\ref{fig:fig4}c (right) of the main text, with only the burst frequency changed from 92.04~MHz to 106.44~MHz.}
    \label{fig:fig11}
\end{figure}

\clearpage

\section{Stage-specific methods}
\subsection{Sensor score extraction} \label{app:sensor_scoring}
\begin{figure}[ht]
    \centering
    \includegraphics[width=\linewidth]{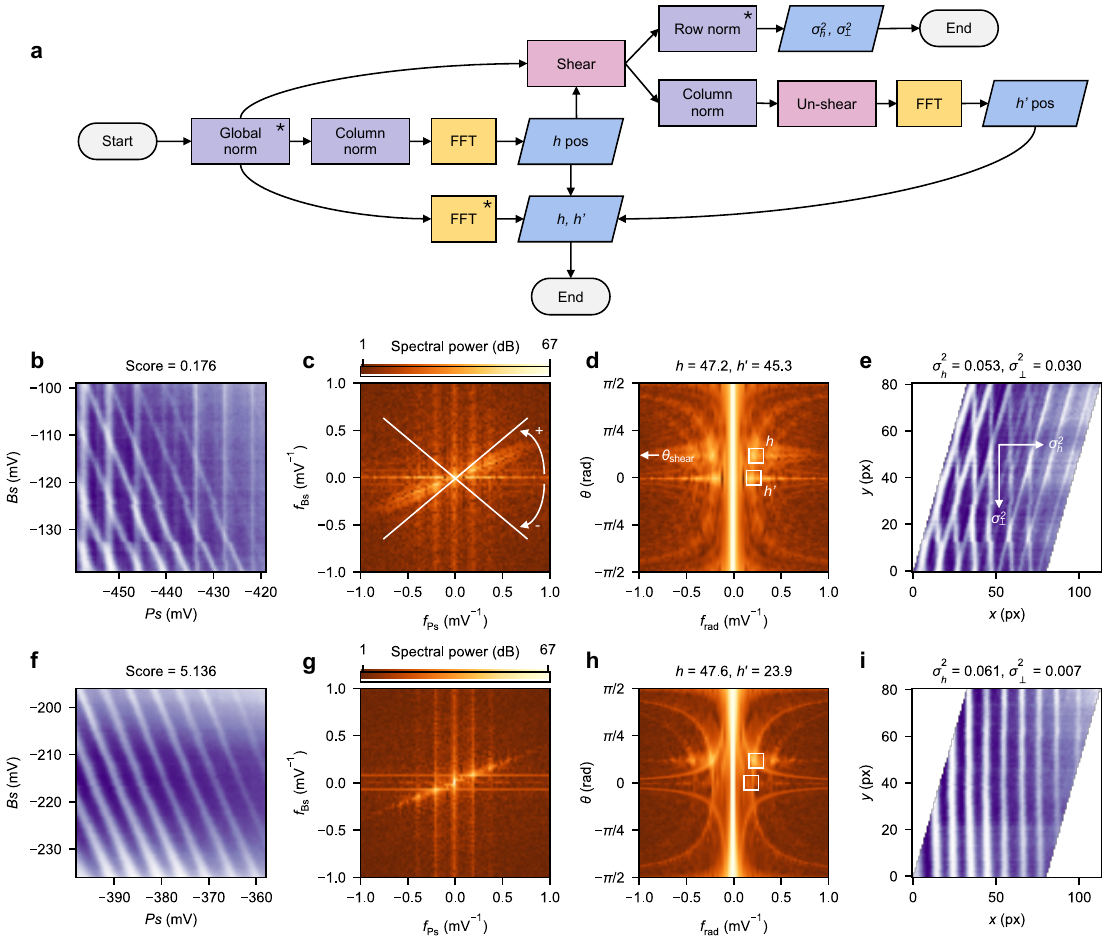}
    \caption[Sensor scoring procedure]{\textbf{Sensor scoring procedure.} \textbf{a} Flow chart of the procedure for calculating sensor score variables $h$, $h^\prime$, $\sigma^2_h$ and $\sigma^2_\perp$. Processes marked with an asterisk are shown in (b--i). \textbf{b} The charge sensor measurement from Fig.~\ref{fig:fig2}b (diamond) following a first-order background removal and normalisation to the range 0--1. A two-fold Coulomb peak periodicity is visible; Coulomb peaks running vertically do not couple to $Bs$ and are therefore spurious, originating from a different tile in the QARPET device. \textbf{c} Fast Fourier Transform (FFT) of the image in (b). Line cuts through the FFT follow the polar convention indicated with arrows. \textbf{d} Polar FFT of the image in (c). The positions of $h$ and $h^\prime$ are labelled, extracted from separate FFTs following directional normalisations and a shear transformation sequence as shown in (a). The shear transformation angle ($\theta_\mathrm{shear}$) is indicated, and corresponds to the direction along which the non-spurious Coulomb peak periodicity is maximal. \textbf{e} Shear-transformed version of the image in (b), with additional row-wise normalisation. $\sigma^2_h$ and $\sigma^2_\perp$ are calculated by taking the average of the variance along each column and row, respectively. NaN values (white) are discarded. \textbf{f--i} Same as (b--e) for the charge sensor measurement shown in Fig.~\ref{fig:fig2} (star), where spurious Coulomb peaks are absent. The score variables improve accordingly: $h$ and $\sigma^2_h$ both increase while $h^\prime$ and $\sigma^2_\perp$ both decrease.}
    \label{fig:fig12}
\end{figure}

The calculation of $h$ and $h^\prime$ begins by locating each Fourier component using direction-based normalisations that isolate features along the $h$ and $h^\prime$ directions separately. To suppress spurious Coulomb peaks when locating $h$, a column-wise normalisation is applied, since spurious peaks are known to couple only to $Ps$. To suppress true Coulomb peaks when locating $h^\prime$, the normalisation is instead applied at an angle (via a shear transformation), since true Coulomb peaks couple to both $Ps$ and $Bs$. These direction-specific normalisations enhance the prominence of the relevant Fourier peaks relative to background noise, improving the accuracy with which $h$ and $h^\prime$ are located. Subsequently, a third FFT of the original, unaltered image is used to extract the values at these locations, as shown in Fig.~\ref{fig:fig12}d/h.

The positions of $h$ and $h^\prime$ are constrained based on the expected device physics, also to exclude the image's dc component. For locating both $h$ and $h^\prime$, the Coulomb peak spacing must fall in the range $1.5 \leq \lambda < 10$~mV (frequencies of $0.10$--$0.67$~\unit{\per\milli\volt}). Furthermore, $h$ must locate within the angular band $10 \leq \theta < 35$~\unit{\degree}, reflecting a reasonable range of cross-capacitances from $Bs$ to the sensor dot, whereas the location of $h^\prime$ is fixed to $\theta = 0$.

The calculation of $\sigma^2_h$ and $\sigma^2_\perp$ is done in the sheared space of the original image. Here, a row-wise normalisation is used to amplify true Coulomb-peak features relative to the background.

\clearpage

\subsection{Quantum dot score shaping} \label{app:dqd_score}
The reward based on $d_i$ predictions is given by
\begin{equation}
    f(\cdot) = \min\left(1,\; 2d_i\right), \quad i\in\{\mathrm{L},\mathrm{R}\},
\end{equation}
with $d_i$ normalised by the diagonal length of the diagram. This makes this score contribution independent of the voltage swing being used, and the factor 2 causes $f(\cdot)$ to saturate once $d_i$ exceeds $\sqrt2$ of the swing. 

The reward based on $t_c$ predictions is given by:
\begin{gather} \label{eq:tc_contrib}
    g(t_c) = \exp\Bigg[-\frac{|\, t_c - t_c^{\mathrm{target}}|}{\tau(t_c)}\Bigg], \\[2mm]
    \tau(t_c) =
    \begin{cases}
    \frac{t_c^{\mathrm{target}}}{\ln\left(\frac{w_6}{a}\right)}, & t_c \le t_c^{\mathrm{target}}, \\
    \frac{1 - t_c^{\mathrm{target}}}{\ln\left(\frac{w_6}{b}\right)}, & t_c > t_c^{\mathrm{target}},
    \end{cases} 
\end{gather}
where $t_c^{\mathrm{target}}=0.15$ represents the target tunnel coupling in the normalised space of $t_c$, $w_6=0.15$ is the 6th element of the weight vector $\mathbf{w}$ provided in the Methods, and parameters $a=0.05$ and $b=0.01$ define the value at the tails of $g(t_c)$. The resulting asymmetry grants higher rewards near $t_c\approx0$ than $t_c\approx1$. 

Summing all score contributions leads to a maximal score of 1. This corresponds to a `Both Dots' regime being predicted (0.45), the distance to the first of both left and right dot transition lines exceeding the scan's half-diagonal length (0.2 + 0.2), and the tunnel coupling exactly matching $t_c^{\mathrm{target}}$ (0.15).

The multiplicative score renormalisation factor $\xi \in [0, 1]$ sets a lower bound for the score at 0, and takes the form of a shifted sigmoid function: 
\begin{equation} \label{eq:xi}
    \xi = \frac{1}{1 + e^{-\beta(\mathrm{MI} - k)}}, 
\end{equation}
where $k=70.1$ defines the inflection point, $\beta=2.5$ the broadening, and $\mathrm{MI}$ the mutual information between feature maps of the DotRegimeClassifier. For $\mathrm{MI} < k$, $\xi$ tends to zero and the score becomes suppressed. This occurs for out-of-distribution (OOD) charge stability diagrams where quantum dot features are absent. The calibration of $k$ and choice of feature maps between which the $\mathrm{MI}$ is calculated is discussed next.

Consider a pair of pre- and post-activation feature maps produced by the DotRegimeClassifier. When an input image lacks relevant transition line patterns, uninformative background features are amplified and incoherently propagate through the network. This leads to a characteristic drop in the MI between those feature maps. Therefore, to detect OOD inputs, we compare the MI against a known baseline, calibrated using multiple hand-labelled in-distribution (ID) and OOD samples. This procedure is inspired by the entropy-based method of Yang \textit{et al.} \cite{yang2025eood}. 

\begin{figure}[ht]
    \centering
    \includegraphics[width=\linewidth]{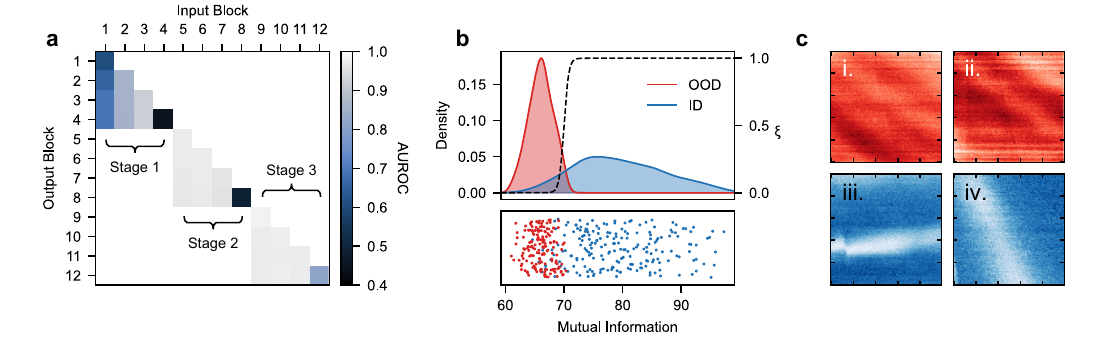}
    \caption[Out-of-distribution detection]{\textbf{Out-of-distribution detection} \textbf{a} Area under the receiver operating characteristic curve for each combination of DotRegimeClassifier backbone blocks between which the mutual information (MI) is computed. Each grid point represents 200 in-distribution, and 160 out-of-distribution experimental samples, each hand-labelled. The MI for each sample is produced by averaging MIs across index-matched input and output channels. Channel dimension mismatches prevent the MI from being calculated between blocks from different stages of the network. \textbf{b} Distribution of MI values for the same sample set as in (a) using the optimal input and output block combination (9,9). The dashed curve shows the calibrated value of our score renormalisation factor $\xi$, with an inflection point located at a threshold value ($\mathrm{MI} = 70.1$) that maximises the difference between true positive and false positive rates, known as Youden's $J$ statistic ($J=\mathrm{TPR} - \mathrm{FPR}$). \textbf{c} Examples of incorrectly assigned images near the threshold found in (b), with false positives shown in red and false negatives in blue. Failure modes include spurious dot formation (i. and ii.), improper sensor virtualisation (iii.), and transition lines occurring near the image edge (iv.).}
    \label{fig:fig13}
\end{figure}

The most discriminative pair of input and output features is calibrated based on Fig.~\ref{fig:fig13}a. For each input-output pair over network blocks, the average per-channel MI is evaluated using the estimator of Kraskov \textit{et al.}~\cite{kraskov2004estimating}. This procedure is repeated for 360 CSD images, 200 of which have been labelled as ID, and the remaining 160 as OOD. The Area Under the Receiver Operating Characteristic curve (AUROC) measures the degree to which the MI can correctly distinguish ID and OOD samples over a range of threshold values. 

The distribution of MIs for the input-output pair with highest AUROC is shown in Fig.~\ref{fig:fig13}b, and corresponds to using pre-activation feature maps going into block 9 of the DotRegimeClassifier and post-activation feature maps coming out from the same block. This particular block is a CBAM module in stage 3 of the network's CNN backbone (see Fig.~\ref{fig:fig15}). By maximising Youden's $J$ statistic, we arrive at a binary classification threshold at $\mathrm{MI}=70.1$. Using a sigmoid function for $\xi$, plotted using a black dashed line in Fig.~\ref{fig:fig13}b, allows the uncertainty in this threshold to be included through $\beta$.

\clearpage

\subsection{Peak detection formulae} \label{app:larmor_peak}
The Gaussian mixture model (GMM) fitted to each frequency window centred at $f_k$ containing $N_k$ shots is given by:
\begin{equation}
    p_k(x_{k,i}) = \sum_{j=1}^2 \pi_{k,j}\ \mathcal{N}\left( x \vert \mu_{k,j}, \sigma_{k,j}^2 \right )
\end{equation}
where components are ordered such that $\mu_{k,1} < \mu_{k,2}$. We denote the posterior responsibility of the high-signal component for shot $i$ as $r_{k,i}$, given by,
\begin{equation}
    r_{k,i} = \frac{\pi_{k,2}\ \mathcal{N} \left(x_{k,i} \vert \mu_{k,2}, \sigma_{k,2}^2 \right)}{p_k(x_{k,i})} \in [0, 1],
\end{equation}
which satisfies,
\begin{equation}
\label{eq:resp_sum}
    \sum_{i=1}^{N_k} r_{k,i} = N_k\pi_{k,2} = N_k\left(1 - \pi_{k,1}\right) \quad \forall \quad k.
\end{equation}
These responsibilities, also known as soft assignments, are used to construct the Beta posterior $\theta_k$ via conjugate updating. The update follows,
\begin{align}
    \theta_k \mid \mathbf{r}_k \sim \mathrm{Beta} \left(\alpha_0 + \alpha_k,\ \beta_0 + \beta_k, \right), \\ 
    \alpha_k = \sum_{i=1}^{N_k} w_{k,i}(1-r_{k,i}), \qquad \beta_k = \sum_{i=1}^{N_k} w_{k,i}r_{k,i},
\end{align}
where $\alpha_0=\beta_0=0.05 N_k$ are weakly informative symmetric priors and $w_{k,i}$ a per-shot certainty weighting. For the case where $w_{k,i}=1$, the construction of $\theta_k$ from $\mathbf{r}_k$ becomes equivalent to using $\{\pi_1, \pi_2\}_k$, up to a scaling factor, due to the condition in \eqref{eq:resp_sum}. On the one hand, this has the advantage of making $\theta_k$ independent of GMM means and variances, which may fluctuate between windows owing to noise, and which themselves bear no useful information for resonance detection. On the other hand, the posterior becomes over-confident for the case where the two GMM components overlap strongly. The certainty weighting is therefore used to discount ambiguous GMM assignments and is derived from the per-shot binary entropy $H_{k,i}$,
\begin{equation}
    w_{k,i} = 1 - \frac{\mathrm{H}_{k,i}}{\ln{2}}, \quad \mathrm{H}_{k,i} = -r_{k,i} \ln{r_{k,i}} - (1-r_{k,i}) \ln{(1-r_{k,i})}
\end{equation}
Overall, this helps to concentrate the posterior update on shot signals that carry unambiguous evidence of being high- or low-valued, a change in whose distribution provides strong evidence for the presence of a Larmor resonance. 

The null-hypothesis is denoted $H_0$, and the alternative hypothesis is denoted $H_1$. The Bayes factor for each window $\mathcal{B}_k$, quantifying the evidence against the null hypothesis, is computed using a log-ratio of marginal likelihoods,
\begin{equation}
\log \mathcal{B}_k = \log p\left(\mathbf{r}_k \mid H_1\right) - \log p\left(\mathbf{r}_k \mid H_0\right).
\end{equation}
The marginal likelihoods are obtained by integrating out $\theta_k$ under the prior $\mathrm{Beta}(\alpha_0,\beta_0)$ for $H_1$, and under the leave-one-out background prior $\mathrm{Beta}(\alpha_{k,\text{bg}}, \beta_{k,\text{bg}})$ for $H_0$, where
\begin{equation}
\alpha_{k,\text{bg}} = \sum_{k'\neq k} \alpha_{k'}, \qquad \beta_{k,\text{bg}} = \sum_{k'\neq k} \beta_{k'}.
\end{equation}
By Bayes theorem, each marginal likelihood evaluates to a ratio of beta functions,
\begin{align}
\log p\left(\mathbf{r}_k \mid H_1\right) &= \ln B\left(\alpha_0 + \alpha_k,\ \beta_0 + \beta_k \right) - \ln B\left(\alpha_0,\ \beta_0\right), \\
\log p\left(\mathbf{r}_k \mid H_0\right) &= \ln B\left(\alpha_k + \alpha_{k,\text{bg}},\ \beta_k + \beta_{k,\text{bg}} \right) - \ln B\left(\alpha_{k,\text{bg}},\ \beta_{k,\text{bg}} \right).
\end{align} 

A positive $\log\mathcal{B}_k$ indicates that the mixing fraction at $f_k$ is better explained as a distinct distribution than as a draw from the background, constituting evidence for a Larmor resonance (the alternative hypothesis). Application of \eqref{eq:bayes_z} in the Methods follows directly.

\begin{figure}[ht]
    \centering
    \includegraphics[width=\linewidth]{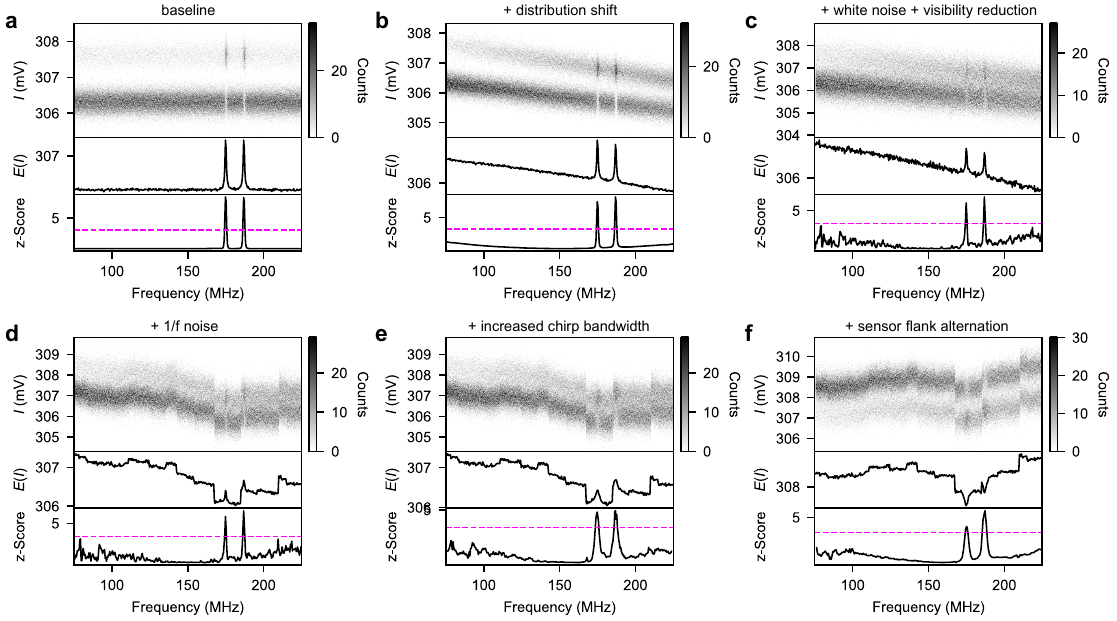}
    \caption[Peak detection using Bayesian hypothesis testing]{\textbf{Peak detection using Bayesian hypothesis testing.} Each panel shows a simulated distribution comprising 400 sensor values per frequency bin with Larmor frequencies located at 175~\unit{\mega\hertz} and 187~\unit{\mega\hertz}. The average signal, $E(I)$, alongside the z-score of $\log\mathcal{B}_k$ from equation \eqref{eq:bayes_z} in the Methods, are compared for increasingly `difficult' noise realisations: \textbf{a} baseline with purely Gaussian noise, \textbf{b} a shifting mean with frequency, \textbf{c} additional white noise with a shifting weight of each component with frequency, \textbf{d} jumps in mean values caused by telegraphic noise that follows a 1/f dependence, \textbf{e} an increase in chirp bandwidth from 1~\unit{\mega\hertz} to 3~\unit{\mega\hertz}, \textbf{f} inversion of means assigned to blocked/unblocked signals, experimentally corresponding to a change in the probed flank, left or right, of the charge sensor. The magenta dashed line indicates the threshold $z_k = 3$ above which a frequency bin is flagged as containing a Larmor resonance.}
    \label{fig:fig14}
\end{figure}

In Fig.~\ref{fig:fig14}, we show how this approach to peak detection stays reliable under various noise sources. Although the fitting of per-window GMMs may be more computationally expensive than other, simpler methods, it remains about an order of magnitude faster than the data acquisition time.  

\clearpage

\section{Run-time configurations}
\subsection{Framework hyperparameters}

ANITA uses a number of experimental hyperparameters, all of which take typical values assuming basic knowledge from measurements on similar devices and material stacks. This includes approximate quantum dot charging voltages, cross-capacitance ranges and charge sensor performance. Calibration of the readout circuit is outside the scope of this work, and was done prior to the presented autonomous tuning run. Table~\ref{tab:framework_params} provides a summary of all experimental hyperparameters. We recommend keeping the resolution of charge stability diagrams fixed to 100 or 128 square pixels (depending on the tuning stage), to avoid image rescaling operations that may deteriorate feature quality and model inference accuracy.

\setlength\LTcapwidth{\textwidth}
\begin{center}
\tablebodyfont
\renewcommand{\arraystretch}{1.2}
\begin{tabularx}{\textwidth}{@{}l X l@{}}
\caption[Experimental hyperparameters used by ANITA]{\textbf{Experimental hyperparameters used by ANITA.} All spin-readout times are set to 100~\unit{\micro\second}.} \label{tab:framework_params} \\
\toprule
\textbf{Name} & \textbf{Description} & \textbf{Value} \\
\midrule
\endfirsthead

\multicolumn{3}{@{}l}{\textit{Sensor Tuning Stage}} \\
\texttt{vPs\_bounds} & Voltage bounds on $vPs$ & [-550, -150]~mV \\
\texttt{vBs\_bounds} & Voltage bounds on $vBs$ & [-350, -100]~mV \\
\texttt{swing\_coarse} & Voltage range on each axis of $Ps$ vs. $Bs$ scans & 40~mV \\
\texttt{n\_pt\_coarse} & Points on each axis of $Ps$ vs. $Bs$ scans & 81 \\
\texttt{t\_step\_coarse} & Integration time per point in $Ps$ vs. $Bs$ scans & 100~\unit{\micro\second} \\
\texttt{n\_avg\_coarse} & Scan repetitions averaged per $Ps$ vs. $Bs$ measurement & 2 \\
\texttt{border} & Border width, as a fraction of \texttt{swing\_coarse}, that is ignored when locating Coulomb peaks with maximal variance & 0.2 \\
\texttt{swing\_fine} & Voltage range on $Ps$ scans & 40 mV \\
\texttt{n\_pt\_fine} & Points on the $Ps$ scan axis & 120 \\
\texttt{t\_step\_fine} & Integration time per point on $Ps$ scans & 100~\unit{\micro\second} \\
\texttt{n\_avg\_fine} & Scan repetitions averaged per $Ps$ measurement & 10 \\
\texttt{success\_thresh} & Minimum Coulomb peak height to successfully pass tuning stage & 2~mV \\
\texttt{early\_stop} & Coulomb peak height above which tuning success is triggered, before exhausting total evaluations (disabled by default) & 1e9~mV \\
\texttt{peak\_thresh} & Fraction of nominal Coulomb peak height below which the re-calibration sequence initiates & 0.5 \\
\addlinespace[6pt]

\midrule
\multicolumn{3}{@{}l}{\textit{Sensor Virtualisation Stage}} \\
\texttt{swing\_scan} & Voltage range on each axis of $P1$ vs. $P2$ scans & 30~mV \\
\texttt{n\_pt} & Points on each axis of $P1$ vs. $P2$ scans & 80 \\
\texttt{t\_step} & Integration time per point in $P1$ vs. $P2$ scans & 100~\unit{\micro\second} \\
\texttt{n\_avg} & Scan repetitions averaged per $P1$ vs. $P2$ measurement & 2 \\
\texttt{n\_gate\_step} & Number of voltage points per gate & 5 \\
\texttt{swing\_1} & Voltage range stepped by $Ps$ & 1.5~mV \\
\texttt{swing\_2} & Voltage range stepped by $B1$ & 3.0~mV \\
\texttt{swing\_3} & Voltage range stepped by $B2$, $P1$ and $P2$ & 6.0~mV \\
\texttt{safety\_thresh} & Permitted range on cross-capacitance matrix elements & [-1.1, 0.3] \\
\texttt{immediate\_retries} & Permitted stage retries if \texttt{safety\_thresh} is exceeded & 2 \\ 
\addlinespace[6pt]

\midrule
\multicolumn{3}{@{}l}{\textit{Quantum Dot Tuning Stage}} \\
\texttt{vP1\_bounds} & Voltage bounds on $vP1$ & [-350, -100]~mV \\
\texttt{vP2\_bounds} & Voltage bounds on $vP2$ & [-350, -100]~mV \\
\texttt{vB1\_bounds} & Voltage bounds on $vB1$ & [-50, 20]~mV \\
\texttt{vB2\_bounds} & Voltage bounds on $vB2$ & [-50, 20]~mV \\
\texttt{swing} & Voltage range on each axis of $P1$ vs. $P2$ scans & 40~mV \\
\texttt{n\_pt} & Points on each axis of $P1$ vs. $P2$ scans & 100 \\
\texttt{t\_step} & Integration time per point in $P1$ vs. $P2$ scans & 200~\unit{\micro\second} \\
\texttt{n\_avg} & Scan repetitions averaged per $P1$ vs. $P2$ measurement & 3 \\
\texttt{success\_thresh} & Minimum score to successfully pass tuning stage & 0.85 \\
\texttt{early\_stop} & Score above which tuning success is triggered, before exhausting total evaluations & 0.975 \\
\addlinespace[6pt]

\midrule
\multicolumn{3}{@{}l}{\textit{Charge State Selection Stage}} \\
\texttt{swing} & Voltage range on each axis of $P1$ vs. $P2$ scans & 50~mV \\
\texttt{n\_pt} & Points on each axis of $P1$ vs. $P2$ scans & 128 \\
\texttt{t\_step} & Integration time per point in $P1$ vs. $P2$ scans & 300~\unit{\micro\second} \\
\texttt{n\_avg} & Scan repetitions averaged per $P1$ vs. $P2$ measurement & 5 \\
\texttt{dist\_2\_centre} & Tolerance radius for centring the (0,1)--(1,0) charge transition & 5~mV \\ 
\texttt{immediate\_retries} & Maximum attempts, in number of voltage adjustments, to centre the (0,1)--(1,0) charge transition & 5 \\ 
\texttt{extent} & Half-swing for subsequent $vP1$ vs. $vP2$ scans, as a fraction of predicted voltage spacing between charge transition lines & 0.65 \\
\addlinespace[6pt]

\midrule
\multicolumn{3}{@{}l}{\textit{Barrier Virtualisation Stage}} \\
\texttt{n\_pt} & Points on each axis of $P1$ vs. $P2$ scans & 100 \\
\texttt{t\_step} & Integration time per point in $P1$ vs. $P2$ scans & 200~\unit{\micro\second} \\
\texttt{n\_avg} & Scan repetitions averaged per $P1$ vs. $P2$ measurement & 5 \\
\texttt{n\_gate\_step} & Number of voltage points per B1 and B2 gate & 3 \\
\texttt{swing\_gates} & Voltage range stepped by $B1$ and $B2$, as a fraction of \texttt{extent} & 0.35 \\
\texttt{immediate\_retries} & Permitted stage retries if \texttt{safety\_thresh} is exceeded & 2 \\
\addlinespace[6pt]

\midrule
\multicolumn{3}{@{}l}{\textit{PSB Tuning / ST Oscillations Stage}} \\
\texttt{dvB1\_bounds} & Voltage bounds on $vB1$, relative to current setting & [-10, 30]~mV \\
\texttt{dvB2\_bounds} & Voltage bounds on $vB2$, relative to current setting & [-20, 20]~mV \\
\texttt{swing\_factor} & Voltage range on each axis of $P1$ vs. $P2$ scans, as a multiple of the predicted interdot charge transition length & 4.5 \\
\texttt{n\_pt} & Points on each axis of $P1$ vs. $P2$ scans & 100 \\
\texttt{t\_step} & Integration time per point in $P1$ vs. $P2$ scans & 100~\unit{\micro\second} \\
\texttt{n\_avg} & Scan repetitions averaged per $P1$ vs. $P2$ measurement & 5 \\
\texttt{n\_readout} & Multiplication factor for the number of readout voltage points & 1 \\
\texttt{contraction} & Contraction factor for sampled readout voltage points (only effective if \texttt{n\_readout} > 1) & 0.65 \\
\texttt{n\_configs} & Number of sampled $B1$/$B2$ voltage configurations & 60 \\
\texttt{blocked\_min} & Minimum blocked signal weight for Pauli spin-blockade to be deemed present & 0.2 \\
\texttt{R\_min\_osc} & Minimum fitted $R^2$ coefficient for singlet-triplet oscillations to be deemed present & 0.5 \\
\texttt{immediate\_retries} & Permitted stage retries if \texttt{R\_min\_osc} is not exceeded & 2 \\
\addlinespace[6pt]

\midrule
\multicolumn{3}{@{}l}{\textit{Barrier Gate Fine-Tuning}} \\
\texttt{bounds} & Voltage bounds on $B1$ and $B2$, relative to current setting & [-20, 20]~mV \\ 
\texttt{periods} & Number of probed oscillation periods per evaluation & 2 \\
\texttt{st\_points} & Points on the time axis per oscillation period & 8 \\
\texttt{early\_stop} & Visibility above which optimisation ends, before exhausting total evaluations & 0.95 \\
\addlinespace[6pt]

\midrule
\multicolumn{3}{@{}l}{\textit{Larmor Peak Detection Stage}} \\
\texttt{ramp\_start} & Shortest ramp time used in calibration & 10~ns \\
\texttt{ramp\_stop} & Longest ramp time used in calibration & 80~\unit{\micro\second} \\
\texttt{ramp\_step} & Number of ramp times, logarithmically spaced & 21 \\
\texttt{ramp\_start} & Smallest central driving frequency of chirp & 75~MHz \\
\texttt{ramp\_stop} & Largest central driving frequency of chirp & 225~MHz \\
\texttt{ramp\_step} & Number of chirp centre frequencies, linearly spaced & 351 \\
\texttt{mw\_duration} & Drive time of chirp & 30~\unit{\micro\second} \\
\texttt{mw\_bw} & Bandwidth of chirp & 1~MHz \\
\texttt{mw\_amp} & Drive amplitude of chirp (pre-attenuation) & 50~mV \\

\bottomrule
\end{tabularx}
\end{center}

\subsection{Optimiser hyperparameters}
Table~\ref{tab:optimiser_params} provides all optimiser hyperparameters used by ANITA. For values not explicitly stated, defaults are assumed from \texttt{scikit-optimize} \cite{skopt} and \texttt{scipy-optimize} \cite{scipy} libraries. For a mathematical description of the swarm optimiser, see Ref.~\cite{clerc2002particle}, where the chosen optimiser parameters are also motivated.

In both the sensor tuning and double quantum dot tuning stages, the acquisition function is minimized via random sampling, rather than gradient-based methods, to encourage the escape of local optima. The initial set of evaluation points are generated via random Latin hypercube sampling. In the Nelder-Mead optimisation, the initial simplex (spanning a triangle in the two-dimensional space of $B1$ and $B2$), is rotated by 15\unit{\degree} from the voltage axes and is centred on the barrier voltage configuration at which PSB was found.

\vspace*{1cm}

\begin{table}[ht]
\centering
\caption[Optimiser parameters used by ANITA]{\textbf{Optimiser parameters used by ANITA.}}
\label{tab:optimiser_params}
\renewcommand{\arraystretch}{1.2}
\begin{tabular}{@{}lll@{}}
\toprule
\textbf{Symbol} & \textbf{Description} & \textbf{Value / Setting} \\
\midrule
\multicolumn{3}{@{}l}{\textit{Sensor Tuning (Bayesian Optimisation)}} \\
$k\left(\mathbf{x}, \mathbf{x}^{\prime} \right)$  & Gaussian process kernel & Matérn $\nicefrac{3}{2}$  \\
$\mathcal{A}(\mathbf{x})$ & Acquisition function & LCB \\
$\kappa$ & Exploration weight & 8.0 \\
$n_{0, \mathrm{sensor}}$ & Initial evaluation points & 20 \\ 
$n_\mathrm{sensor}$ & Total function evaluations & 60 \\
\addlinespace[6pt]
\multicolumn{3}{@{}l}{\textit{Double Quantum Dot Tuning (Bayesian Optimisation)}} \\
$k\left(\mathbf{x}, \mathbf{x}^{\prime} \right)$  & Gaussian process kernel & Matérn $\nicefrac{3}{2}$  \\
$\mathcal{A}(\mathbf{x})$ & Acquisition function & EI \\
$\xi$ & Exploration weight & 0.01 \\
$n_{0, \mathrm{dot}}$ & Initial evaluation points & 40 \\ 
$n_\mathrm{dot}$ & Total function evaluations & 160 \\
\addlinespace[6pt]
\multicolumn{3}{@{}l}{\textit{Barrier Gate Fine-Tuning (Nelder-Mead Optimisation)}} \\
$\mathcal{S}_0$ & Initial simplex side lengths  & $5$~mV \\
$n_\mathrm{bar}$ & Total function evaluations & 23 \\
\addlinespace[6pt]
\multicolumn{3}{@{}l}{\textit{Qubit Optimisation (Swarm Optimisation)}} \\
$w$ & Inertia weight  & $0.729$  \\
$c_1$ & Cognitive coefficient  & $1.49445$ \\
$c_2$ & Social coefficient  & $1.49445$  \\
\bottomrule
\end{tabular}
\end{table}

\subsection{Fallback transitions and parameter updates}

Within the extended finite-state machine (EFSM) formalism, ANITA has been programmed to automatically resume tuning in the case of a stage failure by falling back to an earlier tuning stage. The mapping between each potentially failed stage and its corresponding fallback stage is shown in Table~\ref{tab:fallback_map}, and complements the state transition diagram shown in Fig.~\ref{fig:fig1}c of the main text. Users have the ability to re-route this map, as well as declare how any one of the framework's hyperparameters can change during the fallback transition. Table~\ref{tab:fallback_map} provides a non-exhaustive list of suggested parameters. Each parameter adjustment is associated with a \texttt{type} keyword, which may be \texttt{voltage} (for gate voltage updates), \texttt{direct} (for direct hyperparameter updates), or \texttt{relative} (for hyperparameter updates specified as offsets). Function-based updates are also supported, and in combination with the \texttt{relative} keyword, allow for dynamic and conditional update logic. The full implementation is available via the open-source code repository (see Code Availability).

\begin{table}[ht]
\centering
\caption[Routing of fallback transitions]{\textbf{Routing of fallback transitions and suggested parameters to update.} All parameter definitions can be found in Tables~\ref{tab:framework_params} and \ref{tab:optimiser_params}. While failure reasons and fallback targets are recommended to stay fixed, parameters that are adjusted during fallback transitions, and the thresholds that trigger them, are easily modifiable to accommodate different device behaviours.}
\label{tab:fallback_map}
\renewcommand{\arraystretch}{1.2}
\begin{tabulary}{\textwidth}{@{}L L L L@{}}
\toprule
\textbf{Failing stage} & \textbf{Failure reason} & \textbf{Fallback target} & \textbf{Parameters adjusted} \\
\midrule
Sensor Tuning & \texttt{success\_thresh} not met & --- & --- \\
Sensor Virtualisation & \texttt{safety\_thresh} exceeded and \texttt{immediate\_retries} exhausted & Sensor Tuning & $Scr$ (screening gate voltage), \texttt{vPs\_bounds}, \texttt{vBs\_bounds}, $n_\mathrm{sensor}$ \\
Quantum Dot Tuning & \texttt{success\_thresh} not met & Sensor Tuning & \texttt{vPs\_bounds}, \texttt{vBs\_bounds}, \texttt{vP1\_bounds}, \texttt{vP2\_bounds}, \texttt{vB1\_bounds}, \texttt{vB2\_bounds}, $n_\mathrm{sensor}$ \\
Charge State Selection & \texttt{dist\_2\_centre} exceeded, and/or charge transitions not detected, and \texttt{immediate\_retries} exhausted & Double Quantum Dot Tuning & \texttt{vP1\_bounds}, \texttt{vP2\_bounds} \\
Barrier Virtualisation & \texttt{safety\_thresh} exceeded and \texttt{immediate\_retries} exhausted & Charge State Selection & --- \\
PSB Tuning / ST Oscillations & \texttt{R\_min\_osc} not met and \texttt{immediate\_retries} exhausted & Sensor Tuning & $Scr$, \texttt{vPs\_bounds}, \texttt{vBs\_bounds}, \texttt{vP1\_bounds}, \texttt{vP2\_bounds}, \texttt{vB1\_bounds}, \texttt{vB2\_bounds}, $n_\mathrm{sensor}$, $n_\mathrm{dot}$ \\
Barrier Gate Fine-Tuning & Oscillation visibility shows no improvement & PSB Tuning / ST Oscillations & \texttt{dvB1\_bounds}, \texttt{dvB2\_bounds}, \texttt{n\_configs}, $n_\mathrm{bar}$ \\
Larmor Peak Detection & Number of detected peaks fewer than two & PSB Tuning / ST Oscillations & $vB2$, \texttt{dvB1\_bounds}, \texttt{dvB2\_bounds}, \texttt{n\_configs}, $n_{\mathrm{bar}}$ \\
Rabi Driving / Optimisation & Score shows no improvement & Larmor Peak Detection & --- \\
\bottomrule
\end{tabulary}
\end{table}

\clearpage

\section{Neural network architectures} \label{app:model_arch}
We discuss here in more detail each neural network's design, starting with the DotRegimeClassifier. Its attention mechanism is based on the deformable DETR architecture \cite{zhu2020deformable}: each object query predicts reference points from its learnable positional query, and attends to multi-scale feature maps by sampling a sparse set of learned offsets around them. This enables efficient aggregation of both local and global context. Similar attention mechanisms have shown strong performance in multi-task settings, including Mask2Former \cite{cheng2022masked} and OneFormer \cite{jain2023oneformer}, motivating its use here to generate predictions across the network's three related task heads.

\begin{figure}[ht]
    \centering
    \includegraphics[width=\linewidth]{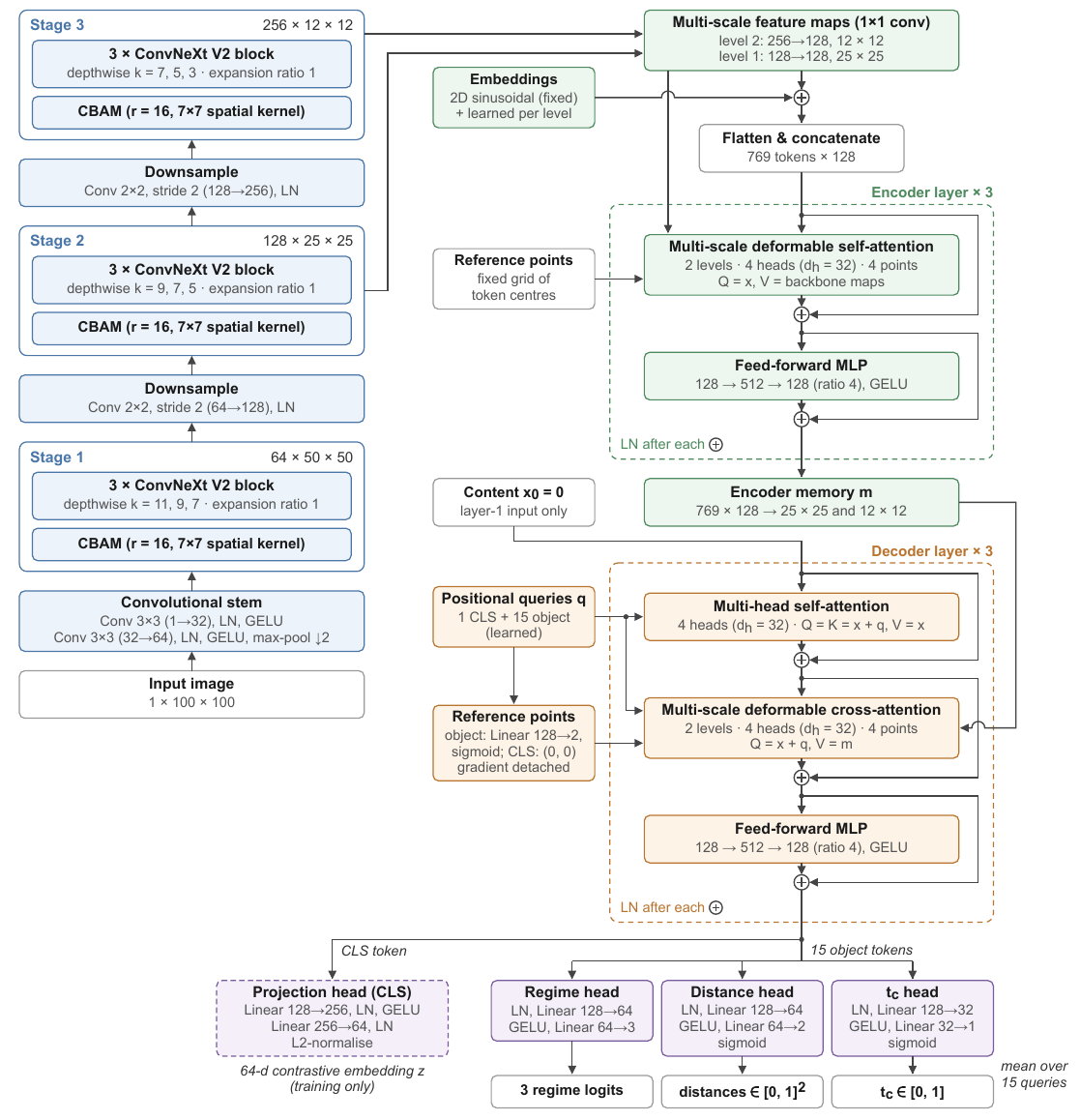}
    \caption[Model architecture of the DotRegimeClassifier]{\textbf{Model architecture of the DotRegimeClassifier}. A CNN backbone learns a 2D representation of an input image at three successively coarser length scales (blue), of which the two coarsest are passed on. The model projects both to a common channel width, adds fixed positional embeddings and a learned level embedding for each scale, and flattens them into a single sequence of tokens before passing them into a transformer encoder (green). The encoder uses multi-scale deformable self-attention to build a contextual representation of the image: each token attends to a small set of locations at both scales, sampled at learned offsets from a fixed reference point at the token’s own position, so that visual features from different spatial locations and length scales inform one another. The transformer decoder then takes as input learnable queries: a CLS query and 15 object queries (orange). Through self-attention among the queries and deformable cross-attention into the encoded features, layer by layer they extract task-relevant information. The output object tokens are passed to three prediction heads, whose outputs are averaged over the queries to give the transport regime, two normalised distances and the normalised tunnel coupling $t_c$ (purple). The output CLS token is passed to an auxiliary projection head used only for contrastive learning during training (purple, dashed)}
    \label{fig:fig15}
\end{figure}

The backbone we use to produce hierarchical feature representations is based on the ConvNeXt V2 convolutional backbone \cite{woo2023convnext}. In our implementation, the backbone comprises a two-layer convolutional stem followed by three stages of depth-wise ConvNeXt V2 blocks and strided downsampling. To enhance both channel- and spatial-wise feature weighting, convolutional block attention modules (CBAM) \cite{woo2018cbam} are introduced after each backbone stage. This encourages the network to focus on regions of charge stability diagrams most relevant for regime prediction, which is especially important given the noisy nature of this tuning stage. The resulting features are projected into a shared embedding space and augmented with position and scale embeddings. After these features are encoded via deformable attention, the decoder operates on a set of learnable object queries, alongside a dedicated global query. The role of the global query is to produce a compact representation of the input image, which we used for contrastive learning to promote a discriminative latent space. Predictions are obtained through separate linear projection heads, each applied to the decoder output. The full architecture is schematised in Fig.~\ref{fig:fig15}.

During training, augmented views of each input image are processed in parallel, and a supervised contrastive loss \cite{khosla2020supervised} is applied to the projected global query. Empirically, this loss, in combination with the CBAM modules, significantly reduced our network's tendency to overfit charge stability diagrams where dot features are ambiguous. We treat such examples as out-of-distribution (OOD), as discussed in Supplementary Information \ref{app:dqd_score}. During initial model development, we found that this approach -- excluding a `No Dot' class -- improved regime prediction accuracy across all remaining classes: `Left Dot', `Right Dot' and `Both Dots'.

\clearpage

The TriplePointDetector is based on the architecture of TRACS \cite{marchand2025end}, with several modifications. First, the ResNet-style backbone \cite{he2016deep} is replaced by a ConvNeXt V2-style backbone. As in the case of the DotRegimeClassifier, ConvNeXt V2 uses depthwise separable convolutions, Global Response Normalization (GRN) and LayerNorm, making it better suited to smaller batch sizes and more parameter-efficient at equivalent depth. Overall, the architecture is also compactified by using a smaller hidden dimension, fewer encoder-decoder layers, and fewer attention heads, reducing network size by a factor $\sim$6 without sacrificing performance.

Second, the decoder queries are redesigned. In TRACS, as in the original DETR \cite{carion2020end}, the positional queries are learnable embeddings that stay fixed across decoder layers. Here, following DAB-DETR \cite{liu2022dab} and DINO \cite{zhang2022dino}, each query instead consists of a learnable content embedding and learnable reference points, holding the coordinates of its upper and lower triple points. This reverses the relationship used in the DotRegimeClassifier: rather than predicting reference points from the positional queries, the positional queries are generated from the current reference points at each decoder layer, and the reference points are then refined by that layer's predictions. Every layer's predictions are supervised through auxiliary losses.

The biggest change is in the head that predicts the adjacency matrix, which gives the connectivity between triple points. TRACS scores all $25\times25$ ordered query pairs and symmetrises the result by post-hoc averaging. We instead build representations for the $\binom{25}{2}$ unordered query pairs, which enforces symmetry by construction. These representations are further augmented with geometric information, namely, inter-point displacement vectors and Euclidean distances. 

Finally, we impose the following constraint on the connectivity: the line joining upper and lower triple points within a query divides the image into two sides, and each triple point connects to at most one other query either side, and always to a triple point of opposite type. A per-side softmax probability over candidate endpoints, including a “no connection” option, is assigned to each choice, and a connection's probability is the product of both endpoints selecting each other.

\begin{figure}[ht]
    \centering
    \includegraphics[width=\linewidth]{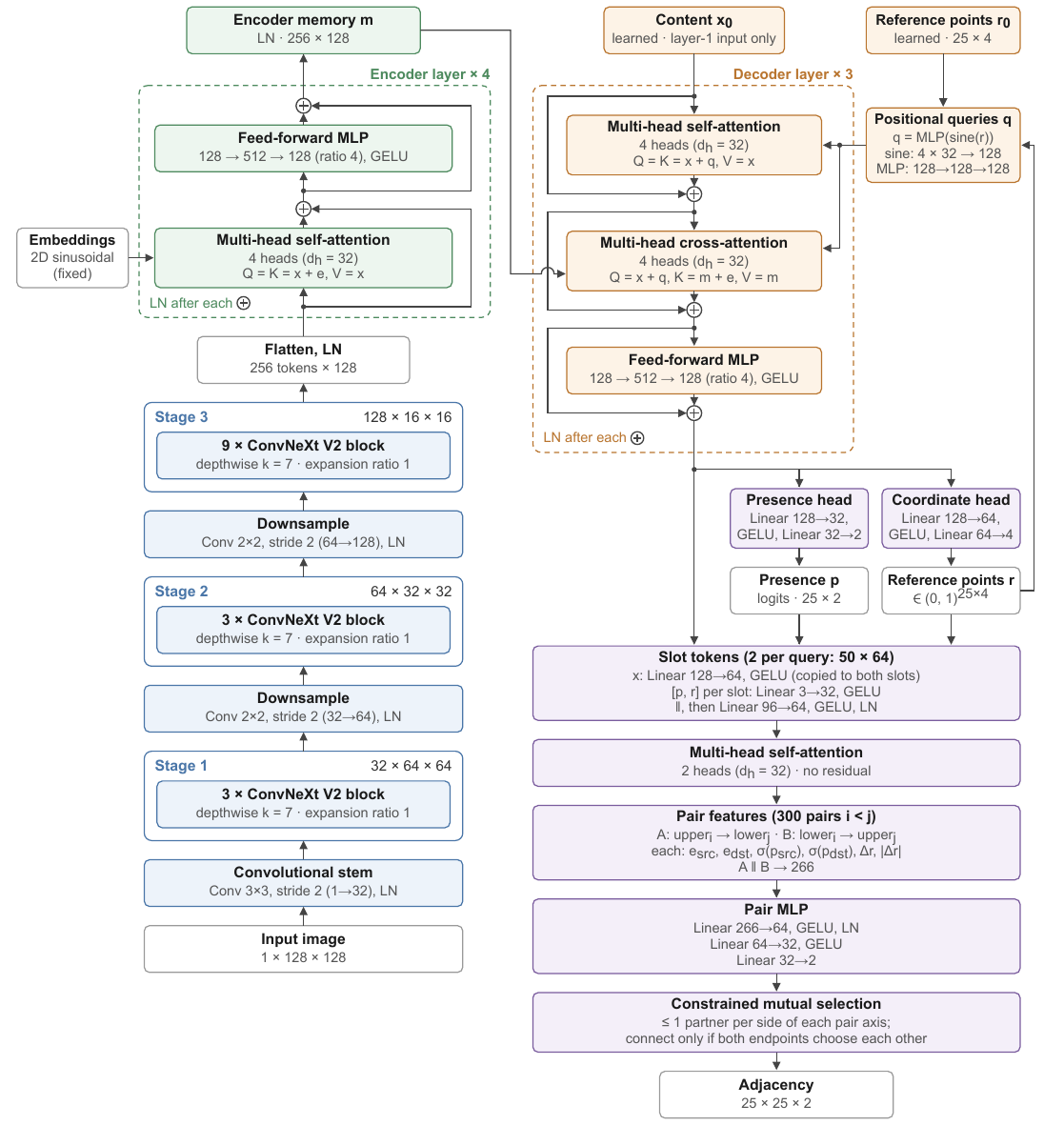}
    \caption[Model architecture of the TriplePointDetector]{\textbf{Model architecture of the TriplePointDetector}. A CNN backbone learns a 2D representation of an input image at three successively coarser length scales (blue), of which only the coarsest is passed on. The model flattens this feature map into tokens and passes them into a transformer encoder (green), which uses standard multi-head self-attention to build a contextual representation of the image. Fixed positional embeddings are added to the queries and keys in every attention layer. The transformer decoder then takes as input learnable queries, each paired with learnable reference points that mark the positions of a pair of triple points (orange). In each decoder layer, positional queries are computed from the current reference points, and the content queries extract task-relevant information from the encoded features. After each layer, a presence head and a coordinate head predict whether each triple point exists and an offset that refines its reference point, so the predictions are progressively refined from layer to layer (purple). Finally, an edge extractor combines the decoder output with the predicted presences and coordinates to infer which triple points are connected, outputting an adjacency matrix (purple).}
    \label{fig:fig16}
\end{figure}

\clearpage

The InterdotRegressor produces two outputs from a charge stability diagram: a pixel-wise probability map of transition lines, and a set of eight angles. The architecture is a complete re-design compared to a past work \cite{carlsson2026automated}, where performance was found to deteriorate for regimes with high tunnel-coupling. To resolve this, the revised network employs attention-based mechanisms to better capture long-range dependencies, and abolishes a sequential training strategy.

The network uses a U-Net style architecture with SegNeXt \cite{guo2022segnext} Multi-Scale Convolutional Attention (MSCA) blocks in each encoder stage. Rather than standard convolutions, MSCA decomposes spatial attention into: a base depthwise convolution, parallel depthwise strip convolution branches, and a summation and mixing step via pointwise convolutions. This design captures multi-scale context efficiently without the quadratic cost of global self-attention. The decoder follows the U-MixFormer architecture \cite{yeom2025u}, which has demonstrated state-of-the-art performance in semantic segmentation. Each decoder stage has a lateral feature map attend to a concatenation of all earlier encoded, and already-decoded, feature maps. The dimensions of maps are matched via average pooling. Such hierarchical cross-attention allows each decoder stage to exploit the full multi-scale context from both the encoder and earlier decoder stages, progressively refining spatial detail.

The pixel-wise probability map of transition lines exists to encourage strong feature alignment. A residual connection is placed between the two prediction heads and a consistency loss is applied during training. The consistency loss evaluates whether a reconstruction of the transition lines given the predicted angles is a close match to the predicted transition line map. We found the addition of squeeze-and-excitation blocks (SEB) \cite{hu2018squeeze} in the angle prediction head to improve the accuracy of both heads. We attributed this to the SEB's channel-wise recalibration helping to suppress common noise-corrupted feature channels.

\begin{figure}[ht]
    \centering
    \includegraphics[width=\linewidth]{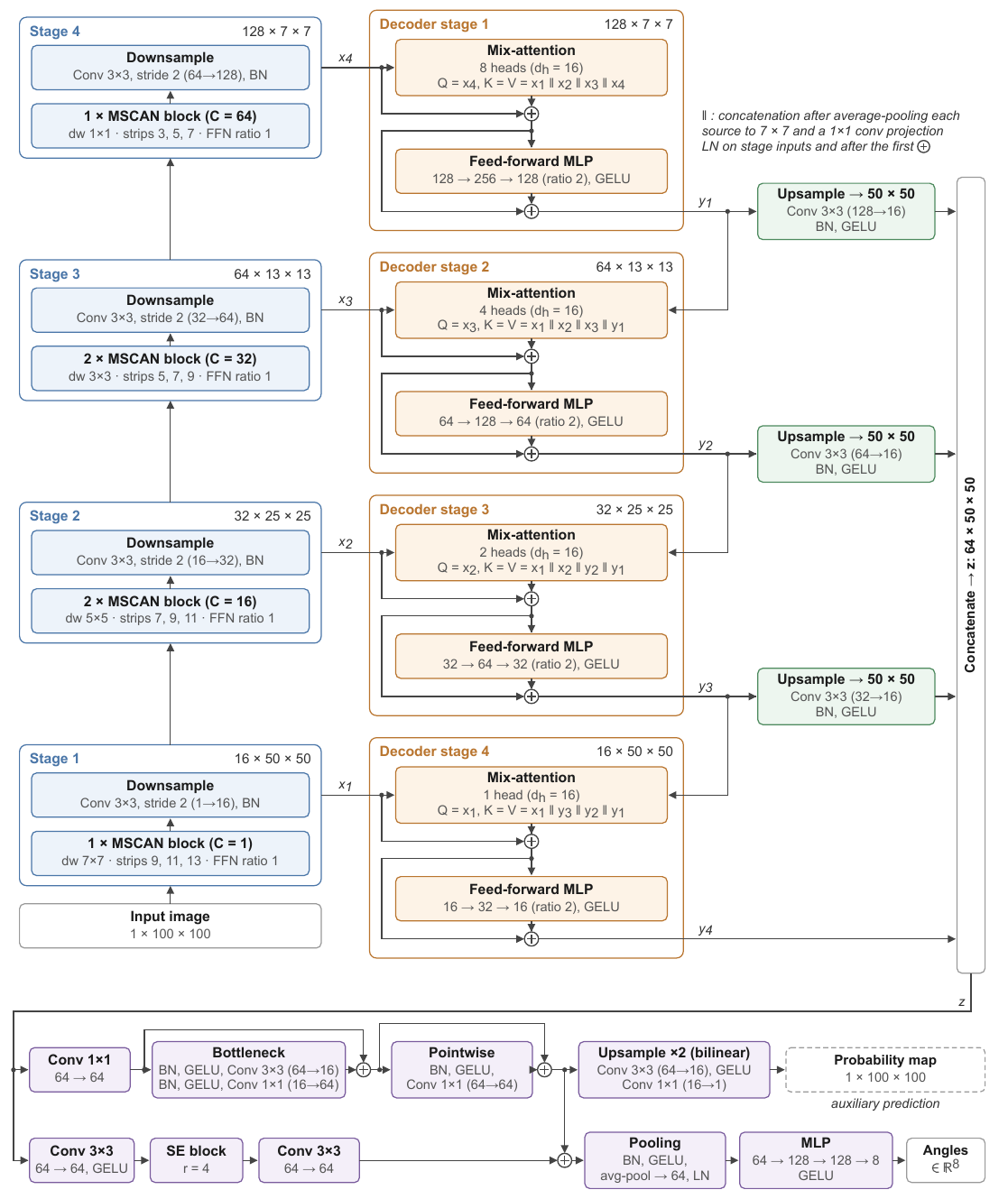}
    \caption[Model architecture of the InterdotRegressor]{\textbf{Model architecture of the InterdotRegressor}. A convolutional encoder learns a 2D representation of an input image at four successively coarser length scales (blue). A mix-attention decoder rebuilds the representation from the coarsest scale to the finest (orange). At each decoder stage, the encoder feature at that scale acts as the query, attending to a combined set of keys and values formed by pooling the encoder features and all previously decoded outputs to a common $7\times7$ grid and concatenating them. The three coarser decoder outputs are upsampled to $50\times50$ (green) and concatenated with the finest one into a single multi-scale feature map. This map feeds two output heads (purple). An image head refines it with residual convolutions and upsamples it to predict a probability map at the input resolution, used only as an auxiliary prediction during training (dashed). An angle head processes the same map to predict eight angles.}
    \label{fig:fig17}
\end{figure}

\clearpage

\section{Data generation and model training} \label{app:data_prep}
All training data is synthetic, and no model fine-tuning is carried out using experimental data samples. Parameters for generating training datasets are listed in Table \ref{tab:qarray_params}, and are used by the QArray simulation package \cite{van2024qarray, van2024codebase}. Across the DotRegimeClassifier, TriplePointDetector and InterdotRegressor, 150k, 120k and 150k training samples are generated, respectively, and a random test-train split of 0.15/0.85 is employed in training each model. For the DotRegimeClassifier, data is balanced equally (50k) across `Left Dot', `Right Dot' and `Both Dots' regimes. For both single dot regimes, the $t_c$ label is 0. Likewise, for the family of transition lines that are absent, the relevant distance label is assigned a 1. 

Across all models, ground-truth distance, coordinate and angle labels (not including $t_c$) are derived from a noiseless simulation with both latching and tunnel coupling disabled. During training, however, the networks are fed the original charge stability diagrams, and are therefore rewarded for ignoring transition-line offsets and hybridisation caused specifically by latching and tunnel-coupling. As a result, predicted transition lines are encouraged to locate only where a localised quantum dot would be degenerate with another electrochemical potential. For the InterdotRegressor, for example, this important training strategy leads to fitted metastable regions being consistent with the underlying device physics. It is for this reason that the $d_\mathrm{r}$ annotation in the bottom right panel of Fig.~\ref{fig:fig2}d is placed at the extension of the dot-reservoir charge transition.

Additional data augmentation is applied when training the DotRegimeClassifier and TriplePointDetector. Augmentations common to both models include Gaussian noise, smoothing, motion blur, inversion and illumination changes, as well as the addition of random streaks, hotspots and periodic signal undulations. The DotRegimeClassifier additionally uses sharpening, contrast adjustment and pixel offsets. The TriplePointDetector, meanwhile, uses axis warping to capture variations arising from non-constant capacitances and/or disorder landscapes. Each set of augmentations is applied on a per-sample level, randomised across batches and training epochs. We found it unnecessary to augment the training data for the InterdotRegressor, because the narrow voltage scan windows on which it typically performs inference made most experimental artefacts not captured by simulations absent.

\setlength\LTcapwidth{\textwidth}
\begin{center}
\tablebodyfont
\renewcommand{\arraystretch}{1.2}
\begin{tabularx}{\textwidth}{@{}l X l l l@{}}
\caption[Training data simulation parameters]{\textbf{Training data simulation parameters}.
Simulations performed with QArray take capacitance matrices and charge
occupations as mandatory arguments; tunnel-coupling, noise and latching models are applied using the package's built-in methods. Capacitances are dimensionless, in units of the dot self-capacitance. Gate-dot elements are written $C_{\mathrm{gd}}^{ik}$, with $i$ the dot and $k$ the gate, ordered as: P1, P2, Ps. Values indicate uniform ranges between which a parameter is sampled, except where a mode is given in parentheses, denoting a triangular distribution. Short-hand model names are used in column headings. Parameter ranges consistent with the DotRegime column are marked with a hyphen. The DotRegime column lists parameters for the `Both Dots' regime; the two single-dot regimes are identical except that $C_{\mathrm{gd}}^{22}$ is sampled from $0.7$--$1.0$, $t_c=0$, $p^{11}=p^{22}=1$, and the emptied dot's occupation is fixed at $-4$. In the `Both Dots' regime only, $C_{\mathrm{gd}}^{11}$ and $C_{\mathrm{gd}}^{22}$ are exchanged with probability $0.5$ so that exactly one of them equals $1$. After data generation, $t_c$ labels are min-max normalised to fall in the range [0,1]. Temperature and tunnel coupling are expressed in units of the electron charge multiplied by the plunger-gate addition voltage, so that one unit of simulated gate voltage adds one charge to a dot.} \label{tab:qarray_params} \\
\toprule
\textbf{Parameter} & \textbf{Description} & DotRegime & TriplePoint & Interdot \\
\midrule
\endfirsthead
$C_{\mathrm{dd}}^{11}=C_{\mathrm{dd}}^{22}$ & Dot self-capacitance & 1.0 & --- & --- \\
$C_{\mathrm{dd}}^{12}=C_{\mathrm{dd}}^{21}$ & Dot--dot mutual capacitance & 0.05 -- 1.0 & --- & 0.15 -- 0.3 \\
$C_{\mathrm{gd}}^{11}$ & Left plunger to left dot & 0.7 -- 1.0 & --- & 0.5 -- 0.8 \\
$C_{\mathrm{gd}}^{22}$ & Right plunger to right dot & 1.0 & 0.7 -- 1.0 & 0.5 -- 0.8 \\
$C_{\mathrm{gd}}^{12}$ & Right plunger to left dot & 0 -- 0.35 & --- & --- \\
$C_{\mathrm{gd}}^{21}$ & Left plunger to right dot & 0 -- 0.35 & --- & --- \\
$C_{\mathrm{gd}}^{13}$ & Sensor plunger to left dot & 0 -- 0.2 & --- & 0 -- 0.1 \\
$C_{\mathrm{gd}}^{23}$ & Sensor plunger to right dot & 0 -- 0.1 & 0 -- 0.2 & --- \\
$C_{\mathrm{ds}}^{1}$ & Left dot to sensor dot & 0.005 -- 0.3 (0.01) & 0 -- 0.2 & 0 -- 0.08 (0.01) \\
$C_{\mathrm{ds}}^{2}$ & Right dot to sensor dot & 0.005 -- 0.3 (0.01) & 0 -- 0.2 & 0 -- 0.08 (0.01) \\
$C_{\mathrm{gs}}^{1}$ & Left plunger to sensor dot & 0 -- 0.2 & 0 -- 0.1 & 0 -- 0.1 \\
$C_{\mathrm{gs}}^{2}$ & Right plunger to sensor dot & 0 -- 0.2 & 0 -- 0.1 & 0 -- 0.1 \\
$C_{\mathrm{gs}}^{3}$ & Sensor plunger to sensor dot & 1.0 & --- & --- \\
$t_c$ & Tunnel coupling & 0 -- 0.35 & 0 -- 0.2 & 0 -- 0.06 \\
$T$ & Temperature & 0 -- 200 (150) & --- & --- \\
$\lambda$ & Coulomb peak width & 0.05 -- 0.2 & 0.04 -- 0.2 & --- \\
$s_{\mathrm{occ}}$ & Coulomb peak position (fraction of occupation) & (0.50$\pm$) 0.02 -- 0.1 & --- & --- \\
$\gamma^1$ & White noise amplitude & 0 -- 0.035 & 0.01 -- 0.04 & 0 -- 0.03 \\
$\gamma^2$ & Telegraphic noise amplitude & 0 -- 0.012 & --- & --- \\
$p'$ & Per-pixel telegraphic noise start probability & 0 -- 0.01 & --- & --- \\
$p''$ & Per-pixel telegraphic noise stop probability & $p'/100$ -- $100\,p'$ & --- & --- \\
$p^{11}=p^{22}$ & Per-pixel lead transition probability & 0.5 -- 1.0 & 0.3 -- 1.0 & 0.2 -- 1.0 \\
$p^{12}=p^{21}$ & Per-pixel interdot transition probability & 1.0 & --- & --- \\
$p_x$ & Advanced latching probability, $x$ transition & 0.2 -- 1.0 (0.8) & 0.3 -- 1.0 (0.8) & 0 -- 0.2 (0.02) \\
$p_y$ & Advanced latching probability, $y$ transition & 0 -- 0.3 (0.02) & 0.01 -- 0.1 (0.02) & 0 -- 0.2 (0.02) \\
$p_z$ & Advanced latching probability, interdot transition & 0 -- 1.0 & 0.05 -- 1.0 & --- \\
$n_1$ & Left dot occupation at scan centre & $-0.5$ -- 4 & $-1.5$ -- 5 & 1.8 -- 3.2 \\
$n_2$ & Right dot occupation at scan centre & $-0.5$ -- 4 & $-1.5$ -- 5 & 0.8 -- 2.2 \\
$v$ & Voltage axes swing (half-range) & 1.5 -- 2.5 & 1.0 -- 3.5 & 0.25 -- 0.35 \\
$\alpha_{x},\alpha_{y}$ & Sensor compensation factor ($\alpha=1$ cancels exactly) & 0.9 -- 1.5 & 0.7 -- 1.5 & 0.5 -- 1.7 \\
$v_{Psx},v_{Psy}$ & Sensor plunger step per unit $P_1$, $P_2$ ($=C_{\mathrm{gs}}^{1,2}\alpha_{x,y}$) & 0 -- 0.30 & 0 -- 0.15 & 0 -- 0.17 \\
$N_{\mathrm{px}}$ & Image resolution & $100\times100$ & $128\times128$ & --- \\
$P_{T/t_c/\mathrm{latch}}$ & Broadening mechanism probabilities & 0.15/0.60/0.25 & 0.15/0.50/0.35 & 0.15/0.35/0.50 \\
\bottomrule
\end{tabularx}
\end{center}

\subsection{Network training} \label{app:training}
All three networks were trained from scratch and with the same optimisation framework: AdamW with decoupled weight decay, a one-cycle learning-rate schedule stepped once per epoch, automatic mixed precision with dynamic loss scaling, and gradient clipping to a global $\ell_2$ norm of 1.0. Training was parallelised across 8 Nvidia RTX 4000 Ada Generation GPUs, with gradients averaged across devices. The one-cycle schedule increases the learning rate from $\eta_\mathrm{max}/d_0$ to its peak $\eta_\mathrm{max}$ over the warm-up fraction of training, then anneals it along a cosine to $\eta_\mathrm{max}/d_1$. Over the same schedule, it varies the AdamW momentum coefficient $\beta_1$ inversely between 0.95 and 0.85, while $\beta_2 = 0.999$ is fixed. 

\begin{table}[b]
\centering
\caption[Training hyperparameters]{\textbf{Training hyperparameters of the three neural network models.}}
\label{tab:training_hyperparameters}
\renewcommand{\arraystretch}{1.2}
\begin{tabular}{lccc}
\toprule
 & DotRegimeClassifier & TriplePointDetector & InterdotRegressor \\
\midrule
Optimiser & AdamW & AdamW & AdamW \\
Scheduler & OneCycleLR & OneCycleLR & OneCycleLR \\
Peak learning rate $\eta_\mathrm{max}$ & $5\times10^{-4}$ & $2\times10^{-4}$ & $5\times10^{-4}$ \\
Warm-up fraction & 0.10 & 0.05 & 0.10 \\
Initial LR factor $d_0$ & 25 & 25 & 50 \\
Final LR factor $d_1$ & 100 & 100 & 1000 \\
Batch size (per GPU) & 64 & 16 & 32 \\
Epochs & 120 & 150 & 100 \\
Weight decay & $1\times10^{-4}$ & $5\times10^{-4}$ & $1\times10^{-4}$ \\
Gradient clipping (norm) & 1.0 & 1.0 & 1.0 \\
Model size (parameters) & 2.17M & 2.14M & 0.67M \\
\bottomrule
\end{tabular}
\end{table}

Where a network uses several parameter groups, each group follows the same learning-rate schedule envelope, scaled by a given multiplier. For the DotRegimeClassifer, a 0.1 multiplier is used for the convolutional backbone, 5 for the contrastive projection head, and 0.2 for the reference-point head and query projections of the deformable attention module. In the TriplePointDetector, a multiplier of 0.2 is used for the backbone and 0.5 for the edge extractor. All other parameters follow the nominal learning rate schedule.

\subsection{Loss functions}
All heads of the DotRegimeClassifier are trained in parallel using a loss given by a sum of the following contributions:
\begin{equation}
  \mathcal{L} = \mathcal{L}^\mathrm{CE} + 5\,\mathcal{L}^\mathrm{MSE} + \mathcal{L}^\mathrm{WMSE} + 0.5\left(\mathcal{L}^\mathrm{cond}_1 + \mathcal{L}^\mathrm{cond}_2\right) + \mathcal{L}^\mathrm{SC}.
\end{equation}
$\mathcal{L}^\mathrm{CE}$ is the cross-entropy loss for the regime classification and $\mathcal{L}^\mathrm{MSE}$ the mean squared error of distance predictions. $\mathcal{L}^\mathrm{WMSE}$ is a weighted mean squared error of the tunnel coupling, with weight 10 for samples with non-zero $t_c$ and 2 otherwise, which compensates for the majority of samples having $t_c = 0$. The two conditional loss terms, $\mathcal{L}^\mathrm{cond}_1$ and $\mathcal{L}^\mathrm{cond}_2$, enforce consistency between the predicted regime and outputs of the distance and tunnel-coupling heads.
\begin{equation}
  \mathcal{L}^\mathrm{cond}_1 = P_\mathrm{L}\,(d_\mathrm{R} - 1)^2 + P_\mathrm{R}\,(d_L - 1)^2, \qquad
  \mathcal{L}^\mathrm{cond}_2 = (P_\mathrm{L} + P_\mathrm{R})\,t_c^2.
\end{equation}
This mitigates, for example, the network predicting a finite distance to an absent transition line family, or a non-zero tunnel coupling, while classifying the regime as `Left Dot' or `Right Dot'. Finally, $\mathcal{L}^\mathrm{SC}$ is the supervised contrastive loss, applied to embeddings produced by the projection head from the CLS token (see Fig.~\ref{fig:fig14}). This term shapes the network's latent space so that images of the same dot regime have similar embeddings, while those of different regimes have dissimilar embeddings. It also encourages the embeddings to be invariant to experimental artefacts mimicked by data augmentations. The loss is a weighted sum of two terms, defined in Ref.~\cite{khosla2020supervised}: a self-supervised contrastive term, which brings each image's embedding closer to that of its augmented counterpart while separating it from other images, and a supervised contrastive term, which additionally brings embeddings of images belonging to the same regime closer together. The self-supervised and supervised terms are weighted by $\alpha = 0.99$ and $1-\alpha$, respectively, with temperature $\tau = 0.1$. Only this loss term uses augmented images of the DotRegimeClassifier. \\

Before a loss can be computed for the TriplePointDetector, each labelled pair of triple points must be assigned to a query that predicts it. This is because the network's 25 decoder queries are unordered: no query is tied to a specific label index. This is done with the Hungarian algorithm~\cite{kuhn1955hungarian}, as in DETR~\cite{carion2020end}, which finds the one-to-one assignment between queries and labelled pairs that minimises the total matching cost. Here, the matching cost is given by:
\begin{equation}
    \mathcal{L}^\mathrm{match} = \mathcal{L}^\mathrm{NLL} + \mathcal{L}^\mathrm{wing},
\end{equation}
with $\mathcal{L}_\mathrm{NLL}$ the negative log-likelihood of outputs from the presence head, and $\mathcal{L}_\mathrm{wing}$ the Wing loss~\cite{feng2018wing} ($w = 0.05$, $\epsilon = 0.005$, in coordinates normalised to $[0, 1]$), applied to the output of the coordinate head. Queries left unassigned are treated as predicting no triple points ($\mathrm{presence}=0$). After matching, the training loss is computed as follows,
\begin{equation}
  \mathcal{L} = 20\,\mathcal{L}^\mathrm{focal} + \mathcal{L}^\mathrm{wing} + \mathcal{L}^\mathrm{CE},
\end{equation}
where $\mathcal{L}^\mathrm{focal}$ is a binary focal loss~\cite{lin2017focal} ($\gamma = 2$, $\alpha = 0.7$) applied to the predicted triple point presences, and $\mathcal{L}^\mathrm{wing}$ is the same Wing loss defined above. The focal loss is averaged over all 50 triple point predictions (two per query), introducing a penalty for unmatched triple points. The Wing loss applies only to matched predictions. $\mathcal{L}^\mathrm{CE}$ is the cross-entropy loss over connections, and is applied to connection probabilities with each labelled triple point endpoint, or `no connection', as targets.

Losses for the TriplePointDetector are applied at every decoder layer (deep supervision), each with its own Hungarian matching, and per-layer losses are summed. An exponential moving average of the weights (decay 0.999, updated every optimisation step) is used in train-time evaluations and by the final model. \\

Lastly, the loss for the InterdotRegressor reads:
\begin{equation}
  \mathcal{L} = \mathcal{L}^\mathrm{MSE} + \mathcal{L}^\mathrm{BCE}_1 + 0.2\,\mathcal{L}^\mathrm{BCE}_2
  + \mathcal{L}^\mathrm{sharp},
\end{equation}
where $\mathcal{L}^\mathrm{MSE}$ is the mean squared error of angle predictions and $\mathcal{L}^\mathrm{BCE}_1$ is the binary cross entropy of the pixel-wise probability maps of transition lines. The second binary cross entropy term $\mathcal{L}^\mathrm{BCE}_2$ uses maps rendered from the predicted angles, and propagates its loss gradients to both prediction heads, encouraging consistency in the embedding space. $\mathcal{L}_\mathrm{sharp} = \left( 0.5 - |\sigma(z) - 0.5|\right)^2$ pushes the predicted map towards binary values.

\clearpage

\section{Model benchmarks} \label{app:benchmarks}
To benchmark the DotRegimeClassifier, we use the same in-distribution dataset as in Fig.~\ref{fig:fig12}, comprising 200 images of charge stability diagrams. Per-image inference results are shown in Fig.~\ref{fig:fig17}. In summary, 184 of the 200 images (92\%) are assigned the correct regime among `Left Dot', `Right Dot' and `Both Dots'. Across those correct predictions, the softmax probability is 0.984 on average, indicating confident classifications. For incorrectly classified images, the highest softmax probability is 0.897 on average, reflecting the weaker confidence in those incorrect classifications.  

Distance predictions $d_\mathrm{L}$ and $d_\mathrm{R}$ further show good performance. The mean absolute error across all distance predictions is 5.73 pixels, which translates to 2.32~mV. The median error is considerably smaller, at 2.33 pixels (0.94~mV). Across all 240 labelled distances, 234 (97.5\%) land on the correct side of 0.5 when normalised by the image's diagonal, which is the break-point value at which $d_i$'s score contribution is designed to saturate. 164 of 168 distances are correctly predicted as being below 0.5, and 70 of 72 are correctly predicted above. In all 40 cases where a transition line family is absent, the model correctly predicts a single dot regime and $d_i \approx 1$. 

To benchmark $t_c$, two labelling methods are used, detailed in Supplementary Note \ref{app:tc_maths}. The average of the two labels is used to report statistics here. The mean absolute $t_c$ error is 0.031, with a median of 0.011. Across 55 images labelled as either `Left Dot' or `Right Dot', and correspondingly have zero tunnel-coupling, the predicted $t_c$ is at most 0.021, and in 53 of these cases is below 0.01. For `Both Dots' images where the ground truth $t_c$ is non-zero, the error is marginally higher, with absolute mean 0.050 and median 0.028. This is why the tuning score is given a smaller penalty at the left tail of $t_c$, where predicted values can be comparable to their error.

To benchmark the TriplePointDetector, we use a dataset of 30 charge stability diagram images containing 605 hand-labelled triple points. A prediction only counts as a match within a 9 pixel radius, which corresponds to about one half of the smallest separation between charge addition lines in the dataset. A performance summary is given in Fig.~\ref{fig:fig19}. Precision and recall at a detection threshold of 0.540 are 0.980 and 0.964, respectively. Across all true positive predictions, the mean absolute localisation error is 1.73 pixels (0.68~mV) with a median of 1.54 pixels (0.60~mV). Connectivity predictions have almost equivalent precision and recall at a threshold of 0.080, coming in at 0.978 and 0.960. This indicates that the performance of the adjacency head depends largely on presence and coordinate heads, which, in line with expectation, correlates their confusion matrices. The mean absolute error in the length of all predicted connections, including those within a pair of triple points, is 1.26 pixels (0.50~mV). The mean absolute error in the angle of inter-pair connections is $2.6$\unit{\degree}.

Finally, to benchmark the InterdotRegressor, we use a dataset of 130 charge stability diagram images. The labelling procedure involves annotating the endpoint of dot-reservoir transitions along each image border and the two triple points. Ground truth angles are calculated from the annotated coordinates. The mean absolute error across all eight angles is $1.37$\unit{\degree} with a median of $0.83$\unit{\degree}. This leads to an overall narrow distribution in the localisation error of the interdot midpoint, with absolute mean equal to 1.50 pixels (0.19~mV), and median 1.06 pixels (0.14~mV). Full details are shown in Fig.~\ref{fig:fig20}.

\begin{figure}[b]
    \centering
    \includegraphics[width=\linewidth]{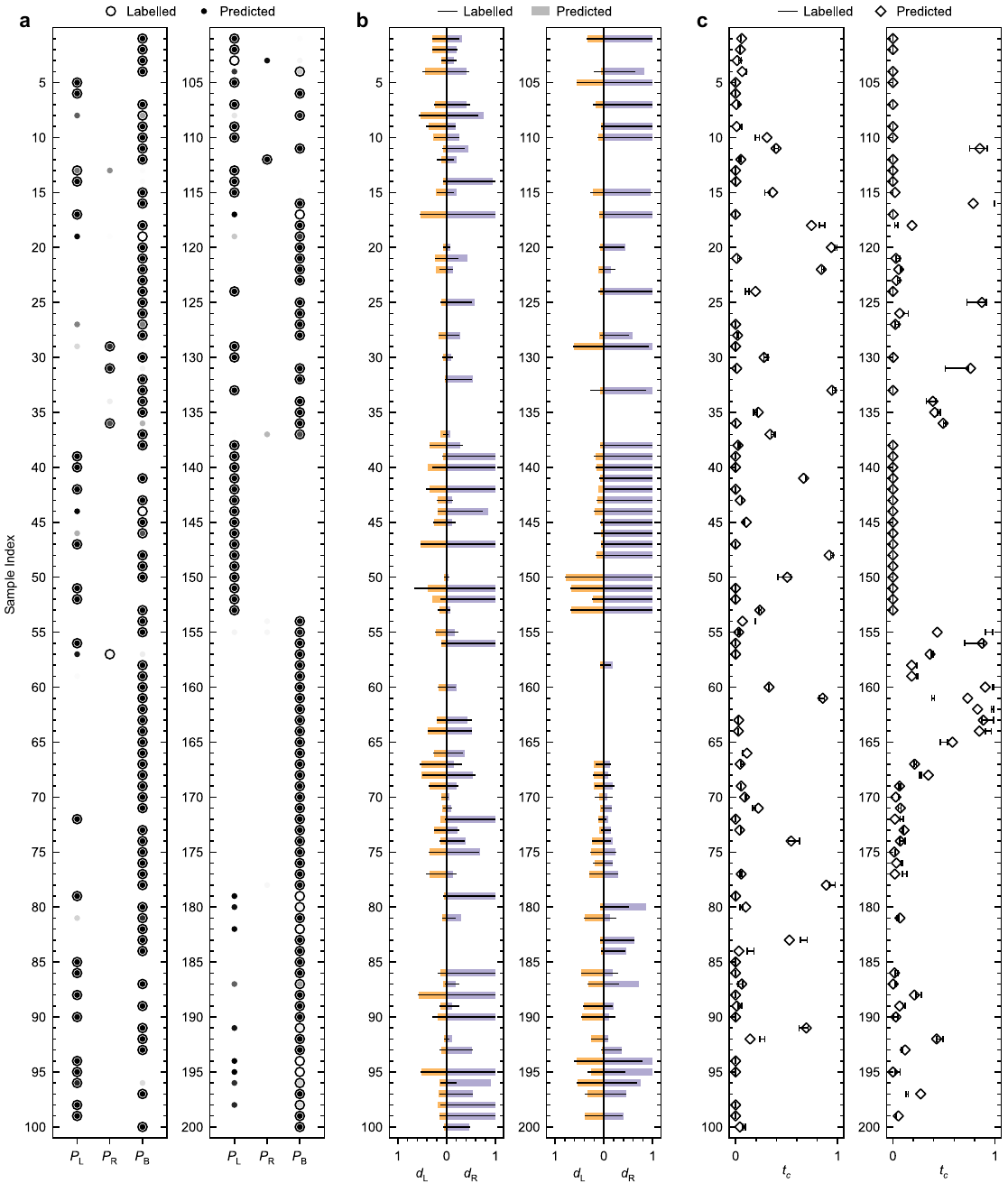}
    \caption[Experimental performance of the DotRegimeClassifier]{\textbf{Experimental performance of the DotRegimeClassifier.} \textbf{a} Benchmark of regime classification, with the colour of each marker corresponding to the predicted softmax probability for each class: `Left Dot' ($P_\mathrm{L}$), `Right Dot' ($P_\mathrm{R}$), `Both Dots' ($P_\mathrm{B}$). \textbf{b} Benchmark of predicted distances from the upper right corner of each scan to the first appearing charge transition line for left ($d_\mathrm{L}$) and right ($d_\mathrm{R}$) quantum dots. Distances are normalised by the image diagonal. \textbf{c} Benchmark of the predicted tunnel-coupling ($t_c$). Sample indices shared across figure panels correspond to the same charge stability diagram. The same 200 samples are used here as for the in-distribution dataset of Fig.~\ref{fig:fig13}. Samples omitted from the benchmark could not be confidently labelled. $t_c$ labels are produced using the procedure described in Supplementary Note \ref{app:tc_maths}.}
    \label{fig:fig18}
\end{figure}

\clearpage

\begin{figure}[t]
    \centering
    \includegraphics[width=\linewidth]{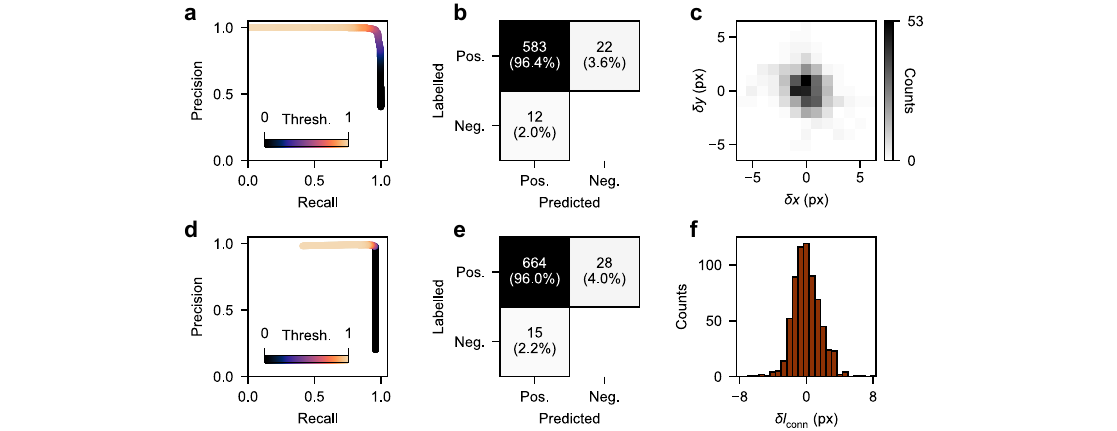}
    \caption[Experimental performance of the TriplePointDetector]{\textbf{Experimental performance of the TriplePointDetector.} \textbf{a} Precision-recall curve for triple point detection. A prediction is classified as a true positive if it lies within a 9 pixel radius of a labelled triple point. No double counting is allowed. \textbf{b} Confusion matrix for triple point detection at a threshold that maximises the F1 score (0.540), calibrated from (a). Raw values corresponding to total counts. Top row percentages are relative to the total number of labelled positives, hence, the true positive percentage corresponds to the recall and the false negative percentage corresponds to the miss rate ($1 - \mathrm{recall}$). The false positive percentage is relative to total number of predicted positives, hence, its percentage corresponds to the false discovery rate ($1 - \mathrm{precision}$). The true negative cell is omitted, because the number of candidate non-triple points is unbounded, making the count undefined. \textbf{c} 2D histogram of pixel errors in the placement of true positive triple points. \textbf{d--e} Same as (a--b), but for connections between triple points. The optimal detection threshold from (a) is used, and the threshold displayed here pertains only to connections, which maximises the F1 score at a value of 0.080. \textbf{f} Histogram of errors in the length of connections, stated as the prediction minus the label.}
    \label{fig:fig19}
\end{figure}

\begin{figure}[b]
    \centering
    \includegraphics[width=\linewidth]{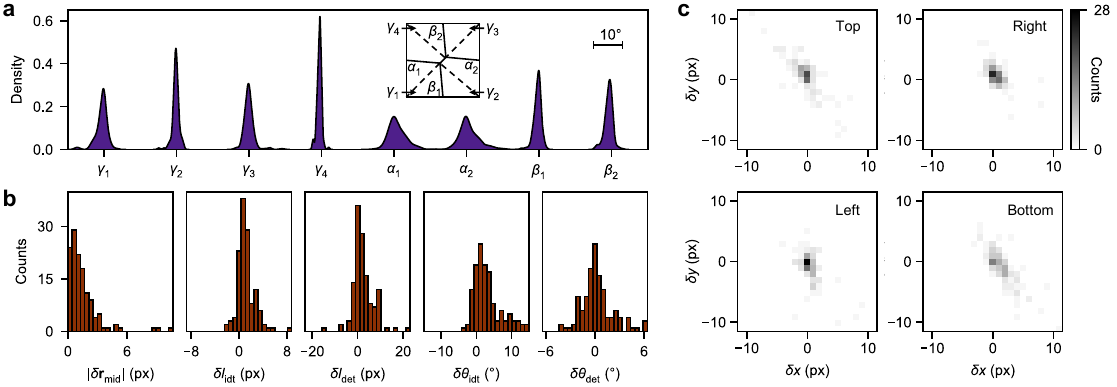}
    \caption[Experimental performance of the InterdotRegressor]{\textbf{Experimental performance of the InterdotRegressor.} \textbf{a} Error distributions for each of the 8 predicted angles, each located according to the inset. Poorer $\alpha_1$ and $\alpha_2$ predictions are a result of the right quantum dot locating further from ohmic reservoirs and the sensor, which increases charge latching and reduces charge sensitivity. \textbf{b} Histograms of errors in derived quantities. Each error is reported as the prediction minus the label. Moving from left to right: centre of the interdot charge transition (IDT), length of the IDT, apex separation of candidate metastable regions, angle of elevation of the IDT, and angle of elevation of the detuning axis. \textbf{c} 2D histograms of pixel errors in the placement of vertices enclosing candidate metastable regions. The colourbar is shared across all subplots. Statistics are gathered from 130 experimental test samples.}
    \label{fig:fig20}
\end{figure} 

\clearpage

\section{Ramp time calibration simulations}\label{app:ramp_sims}

We substantiate the ramp-time calibration procedure of the main text (Fig.~\ref{fig:fig4}a) using simulations of the system's coherent and dissipative dynamics. \\

\noindent \textbf{Hamiltonian description} \vspace{6pt} \\
We consider a 5-dimensional Hamiltonian with basis ordering $\{\ket{S_{02}}, \ket{\downarrow\downarrow}, \ket{\uparrow\downarrow}, \ket{\downarrow\uparrow}, \ket{\uparrow\uparrow}\}$, with arrows denoting single-dot spin projections along the lab-frame z-axis. A diagonal detuning term $\varepsilon$ sets the reference energy at the degeneracy point between the doubly-occupied singlet $S_{02}$ and the $(1,1)$ manifold of two-spin product states. $S_{02}$ couples to the $(1,1)$ singlet component, $S_{11} = \frac{1}{\sqrt{2}}\left(\ket{\uparrow\downarrow} - \ket{\downarrow\uparrow}\right)$,
via a spin-conserving tunnel coupling $t_c$, and to the $(1,1)$ triplet manifold via a spin-orbit-mediated spin-flip tunnel coupling of magnitude $t_{\mathrm{so}}$ along unit vector $\hat{n}_{\mathrm{so}}$. Each dot is assigned a unique $g$-tensor $\boldsymbol{g}_\mathrm{L/R}$,
capturing the strong anisotropy and site-dependence of $g$-factors typical of Ge/SiGe hole quantum dots. An external magnetic field $\vec{B}$ is applied in the lab-frame according to $\vec{B} = B(\sin\theta\cos\phi,\ \sin\theta\sin\phi,\ \cos\theta)$, with $B$ the field magnitude, and $\theta$ and $\phi$ defining polar and azimuthal angles, respectively. The sample's out-of-plane growth direction is aligned with $z$ ($\theta=0$), the in-plane direction parallel to the double-quantum-dot axis is aligned with $x$ ($\theta=\pi/2, \phi=0$), and $y$ lies in-plane and perpendicular to the dot axis ($\theta=\phi=\pi/2$). Following the convention of Refs.~\cite{kelly2026identification, seidler2025spatial}, we define Zeeman vectors of each dot as
\begin{equation}
\boldsymbol{\Delta}_\mathrm{L} \equiv \frac{\mu_B}{2}\, \boldsymbol{g}_\mathrm{L} \cdot \vec{B}, \qquad
\boldsymbol{\Delta}_\mathrm{R} \equiv \frac{\mu_B}{2}\, \boldsymbol{g}_\mathrm{R} \cdot \vec{B},
\end{equation}
with Cartesian components $\Delta_\mathrm{L}^{x,y,z}$, $\Delta_\mathrm{R}^{x,y,z}$. The full Hamiltonian reads:
\begin{equation}
H =
\begin{pmatrix}
-\varepsilon & t_{\mathrm{so}}(n_{\mathrm{so}}^y + i n_{\mathrm{so}}^x) & t_c + i t_{\mathrm{so}} n_{\mathrm{so}}^z & -t_c + i t_{\mathrm{so}} n_{\mathrm{so}}^z & t_{\mathrm{so}}(n_{\mathrm{so}}^y - i n_{\mathrm{so}}^x) \\[6pt]
t_{\mathrm{so}}(n_{\mathrm{so}}^y - i n_{\mathrm{so}}^x) & -\Delta_\mathrm{L}^z - \Delta_\mathrm{R}^z & \Delta_\mathrm{L}^x + i\Delta_\mathrm{L}^y & \Delta_\mathrm{R}^x + i\Delta_\mathrm{R}^y & 0 \\[6pt]
t_c - i t_{\mathrm{so}} n_{\mathrm{so}}^z & \Delta_\mathrm{L}^x - i\Delta_\mathrm{L}^y & \Delta_\mathrm{L}^z - \Delta_\mathrm{R}^z & 0 & \Delta_\mathrm{R}^x + i\Delta_\mathrm{R}^y \\[6pt]
-t_c - i t_{\mathrm{so}} n_{\mathrm{so}}^z & \Delta_\mathrm{R}^x - i\Delta_\mathrm{R}^y & 0 & -\Delta_\mathrm{L}^z + \Delta_\mathrm{R}^z & \Delta_\mathrm{L}^x + i\Delta_\mathrm{L}^y \\[6pt]
t_{\mathrm{so}}(n_{\mathrm{so}}^y + i n_{\mathrm{so}}^x) & 0 & \Delta_\mathrm{R}^x - i\Delta_\mathrm{R}^y & \Delta_\mathrm{L}^x - i\Delta_\mathrm{L}^y & \Delta_\mathrm{L}^z + \Delta_\mathrm{R}^z
\end{pmatrix}.
\label{eq:hamiltonian}
\end{equation}

\begin{figure}[t]
    \centering
    \includegraphics[width=\linewidth]{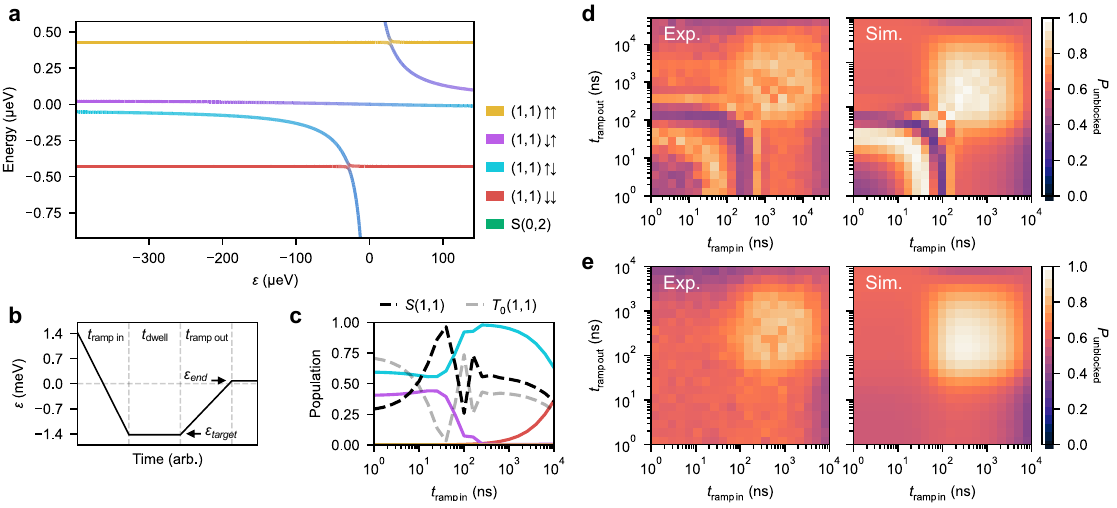}
    \caption[Simulated detuning ramps]{\textbf{Simulated detuning ramps.} \textbf{a} Eigenvalue spectrum of the Hamiltonian in \eqref{eq:hamiltonian} using the parameters in Table ~\ref{tab:sim_params}. Branches are coloured by the character of the instantaneous eigenstates with respect to the local-field basis states shown in the legend. 
    \textbf{b} Detuning path used in experiments and simulations. In experiments, a read-out time of 200~\unit{\micro\second} is used at $\varepsilon_\mathrm{end}$. In simulations, this is emulated by dephasing the final state. \textbf{c} Simulated state populations as a function of $t_\mathrm{ramp\ in}$ with $t_\mathrm{dwell}=100$~ns. For short ramps, an $S_{11}$ state is prepared, which evolves during the dwell period into a predominantly $T_0$ state. Oscillations appear with increasing $t_\mathrm{ramp\ in}$ due to phase accumulation along the ramp. Owing to Landau-Zener physics, an $\ket{\uparrow\downarrow}$ eigenstate is prepared at appreciable ramp times, which, at long ramp times, becomes replaced by an increasing $\ket{\downarrow\downarrow}$ population. \textbf{d} Comparison of experimental and simulated PSB-readout data for the detuning sequence shown in (b) with $t_\mathrm{dwell}=100$~ns. The response along the bottom row of data ($t_\mathrm{ramp\ out}=10^0$) can be understood from the state population map in (c), which is acquired from the same simulation. \textbf{e} Comparison of experimental and simulated PSB-readout data with $t_\mathrm{dwell}=10$~\unit{\micro\second}. The $\ket{\uparrow\downarrow}$ state is stationary, and its initialisation survives the dwell period, whereas $S_{11}$ and $T_0$ states become dephased.}
    \label{fig:fig21}
\end{figure}

Henceforth, we label eigenstates by their dominant character in the local-field basis at each value of $\varepsilon$, rather than along the lab-frame $\sigma_z$ in which $H$ is written. As depicted in Fig.~\ref{fig:fig21}a, this convention assigns $\ket{\downarrow\downarrow}$ to the eigenstate with each spin's magnetic moment anti-aligned with the local quantisation axis of its dot, making it, by construction, the lowest-energy eigenstate deep in the $(1,1)$ manifold for any field direction or $g$-tensor anisotropy. \\

\noindent \textbf{Pulse sequence and operators} \vspace{6pt} \\
The simulated pulse sequence, shown in Fig.~\ref{fig:fig21}b, mimics that of S2 in Fig~\ref{fig:fig3}biii and consists of three segments: a linear ramp from $\varepsilon_\mathrm{start}$ deep in (0,2) to $\varepsilon_\mathrm{target}$ deep in 
$(1,1)$, a fixed dwell period $t_\mathrm{dwell}$ at 
$\varepsilon_\mathrm{target}$, and a linear ramp from $\varepsilon_\mathrm{target}$ to the readout point 
$\varepsilon_\mathrm{end}$ back in (0,2). The open-system dynamics are governed by the Lindblad master equation
\begin{equation}
    \dot{\rho} = -\frac{i}{\hbar}[H(\varepsilon(t)), \rho] 
    + \sum_k \left( L_k(\varepsilon(t)) \rho L_k^\dagger(\varepsilon(t))
    - \frac{1}{2}\left\{L_k^\dagger(\varepsilon(t)) L_k(\varepsilon(t)), \rho\right\} \right),
\end{equation}
with jump operators $L_k$ defined below. Linear ramps are approximated as piecewise-constant detuning steps, each propagated via matrix exponentiation of the corresponding instantaneous Lindbladian. The evolution is simulated over a logarithmically spaced grid of $t_\mathrm{ramp\,in}$ and $t_\mathrm{ramp\,out}$, with the system initialised in the ground eigenstate of $H$ at $\varepsilon_\mathrm{start}$. Following the evolution, state populations are constructed in the singlet-triplet basis and an unblocked probability is defined by
\begin{equation} \label{eq:unblocked_prob}
    P_{\mathrm{unblocked}} = 1 - \left(P_{T_-} + P_{T_0} + P_{T_+}\right),
\end{equation}
Here, it is assumed that $S_{11}$ tunnels freely to $S_{02}$ during the readout period.

We include three spin dephasing channels and one charge relaxation channel. The dephasing jump operators take the form
\begin{equation}
    L_k(\varepsilon) = c_k \sum_n \langle n(\varepsilon) | A_k | n(\varepsilon) 
    \rangle \, |n(\varepsilon)\rangle\langle n(\varepsilon)|,
\end{equation}
where $|n(\varepsilon)\rangle$ are the instantaneous eigenstates of $H(\varepsilon(t))$, $A_k$ is a channel-specific coupling operator, and $c_k$ is a rate normalisation fixed by the relevant coherence time. The first dephasing channel couples through
\begin{equation}
    A_1 = -\frac{\partial H}{\partial \varepsilon} = \mathrm{diag}(1, 0, 0, 0, 0).
\end{equation}
By the Hellmann--Feynman theorem, $\langle n(\varepsilon) | A_1 | n(\varepsilon) \rangle = \partial E_n / \partial \varepsilon$, naturally reproducing the charge-noise sweet-spot deep in $(1,1)$. This channel has the effect of suppressing Landau--Zener--St\"uckelberg interference fringes, consistent with the experimental situation in which each pulse sequence repetition is subject to low-frequency charge noise that randomises its accumulated phase. The second and third channels couple through the local-field spin difference and sum operators,
\begin{equation}
    A_2 = \frac{1}{2}
    \left(\hat{n}_\mathrm{L} \cdot \boldsymbol{\sigma}_\mathrm{L} - 
    \hat{n}_\mathrm{R} \cdot \boldsymbol{\sigma}_\mathrm{R}\right), \qquad
    A_3 = \frac{1}{2}
    \left(\hat{n}_\mathrm{L} \cdot \boldsymbol{\sigma}_\mathrm{L} + 
    \hat{n}_\mathrm{R} \cdot \boldsymbol{\sigma}_\mathrm{R}\right),
\end{equation}
where $\hat{n}_\mathrm{L/R} = \boldsymbol{h}_\mathrm{L/R}/|\boldsymbol{h}_\mathrm{L/R}|$ are the local quantisation axes of each dot. $A_2$ drives dephasing between 
eigenstates with opposite spin-difference character, primarily the $S_{11}$--$T_0$ coherence, while $A_3$ drives dephasing between eigenstates with opposite spin-sum character, primarily the $S_{11}$--$T_\pm$ coherences. The rate normalisations for the three dephasing channels are given by:
\begin{equation}
    c_1 = \sqrt{2/T_{2,\mathrm{min}}^\star}, \qquad c_2 = \sqrt{1/(2T_{2,\mathrm{ST_0}}^\star)}, \qquad c_3 = \sqrt{2/T_{2,\mathrm{ST_\pm}}^\star}.
\end{equation}

The charge relaxation channel is spin-conserving, and transfers population between the two singlet states, $S_{02}$ and $S_{11}$, in the energetically downhill direction. The channel is constructed by projecting $H$ onto the singlet subspace,
\begin{equation}
    H_S = V_S^\dagger\, H\, V_S, \qquad 
    V_S = \begin{pmatrix} \ket{S_{02}} & \ket{S_{11}} \end{pmatrix},
\end{equation}
and diagonalising the resulting $2\times2$ block to obtain upper and lower singlet branches $\ket{u(\varepsilon)}$ and $\ket{l(\varepsilon)}$, separated by $\omega_{ul} = (E_u - E_l)/\hbar$. The jump operator is then,
\begin{equation}
    L(\varepsilon) = \sqrt{\kappa\big(\omega_{ul}(\varepsilon)\big)}\,
    \langle l(\varepsilon) | A_1 | u(\varepsilon) \rangle \,
    |l(\varepsilon)\rangle\langle u(\varepsilon)|, \quad E_u > E_l,
\end{equation}
with rate factor $\kappa(\omega) = \kappa_0 (\omega/\omega_\mathrm{ref})^p$. We take $p=3$, as follows from the acoustic-phonon density of states combined with a deformation-potential coupling. The prefactor $\kappa_0$ is fixed by requiring the relaxation rate at $\varepsilon = 0$ to be $1/T_{1,\mathrm{charge}}$, with $\omega_\mathrm{ref} = 2t_c/\hbar$ the singlet splitting at that point. Physically, this channel models phonon-assisted inelastic tunnelling between the two quantum dots. 

We neglect spin relaxation, because spin $T_1$ times in planar Ge are typically much longer than the timescales considered here \cite{stano2022review}. Spin relaxation can be faster at the readout point, but the fact that we resolve $ST_0$ oscillations with a 100~\unit{\micro\second} readout time shows that it remains slow on the measurement time-scale in this device. This is why $T_0$ is included in \eqref{eq:unblocked_prob}, which would not be the case in a parity-readout regime. All simulation parameters used in this work are summarised in Table~\ref{tab:sim_params}. \\

\noindent \textbf{Analysis and comparison to experiments} \vspace{6pt} \\
The simulated two-dimensional population maps shown in Fig.~\ref{fig:fig21} quantitatively reproduce the experimental measurements. We will now proceed to explain their key features by first considering the row of data at $t_\mathrm{ramp\ out}=10^0$~ns in Fig.~\ref{fig:fig21}d. For $1\leq t_\mathrm{ramp\ in}\lesssim 10$~ns, the charge anti-crossing is traversed diabatically; however, a short $T_{1,\mathrm{charge}}$ leads to a predominantly $S_{11}$ state being prepared. The $S_{11}$ state couples to $T_0$ via the difference in local Zeeman fields of the two dots $\lvert\boldsymbol{\Delta}_\mathrm{L} - \boldsymbol{\Delta}_\mathrm{R}\rvert$, leading to $ST_0$ oscillations at a frequency proportional to the $g$-factor difference. Following the 100~ns dwell period, an $ST_0$ admixture is produced that leads to a partially blocked readout signal. For $10\lesssim t_\mathrm{ramp\ in}\lesssim 150$~ns, passage through the charge anti-crossing is adiabatic, and $t_c$ couples $S_{02}$ coherently to $S_{11}$. The modulating readout signal arises as a consequence of the ramp-in now occupying an appreciable portion of the $ST_0$ oscillation period (which itself also changes with $\varepsilon$). As a result, the relative phase between $\ket{\uparrow\downarrow}$ and $\ket{\downarrow\uparrow}$ begins to accumulate already before the constant dwell period, causing an oscillating blocked population to be read out. Between $50\lesssim t_\mathrm{ramp\ in}\lesssim 150$~ns, the ramp-in also becomes increasingly adiabatic with respect to the energy difference in the local Zeeman fields, resulting in a preferential trajectory along the lower-energy product state, in this case $\ket{\uparrow\downarrow}$. By $t_\mathrm{ramp\ in}\approx200$~ns, a near-pure $\ket{\uparrow\downarrow}$ is prepared, which is stationary eigenstate of $H$ deep in $(1,1)$. Because this state is an equal superposition of $S_{11}$ and $T_0$ (the exchange-symmetric and anti-symmetric states), the readout acquires a half-blocked signal. For $t_\mathrm{ramp\ in}\gtrsim200$, the ramp-in becomes increasingly adiabatic with respect to the $ST_-$ anti-crossing, governed by $t_{so}$, and the population begins transferring from $S_{02}$ to the spin-polarised $\ket{\downarrow\downarrow}$, associated with a blocked readout signal. The features along the column of data for $t_\mathrm{ramp\ in}=10^0$~ns can be explained using the same dynamics applied to the ramp-out, assuming an $S_{11}$ is prepared deep in $(1,1)$.

\begin{table}[t]
\centering
\caption[Ramp-time simulation parameters]{\textbf{Ramp-time simulation parameters.} Parameter values are estimated based on knowledge from similar Ge/SiGe devices and that minimally reproduce the experimental data shown in Fig.~\ref{fig:fig21}d/e (left), including $t_c$, $t_{so}$ and $\alpha$, $T_{2,\mathrm{min}}^\star$, $T_{2,ST_\pm}$, and $T_{1,\mathrm{charge}}$. Elements of $\boldsymbol{g}_\mathrm{L/R}$, and $T_{2,ST0}$ are estimated to give an $ST_0$ frequency and envelope consistent with that measured in Fig.~\ref{fig:fig3}e/f. $\hat{n}_{so}$ is chosen to lie in-plane and predominantly perpendicular to the dot axis, reflecting a dominant Rashba-type spin-orbit field characteristic of planar Ge/SiGe heterostructures. All other parameters are extracted from experiment.}
\label{tab:sim_params}
\renewcommand{\arraystretch}{1.2}
\begin{tabular}{@{}llll@{}}
\toprule
\textbf{Symbol} & \textbf{Description} & \textbf{Value} & \textbf{Units} \\
\midrule
\multicolumn{4}{@{}l}{\textit{Hamiltonian parameters}} \\
$t_c$              & Spin-conserving tunnel coupling            & $4.0$                     & \unit{\micro\eV} \\
$t_{\mathrm{so}}$  & Spin-orbit (spin-flip) tunnel coupling      & $0.25$                     & \unit{\micro\eV} \\
$\hat{n}_{\mathrm{so}}$ & Spin-orbit unit vector                 & $(0.643,\ -0.766,\ 0)$    & --- \\
$B$ & Applied magnetic field magnitude                     & $20.0$                    & \unit{\milli\tesla} \\
$\theta$           & Field polar angle (from $z$-axis)           & $\pi/2$                   & \unit{\radian} \\
$\phi$             & Field azimuthal angle (from $x$-axis)       & $0$                   & \unit{\radian} \\
$\boldsymbol{g}_\mathrm{L}$              & Left-dot $g$-tensor                & $\begin{pmatrix} 0.25 & 0 & 0 \\ 0 & 0.341 & 0 \\ 0 & 0 & 10.5 \end{pmatrix}$  & --- \\
$\boldsymbol{g}_\mathrm{R}$              & Right-dot $g$-tensor               & $\begin{pmatrix} 0.20 & 0 & 0 \\ 0 & 0.40 & 0 \\ 0 & 0 & 11.0 \end{pmatrix}$  & --- \\
\addlinespace[4pt]
\multicolumn{4}{@{}l}{\textit{Voltage-to-detuning conversion}} \\
$\alpha$           & Lever arm                                   & $0.19$                    & \unit{\eV\!/\V} \\
$V_{\mathrm{start}}$ & Gate voltage at start of ramp-in          & $7.5$                     & \unit{\milli\volt} \\
$V_{\mathrm{target}}$ & Gate voltage at start of ramp-out            & $-7.5$                    & \unit{\milli\volt} \\
$V_{\mathrm{end}}$ & Gate voltage at end of ramp-out             & $0.4$                     & \unit{\milli\volt} \\
\addlinespace[4pt]
\multicolumn{4}{@{}l}{\textit{Decoherence / relaxation rates}} \\
$T_{2,\mathrm{min}}^\star$ & Charge dephasing time in (1,1) & $1$                    & \unit{\nano\second} \\
$T_{2,ST_0}$       & $S_{11}$--$T_0$ dephasing time                & $2.5$         & \unit{\micro\second} \\
$T_{2,ST_{\pm}}$   & $S_{11}$--$T_{\pm}$ dephasing time             & $1$                   & \unit{\micro\second} \\
$T_{1,\mathrm{charge}}$   & $S_{02}$--$S_{11}$ relaxation time at $\varepsilon = 0$            & $1$                   & \unit{\nano\second} \\
\addlinespace[4pt]
\multicolumn{4}{@{}l}{\textit{Solver resolution}} \\
$N_{\mathrm{pwc}}$ & Number of piecewise-constant solver segments & $120,000$         & --- \\
\bottomrule
\end{tabular}
\end{table}

The bright, unblocked region in the top-right corner of Fig.~\ref{fig:fig21}d corresponds to the sequence $S_{02}\rightarrow\ket{\uparrow\downarrow}\rightarrow S_{02}$. According to the Landau-Zener formula, this occurs at the sweet-spot, 
\begin{equation}\label{eq:ramp_sweet}
    \frac{\hbar}{\Delta E_Z} \ll t_\mathrm{ramp\ in/out} 
    \ll \frac{\hbar \Sigma E_Z}{t_{so}^2},
\end{equation}
where $\Delta E_Z$ is the local Zeeman energy difference, and $\Sigma E_Z$, the sum. Inequality \eqref{eq:ramp_sweet} also dictates the ramp-out time that maps $\ket{\downarrow\downarrow}$ and $\ket{\uparrow\uparrow}$ to a blocked readout signal, for it encodes the diabatic return condition through the $ST_\pm$ anti-crossing. It is for this reason that the bright region in Fig.~\ref{fig:fig21} is chosen as the desired $t_\mathrm{ramp\ in/out}$ combination for LD qubit initialisation and readout. To make algorithmic identification of this region easy, we use an extended $t_\mathrm{dwell} = 20$~\unit{\micro\second}, to dephase $ST_0$ oscillations deep in $(1,1)$, washing out features at short ramp combinations. For a deeper analysis on readout mechanisms, readers are invited to Ref.~\cite{sen2023classification}.

Should the condition in \eqref{eq:ramp_sweet} be unreachable, $\ket{\downarrow\downarrow}$ can be prepared instead of $\ket{\uparrow\downarrow}$ by extending the ramp calibration window to longer $t_\mathrm{ramp\, in}$ and $t_\mathrm{ramp\, out}$. This will access the super-slow adiabatic regime, where a unique and maximally high or low signal will be measured, allowing the same algorithmic calibration steps to be used.

\clearpage

\section{Derivation of $t_c$ labels} \label{app:tc_maths}
To acquire ground truth $t_c$ labels for benchmarking the DotRegimeClassifier, we use the method described below. We reiterate that these labels represent a simulation-valued $t_c$, associated with an observed CSD geometry under the simulator's conventions and the constraints imposed on the training data's parameters according to Table~\ref{tab:qarray_params}. \\

\noindent \textbf{Analytical formulae using constant capacitances} \vspace{6pt} \\
To arrive at a closed form expression for $t_c$, we first consider how system capacitances affect classical CSD features. The system's capacitance matrix in Maxwell form reads,
\begin{equation}
\boldsymbol{C}=\begin{pmatrix} 1+c+S_1 & -c\\[2pt] -c & 1+c+S_2\end{pmatrix},
\qquad \boldsymbol{M}\equiv\boldsymbol{C}^{-1},
\qquad S_i\equiv\sum_{k=1}^{3}C_{ik},
\label{tcx:eq:maxwell}
\end{equation}
where $c=C_\mathrm{dd}^{12}=C_\mathrm{dd}^{21}$ and $C_{ik}$ an entry of the $2\times3$ matrix $\boldsymbol{C}_\mathrm{gd}$ with gate columns ordered as P1, P2 and Ps. Given a vector of plunger gate voltages $\boldsymbol{v}_g$, the free energy reads,
\begin{equation}
   F=(\boldsymbol{n}+\boldsymbol{C}_{gd}\boldsymbol{v}_g)^{\mathsf{T}}\boldsymbol{M}(\boldsymbol{n}+\boldsymbol{C}_{gd}\boldsymbol{v}_g), 
\end{equation}
with $\boldsymbol{n}=(n_1,n_2)$ the charge configuration of the double quantum dot. QArray drops the 1/2 pre-factor from the free energy and works in natural units for the charge $\left|e\right|=1$. 

Each simulated CSD is a raster of the two plunger voltages $x\equiv P1$ and $y\equiv P2$, each swept over $\pm v$. As defined in Table~\ref{tab:qarray_params}, the sensor plunger is stepped by a compensating voltage $-v_{Psx}$ per unit $x$ and $-v_{Psy}$ per unit $y$, hence $\boldsymbol{v}_g=(x,\,y,\,-v_{Psx}x-v_{Psy}y)$. This allows us to write $\boldsymbol{C}_{gd}\boldsymbol{v}_g=\boldsymbol{A}\boldsymbol{v}$ with $\boldsymbol{v}=(x,y)$ and
\begin{equation}
\boldsymbol{A}=\begin{pmatrix}
C_{11}-C_{13}v_{Psx} & C_{12}-C_{13}v_{Psy}\\[2pt]
C_{21}-C_{23}v_{Psx} & C_{22}-C_{23}v_{Psy}\end{pmatrix}.
\label{tcx:eq:Aform}
\end{equation}
Under this regrouping, the dots see an induced charge $-\boldsymbol{A}\boldsymbol{v}$ for holes and the free energy becomes
\begin{equation}
F=\boldsymbol{n}^{\mathsf{T}}\boldsymbol{M}\boldsymbol{n}
+2\boldsymbol{n}^{\mathsf{T}}\boldsymbol{B}\boldsymbol{v}
+\boldsymbol{v}^{\mathsf{T}}\boldsymbol{A}^{\mathsf{T}}\boldsymbol{M}\boldsymbol{A}\boldsymbol{v},
\label{tcx:eq:canonical}
\end{equation}
with $\boldsymbol{B}\equiv\boldsymbol{M}\boldsymbol{A}$ and rows denoted $\boldsymbol{b}_{1},\boldsymbol{b}_{2}$. The final term carries no $\boldsymbol{n}$: it is the electrostatic energy of the gate-induced charge alone. It varies across the CSD, but at any given $\boldsymbol{v}$ it is identical for every charge state, leaving their relative energy differences unchanged. For this reason, we drop this term from our analysis moving forward. 

\begin{figure}[ht]
    \centering
    \includegraphics[width=\linewidth]{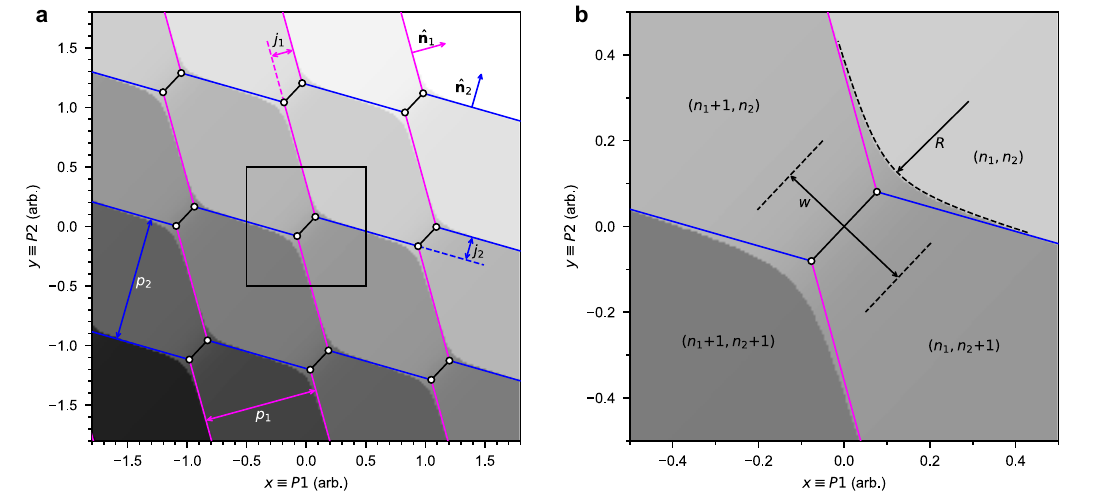}
    \caption[Annotations used for labelling $t_c$]{\textbf{Annotations used for labelling $t_c$.} \textbf{a} Simulated charge stability diagram with annotated transition line normals $\hat{\boldsymbol{n}}_i$, charge addition periods $p_i$ and triple-point jogs $j_i$. All annotations are generated analytically from simulation parameters, confirming that expressions presented in the text are consistent with the simulator's back-end. We use $\boldsymbol{C}_\mathrm{dd}=\left[ [1.00, 0.50], [0.50, 1.00]\right]$, $\boldsymbol{C}_\mathrm{gd}=\left[ [1.00, 0.10, 0.06], [0.08, 0.90, 0.04]\right]$, $\boldsymbol{C}_\mathrm{ds} = \left[0.08, 0.02\right]$, $\boldsymbol{C}_\mathrm{gs} = \left[0.10, 0.02, 1.00\right]$, $v_{Psx} = 0.12$, $v_{Psy} = 0.04$ and $t_c=0.052$. This particular value of $t_c/0.35\approx0.15$ matches $t_c^\mathrm{target}$. \textbf{b} Annotated 10--90\% width of the interdot transition line $w$ and radius of curvature $R$ for the boxed region in (a). Annotations are fitted along the axes defined in \eqref{tcx:eq:cornergrads}, with endpoints based on the solver's occupation $P_L$ (for $w$) and reservoir transition asymptotes and curvature (for $R$). The resulting $t_c$ labels using \eqref{tcx:eq:width} and \eqref{tcx:eq:curv} yield 0.0522 and 0.0530, respectively, with errors of 0.35\% and 1.78\%. These labels constitute ground-truth estimates, free of human error, that isolate the intrinsic accuracy of the analytical estimators.}
    \label{fig:fig22}
\end{figure}

For a fixed voltage window, the classical CSD then depends only on parameters through $(\boldsymbol{M},\boldsymbol{B})$: $7$ numbers, namely $M_{11},M_{12},M_{22}$ ($\boldsymbol{M}$ is symmetric), $B_{11},B_{12},B_{21}$ and $B_{22}$. Setting $F(n_1{+}1,n_2)=F(n_1,n_2)$ in \eqref{tcx:eq:canonical}, and likewise for the right dot, gives straight charge transition lines described by
\begin{equation}
\boldsymbol{b}_1\!\cdot\!\boldsymbol{v}=-\big[M_{11}(n_1+\tfrac12)+M_{12}n_2\big],
\qquad
\boldsymbol{b}_2\!\cdot\!\boldsymbol{v}=-\big[M_{12}n_1+M_{22}(n_2+\tfrac12)\big],
\label{tcx:eq:lead}
\end{equation}
so each line family has normal
$\hat{\boldsymbol{n}}_i=\boldsymbol{b}_i/|\boldsymbol{b}_i|$, charge addition period $p_i=M_{ii}/|\boldsymbol{b}_i|$, and triple-point jog $j_i=M_{12}/|\boldsymbol{b}_i|$. These quantities are illustrated in Fig.~\ref{fig:fig22}a.

QArray's solver enumerates every $n_i\in\{0,\dots,N-1\}$, labels the $m$-th of them $\boldsymbol{n}^{(m)}$, and diagonalises the resulting $N^{2}\times N^{2}$ matrix
\begin{equation}
H_{mm'}=F(\boldsymbol{n}^{(m)})\,\delta_{mm'}-t_c\, \big[\boldsymbol{n}^{(m')}-\boldsymbol{n}^{(m)}\in\{(1,-1),(-1,1)\}\big].
\label{tcx:eq:H}
\end{equation}
The Kronecker delta $\delta_{mm'}$ places the classical free energies on the diagonal. We introduce tunnel coupling to the simulator using an Iverson bracket $[\,\cdot\,]$, placed on the off-diagonal, which is equal to $1$ when the enclosed statement holds and $0$ otherwise. This places $-t_c$ between configurations differing by one charge moved between quantum dots, $\boldsymbol{n}^{(m')}-\boldsymbol{n}^{(m)}=\pm(1,-1)$. The ground state $\boldsymbol{\psi}^{(0)}$ yields the continuous charge occupation $\boldsymbol{n}=\sum_m|\psi^{(0)}_m|^2\boldsymbol{n}^{(m)}$. When including this tunnel-coupling contribution, the observable CSD pattern depends on the extended parameter set $(\boldsymbol{M},\boldsymbol{B}, t_c)$. \\

\noindent \textbf{Measurable signatures of $t_c$} \vspace{6pt} \\
Interior to a pair of triple points, the states $|L\rangle=(n_1{+}1,n_2)$ and $|R\rangle=(n_1,n_2{+}1)$ remain coupled, since $\boldsymbol{n}^{(L)}-\boldsymbol{n}^{(R)}=(1,-1)$ satisfies the Iverson bracket. Truncating to this $\{|L\rangle,|R\rangle\}$ block gives
\begin{equation}
H_2=\begin{pmatrix}F_L & -t_c\\ -t_c & F_R\end{pmatrix}
=\bar F\,\mathds{1} + \begin{pmatrix}\delta/2 & -t_c\\ -t_c & -\delta/2\end{pmatrix},
\qquad \bar F\equiv\tfrac12(F_L+F_R),
\label{tcx:eq:H2}
\end{equation}
with detuning energy $\delta\equiv F_L-F_R$. Its gradient with respect to the scan voltage coordinates, $\boldsymbol{\lambda}\equiv\nabla_{\boldsymbol{v}}\delta =2(\boldsymbol{b}_1-\boldsymbol{b}_2)$, sets the axis along which $\delta$ varies. 

The identity term in \eqref{tcx:eq:H2} shifts both levels equally and so cannot affect the eigenvectors; diagonalising the remainder gives $E_\mp=\bar F\mp\tfrac12\sqrt{\delta^2+4t_c^2}$, with the ground state carrying weight $P_L=\tfrac12(1-\delta/\sqrt{\delta^2+4t_c^2})$ on $|L\rangle$. Since the left dot's occupation interpolates between its two integer values with exactly this weight, $P_L(\delta)$ is the occupation profile perpendicular to the interdot transition line. The $10$--$90\%$ width of this interdot charge transition follows by solving $P_L=0.9,0.1$, which gives $\delta=\mp\tfrac83t_c$. Because $\delta$ advances at a rate $|\boldsymbol{\lambda}|$ per unit voltage, this width converts to a voltage width $w$ in the simulated CSD,
\begin{equation}
\boxed{\;w=\frac{8}{3}\,\frac{t_c}{|\boldsymbol{b}_1 - \boldsymbol{b}_2|}\;}\;.
\label{tcx:eq:width}
\end{equation}

At a triple point, $|0\rangle=(n_1,n_2)$ is degenerate with $|L\rangle$ and $|R\rangle$, yet $\boldsymbol{n}^{(L)}-\boldsymbol{n}^{(0)}=(1,0)$ and $\boldsymbol{n}^{(R)}-\boldsymbol{n}^{(0)}=(0,1)$ lie outside the Iverson bracket's set, so $|0\rangle$ acquires no off-diagonal entry to either state. The relevant three-state block is therefore $[F_0]\oplus H_2$, with ground-state energy $\min(F_0,E_-)$, where $E_-$ is the lower eigenvalue of \eqref{tcx:eq:H2}. This subspace is not exactly closed, however. Although $|0\rangle$ has no coupling to $|L\rangle$ or $|R\rangle$, it does couple to $(n_1{+}1,n_2{-}1)$ and $(n_1{-}1,n_2{+}1)$, which lie outside the block. This introduces a small truncation error, given in \eqref{tcx:eq:errR} below. Setting $F_0=E_-$ locates the degeneracy point between the two considered branches,
\begin{equation}
F_0 = \bar F - \tfrac12\sqrt{\delta^{2}+4t_c^{2}}.
\label{tcx:eq:corner}
\end{equation}
For $t_c=0$, the above reduces to $F_0=\bar F-\tfrac12|\delta|=\min(F_L,F_R)$, giving a kinked classical corner in the CSD. For $t_c>0$, the corner becomes rounded.

Both $f = \bar F -F_0$ and $\delta$ are differences of free energies at fixed charge configuration, hence affine in $\boldsymbol{v}$ by \eqref{tcx:eq:canonical}. Their gradients are therefore constant, given by
\begin{equation}
\nabla_{\boldsymbol{v}}f=\boldsymbol{b}_1+\boldsymbol{b}_2,
\qquad
\nabla_{\boldsymbol{v}}\,\delta=2(\boldsymbol{b}_1-\boldsymbol{b}_2).
\label{tcx:eq:cornergrads}
\end{equation}
This makes the map $\boldsymbol{v}\mapsto(\delta,f)$ linear about the classical triple point ($\delta=f=0$) with rows $2(\boldsymbol{b}_1-\boldsymbol{b}_2)$ and $\boldsymbol{b}_1+\boldsymbol{b}_2$, and invertible because its determinant $4\det\boldsymbol{B}\neq0$. As a result, $(\delta,f)$ form an oblique coordinate system on the CSD's voltage plane. In this oblique frame, \eqref{tcx:eq:corner} is simply the graph
\begin{equation}
f(\delta)=\tfrac12\sqrt{\delta^{2}+4t_c^{2}},
\label{tcx:eq:graph}
\end{equation}
a hyperbola with semi-major axis $t_c$. Applying the standard radius-of-curvature formula $R=(1+f'^{2})^{3/2}/|f''|$, with $f'=0$ and $f''=1/(4t_c)$ at the vertex, gives $R_{\delta f}=4t_c$. Returning to the orthogonal voltage frame via the inverse map scales this radius by $|\boldsymbol{b}_1+\boldsymbol{b}_2|^{3}/(4\det\boldsymbol{B})^{2}$, giving a radius of curvature
\begin{equation}
\boxed{\;R=\frac{t_c\,|\boldsymbol{b}_1+\boldsymbol{b}_2|^{3}}
{4\,\det(\boldsymbol{B})^{2}}\;}\;.
\label{tcx:eq:curv}
\end{equation}

\noindent \textbf{Annotation-based estimators} \vspace{6pt} \\
Equations \eqref{tcx:eq:width} and \eqref{tcx:eq:curv} provide $t_c$ estimates in terms of $\boldsymbol{b}_1$ and $\boldsymbol{b}_2$, which are themselves still not visible in a CSD. The ability of the DotRegimeClassifier to learn $t_c$, and by extension, for a human to label it, requires $\boldsymbol{b}_1$ and $\boldsymbol{b}_2$ to be functions of some CSD feature. By \eqref{tcx:eq:lead}, annotation can supply each line family's direction $\hat{\boldsymbol{n}}_i=\boldsymbol{b}_i/|\boldsymbol{b}_i|$, period $p_i=M_{ii}/|\boldsymbol{b}_i|$, and jog $j_i=M_{12}/|\boldsymbol{b}_i|$. The jog-to-period ratios
\begin{equation}
r=\frac{j_1}{p_1}=\frac{M_{12}}{M_{11}}, \qquad q=\frac{j_1p_2}{p_1j_2}=\frac{M_{22}}{M_{11}},
\label{tcx:eq:defs}
\end{equation}
relate $M_{11}$ to $M_{22}$ and $M_{12}$, making the outstanding task to evaluate $M_{11}$.

To do this, we anchor $M_{11}$ to the Maxwell form \eqref{tcx:eq:maxwell},
\begin{equation}
(\boldsymbol{C})_{ii}+(\boldsymbol{C})_{12}=1+S_i
\label{tcx:eq:anchor}
\end{equation}
using the definitions of \eqref{tcx:eq:defs},
\begin{equation}
\boldsymbol{M}=M_{11}\begin{pmatrix}1&r\\r&q\end{pmatrix}
\quad\Longrightarrow\quad
\boldsymbol{C}=\boldsymbol{M}^{-1}
=\frac{1}{M_{11}(q-r^{2})}\begin{pmatrix}q&-r\\-r&1\end{pmatrix}.
\label{tcx:eq:Minv}
\end{equation}
This allows the left-hand side of \eqref{tcx:eq:anchor} to be cast as $(q-r)/[M_{11}(q-r^2)]$ for $i=1$ and $(1-r)/[M_{11}(q-r^2)]$ for $i=2$: the unknown scale survives only as an overall $1/M_{11}$ factor. The right-hand side of \eqref{tcx:eq:anchor}, by contrast, carries no factor of $M_{11}$ and can be written purely in terms of annotated quantities. Since $\boldsymbol{A}=\boldsymbol{M}^{-1}\boldsymbol{B}$, \eqref{tcx:eq:defs} gives
\begin{equation}
\boldsymbol{A}\;\propto\;\frac{1}{q-r^{2}}
\begin{pmatrix}q&-r\\-r&1\end{pmatrix}
\begin{pmatrix}\hat{\boldsymbol{n}}_1^{\mathsf{T}}/p_1\\[2pt]
q\,\hat{\boldsymbol{n}}_2^{\mathsf{T}}/p_2\end{pmatrix},
\label{tcx:eq:A}
\end{equation}
up to a pixel-to-gate-voltage scale, which the simulation constraint $\max_i(\boldsymbol{C}_{gd})_{ii}=1$ removes. Dividing the right-hand side of \eqref{tcx:eq:A} by its larger diagonal entry recovers $\boldsymbol{A}$ itself, with no remaining unknowns. Comparing \eqref{tcx:eq:maxwell} with \eqref{tcx:eq:Aform} then relates $S_i$ to the row-sums of $\boldsymbol{A}$:
\begin{equation}
S_i=A_{i1}+A_{i2}+x_i ,\qquad
x_i\equiv C_{i3}\,(1+v_{Psx}+v_{Psy}),
\label{tcx:eq:S}
\end{equation}
whose first two terms are known from \eqref{tcx:eq:A}, leaving only the small correction $x_i$, which we set to zero. We take $i=2$ for this step, since the right dot is located further from the sensor, making $C_{23}<C_{13}$ and the neglected $x_i$ smaller. The error cost is given in \eqref{tcx:eq:errx} below.

Substituting these results into \eqref{tcx:eq:anchor} then fixes the scale,
\begin{equation}
M_{11}=\frac{1-r}{(q-r^{2})\,(1 + A_{21} + A_{22})}.
\label{tcx:eq:M11}
\end{equation}
With $M_{11}$ in hand, $\boldsymbol{b}_1=(M_{11}/p_1)\hat{\boldsymbol{n}}_1$ and $\boldsymbol{b}_2=(qM_{11}/p_2)\hat{\boldsymbol{n}}_2$ follow, and $t_c$ is obtained by substitution into \eqref{tcx:eq:width} or \eqref{tcx:eq:curv}. \\

\noindent \textbf{Error scaling} \vspace{6pt} \\
The omission of $x_2$ in \eqref{tcx:eq:S}, and the normalisation of \eqref{tcx:eq:A} by its larger diagonal entry carries an labelling error that scales with $C_{i3}$. The two act in opposite senses; the omission of $x_2$ raises $t_c$ and the normalisation lowers it. Their net effect scales as
\begin{equation}
\frac{\delta t_c}{t_c}\;\sim\;
\frac{C_{23}-v_{Ps}\,C_{r3}}{1+C_{21}+C_{22}+C_{23}},
\label{tcx:eq:errx}
\end{equation}
where $C_{r3}$ and $v_{Ps}$ are the sensor-plunger capacitance and compensation coefficient of whichever dot carries the larger plunger coupling (in simulations set by $\max_i(\boldsymbol{C}_{gd})_{ii}=1$). The error vanishes when the sensor plunger is decoupled from both dots. 

Restricting our analysis to $[F_0]\oplus H_2$ also introduces a truncation error caused by neglecting the coupling between $|0\rangle$ and $(n_1{+}1,n_2{-}1)$ and $(n_1{-}1,n_2{+}1)$ states. To second order, these off-diagonal terms lower $F_0$ by $\sim t_c^{2}/\Delta$, with $\Delta$ the gap
between $|0\rangle$ and those two neglected states at the triple point. That gap is itself linear in detuning $\delta$, so differentiating twice turns the shift into a curvature of its own, $\sim t_c^{2}/\Delta^{3}$. Set against the $f''=1/(4t_c)$ of \eqref{tcx:eq:graph}, it inflates the estimated $t_c$ according to
\begin{equation}
\frac{\delta t_c}{t_c}\;\sim\;\Big(\frac{t_c}{\Delta}\Big)^{3}.
\label{tcx:eq:errR}
\end{equation}
Crucially, these errors apply only to the accuracy of labelled $t_c$ and not to the DotRegimeClassifier predictions themselves. In training, ground truth $t_c$ values are taken from the simulation input rather than being derived from annotated CSD quantities. The upper bound on the accuracy of experimental inference is ultimately set by the CSD resolution and thermal broadening. 

\renewcommand{\refname}{Supplementary References}
\phantomsection
\addcontentsline{toc}{section}{Supplementary References}
\putbib
\end{bibunit}

\end{appendices}

\end{document}